\documentclass[journal,a4paper,onecolumn]{IEEEtran} 

\usepackage[utf8]{inputenc}
\usepackage[T1]{fontenc}

\usepackage{amsmath}
\usepackage{amssymb}
\usepackage{amsthm}
\usepackage{amsfonts}
\usepackage[dvipsnames]{xcolor}
\usepackage[normalem]{ulem} 
\usepackage[all]{xy}
\usepackage[hidelinks]{hyperref}
\usepackage{authblk}
\usepackage[nolist]{acronym}
\usepackage{mathrsfs}
\usepackage{bm}
\usepackage{bigstrut}
\usepackage{psfrag}
\usepackage{stackengine}
\usepackage{mathbbol}
\usepackage{lipsum}
\usepackage[sans]{dsfont}
\usepackage{balance}
\usepackage{mathtools,scalerel}
\mathtoolsset{showonlyrefs}
\usepackage{flushend}

\usepackage{float} 	
\usepackage{array}
\usepackage{wrapfig}
\usepackage{mathtools}
\usepackage{verbatim}   
\usepackage{pgfplots,relsize}
\pgfplotsset{compat=1.17}
\usepackage{bm}

\usepackage{tikz}
\usetikzlibrary{shapes,arrows}
\usetikzlibrary{calc}
\usetikzlibrary{patterns} 
\usepackage{mathrsfs}
\usetikzlibrary{fadings}
\usetikzlibrary{shadows.blur}
\usetikzlibrary{spy}
\usetikzlibrary{positioning,chains,fit}

\usepackage{tabularx}
\usepackage{multirow} 	
\usepackage{array, makecell}
\usepackage{nicematrix}

\theoremstyle{plain}
\newtheorem{theorem}{Theorem}[section]
\newtheorem{lemma}[theorem]{Lemma}
\newtheorem{proposition}[theorem]{Proposition}
\newtheorem{corollary}[theorem]{Corollary}
\newtheorem{conjecture}[theorem]{Conjecture}

\theoremstyle{definition}
\newtheorem{definition}[theorem]{Definition}
\newtheorem{problem}[theorem]{Problem}

\newtheorem{example}[theorem]{Example}

\usepackage{algorithm}
\usepackage{algpseudocode}

\usepackage[textsize=footnotesize]{todonotes}

\newcommand{\suchthat}{\, | \,} 
\newcommand{\st}{\, | \,} 

\newcommand{\vect}[1]{\boldsymbol{#1}}

\newcommand{\bfv}{\vect{v}}
\newcommand{\bfx}{\vect{x}}
\newcommand{\bfy}{\vect{y}}

\newcommand{\card}[1]{\left\vert{#1}\right\vert} 
\newcommand{\floor}[1]{\lfloor{#1}\rfloor} 
\newcommand{\ceil}[1]{\left\lceil{#1}\right\rceil} 
\newcommand{\set}[1]{\left\lbrace{#1}\right\rbrace} 

\newcommand{\NN}{\mathbb{N}}

\newcommand{\tmin}{t_{\min}}
\newcommand{\Tmin}{T_{\min}}

\newcommand{\alphabet}{\Sigma}

\newcommand{\coloring}{I}
\newcommand{\profile}{\mathbf{I}}
\newcommand{\setcolorings}[1]{\mathcal{I}_{#1}}

\newcommand{\setprofiles}[1]{\mathcal{P}_{#1}}
\newcommand{\allprofiles}{\mathcal{P}}
\newcommand{\setoutput}{\mathcal{S}}

\newcommand{\capacity}[1]{\mathcal{C}\left( #1 \right)}

\newcommand{\rateN}{\mathcal{R}_n}

\newcommand{\cover}[1]{\mathrm{cov}(#1)}
\newcommand{\coverprofile}{\profile_{\mathrm{cov}}}

\definecolor{myteal}{RGB}{0,128,106}
\definecolor{myblue}{RGB}{69, 220, 180}
\definecolor{myred}{RGB}{222, 0, 49}
\definecolor{myyellow}{RGB}{255,170,0}

\colorlet{greyblue}{cyan!70!magenta}

\colorlet{myteal}{teal!90!cyan}

\newcommand{\bfs}{\vect{s}}
\newcommand{\bfu}{\vect{u}}

\newcommand{\cliquenum}[1]{\ell_{#1}} 
\newcommand{\covgraph}[1]{\mathcal{G}_{#1}} 

\DeclareRobustCommand{\tcdel}{\bgroup\markoverwith{\textcolor{magenta!75!black}{\rule[0.5ex]{2pt}{0.6pt}}}\ULon}

\DeclareRobustCommand{\jbdel}{\bgroup\markoverwith{\textcolor{orange!85!black}{\rule[0.5ex]{2pt}{0.6pt}}}\ULon}

\newcommand{\siggraph}[1]{\mathcal{S}_{#1}}

\DeclareRobustCommand{\nwdel}{\bgroup\markoverwith{\textcolor{blue!75!black}{\rule[0.5ex]{2pt}{0.6pt}}}\ULon}

\begin{document}

\title{Capacity and Reconstructibility of \\ Coloring Channels}

\author{Jessica~Bariffi,~\IEEEmembership{Associate Member,~IEEE},
    Tomer~Cohen,
    Antonia~Wachter-Zeh,~\IEEEmembership{Senior Member,~IEEE}, and
    Eitan~Yaakobi,~\IEEEmembership{Senior Member,~IEEE}
    \thanks{
        This paper was presented in part at 2025 IEEE International Symposium on Information Theory.
        
        J.~Bariffi and A.~Wachter-Zeh are with the Technical University of Munich, München, Germany (e-mail: {\tt jessica.bariffi\@tum.de}, {\tt antonia.wachter-zeh\@tum.de}).
        
        T.~Cohen and E.~Yaakobi are with the Technion - Israel Institute of Technology, Haifa, Israel (e-mail: {\tt tomer.cohen@campus.technion.ac.il, yaakobi@cs.technion.ac.il}).
    }
}

\maketitle


\begin{abstract}
    We study sequence reconstruction over coloring channels, motivated by protein identification. A coloring channel deletes the symbols outside a fixed subset of the alphabet, and a profile observes the input through several such channels. A profile reconstructs every input if and only if it is a $2$-covering design. Otherwise, its capacity is the logarithm of the inverse of the smallest positive root of $I(G,-z)$, where $I(G,x)$ is the independence polynomial of the graph $G$ of covered pairs, as in the theory of trace monoids of Cartier and Foata. We make three contributions. First, computing the capacity is \#P-hard in general. To the best of our knowledge, this is the first hardness result for the smallest positive root of $I(G,-z)$ with equal weights, which is the threshold of Shearer's bound. The capacity can be computed in time exponential only in the number $t$ of colorings. Second, we study the design of profiles. Among the profiles that do not cover every pair, the capacity is largest exactly when a single pair is not covered. For $t$ colorings of size $c$, the best uniform sunflowers are the only optimal profiles when $t\le3$ or $c=2$, no profile in two further classes beats them, and no profile has a growth rate larger than $1.695$ times that of the best uniform sunflower with a real core size. We conjecture that this sunflower is always optimal. Third, we give the capacity in closed form for two colorings, paths and cycles, and for uniform paths in special cases, and find the intersection sizes that maximize it. This includes the cycle of length four, which was open.
\end{abstract}


\section{Introduction}\label{sec:intro}
Sequence reconstruction from partial or indirect observations is a large family of problems in information theory, with strong connections to coding theory, combinatorics, and computational biology. Classical models such as trace reconstruction~\cite{batu2004reconstructing}, Levenshtein's reconstruction problem~\cite{levenshtein2001efficient,levenshtein2001efficientSUBSUPER}, and insertion--deletion channels have been studied extensively, motivated mainly by DNA sequencing and by synchronization errors in communication systems (see, for instance, \cite{magner2016fundamental,sala2017exact,abu2021levenshtein,yehezkeally2021uncertainty,shafir2023sequence,abbasian2024size,sabary2024reconstruction,singhvi2024permutation}). In Levenshtein's problem, the input is observed through several \emph{identical} channels. In the problem we study, the input is observed through several \emph{different} channels, each of which outputs a structured subsequence of the input rather than a noisy copy of it.

Modern DNA sequencing resolves individual molecules, for instance by nanopore sequencing. Protein sequencing, in contrast, still relies on measurements averaged over many molecules~\cite{bekker2017optimized}, which makes the identification of single proteins difficult. A computational study~\cite{ohayon2019simulation} proposed to identify single proteins by tricolor fluorescence. This approach involves labeling three amino acids in the protein chain with corresponding fluorescence markers and then translocating the protein through a nanopore while it is excited by a laser. The resulting output is a tricolored trace chart, which identifies the protein with approximately 97\% accuracy compared to a database of human proteins.

In this paper, we study this model from an information-theoretic point of view. The symbols of the input are the amino acids, so the alphabet has size $q=20$, and we study a general alphabet of size $q$. In one measurement, $c$ amino acids are labeled, and the order of all their occurrences in the protein is observed on one time axis, while the other amino acids are not seen. Hence one measurement observes the protein through one coloring of size $c$, and the tricolor measurement of~\cite{ohayon2019simulation} is a single coloring of size $3$. A \emph{coloring} is a subset of a finite alphabet, and we define the \emph{coloring channel} with respect to a coloring as the channel that deletes every symbol of the input that is not in the coloring. For instance, the input $(0,2,3,3,2,1)$ over $\{0,1,2,3\}$ and the coloring $\{1,2\}$ give the output $(2,2,1)$. A single coloring channel is thus an error-free deletion channel with a deterministic deletion pattern, and it cannot recover the input on its own. We therefore observe the input through $t$ coloring channels at once, defined by a $t$-tuple of distinct colorings, called a \emph{coloring profile}. This can be seen as repeating the measurement $t$ times, each time with a different set of $c$ labeled amino acids. We ask two questions. Which profiles allow unique reconstruction of every input? And if a profile does not, how many inputs can it still distinguish, that is, what is its capacity?

The answer to the first question is that a profile reconstructs every input if and only if every pair of symbols lies in a common coloring, that is, if the profile is a $2$-covering design. If some pair $\{a,b\}$ is not covered, then swapping two adjacent symbols $a$ and $b$ does not change the output. The answer to the second question is governed by the graph of covered pairs: the capacity is determined by the independence polynomial of this graph, which leads to algorithmic, complexity-theoretic and combinatorial questions that we address in this paper. This also raises a design question. If only $t$ colorings of size $c$ can be used, which profile has the largest capacity?
\subsection{Related Work}\label{subsec:related}

\emph{Coloring channels.} This paper extends our conference paper~\cite{bariffi2025sequence}. The conference paper characterized the profiles that reconstruct every input by the covering of pairs, gave the threshold $\Tmin(q,c)$, and computed the capacity of profiles of disjoint colorings and of two colorings of size $q-1$. Here we give complete proofs of these results, and the other results of this paper are new for coloring channels.
Independently and on a similar timeline, Yu and Schwartz~\cite{yu2026capacity} studied the capacity of coloring channels. They showed that the capacity depends only on the graph of covered pairs, which they call the pairs graph, and is monotone in it~\cite[Theorem~9 and Corollary~10]{yu2026capacity}, and that the capacity of a separable profile is the largest capacity of its parts~\cite[Lemma~1]{yu2026capacity}. They determined the capacity exactly for uniform sunflowers, for two colorings and for paths, each by a separate argument based on type counting and concave optimization, and gave upper and lower bounds for general profiles and for cycles. They left open the capacity of the cycle of length four, a closed form for cycles, and the construction of codes.

\emph{Traces.} The tuple of outputs of a coloring profile is a classical object in concurrency theory. Shields~\cite{shields1985concurrent} described the runs of a system of sequential components by the tuples of projections of a word onto the alphabets of the components, and Mazurkiewicz~\cite[Section~1.5]{mazurkiewicz1995introduction} showed that these tuples form a monoid isomorphic to the trace monoid in which two letters commute if and only if no component alphabet contains both. The underlying projection lemma is due to Cori and Perrin~\cite[Proposition~1.1]{cori1985automates}, see also~\cite{diekert1997partial}. In our language, the component alphabets are the colorings, the tuples are the outputs, and two symbols commute if and only if they are not covered. Cartier and Foata~\cite{CartierFoata1969} showed that the generating function of a trace monoid is the inverse of its M\"obius polynomial, which in our language is the independence polynomial $P_\profile(z)$ of the covered graph, and Viennot~\cite{viennot1986heaps} gave a combinatorial proof by heaps of pieces. Goldwurm and Santini~\cite{goldwurm2000clique} showed that this polynomial has a unique root of smallest modulus, and the growth of trace monoids was studied further, for instance, in~\cite{krob2003computing}. Gubarev~\cite{gubarev2018pc} studied the same polynomial for the commutation graph, and determined which graphs with a given number of vertices and edges have the largest growth rate.

\emph{Shearer's threshold.} By Shearer~\cite{shearer1985problem}, the smallest positive root of $I(G,-x)$, where $I(G,x)$ is the independence polynomial of a graph $G$, is the exact threshold of the Lov\'asz local lemma for events of equal probability with this dependency graph. Harvey, Srivastava and Vondr\'ak~\cite{harvey2018computing} showed that evaluating the multivariate independence polynomial at a point of the Shearer region, and deciding whether a given vector lies in this region, are \#P-hard. Galanis, Goldberg and \v{S}tefankovi\v{c}~\cite{galanis2023implementations} and Bez\'akov\'a et al.~\cite{bezakova2020inapproximability} studied the hardness of approximating the independence polynomial at given points. These results concern evaluations at given points or membership of general vectors, not the threshold itself for equal weights.

\emph{Matching polynomials.} If every symbol lies in at most two colorings, the independent sets of the covered graph are the matchings of a multigraph on the colorings, and $P_\profile(z)$ is a matching polynomial. Heilmann and Lieb~\cite{heilmann1972theory} showed that the zeros of matching polynomials are real, bounded them in terms of the degrees, and computed them for paths, cycles and Bethe trees. A related connection between growth rates and matching polynomials appears in Bevan's work on grid classes of permutations~\cite{bevan2014growth}.

\emph{Covering designs.} The smallest size of a $2$-covering design, the covering number, has been studied extensively~\cite{gordon1995new,mills1992coverings,moore1896tactical,schonheim1964coverings,etzion1995bounds,nurmela1993upper}.

\subsection{Our Contributions}\label{subsec:contributions}

Our main contributions are the complexity of computing the capacity, the design of profiles with the largest capacity, and the capacity of specific families of profiles. The characterization of unique reconstruction and the formula for the capacity are known in the language of trace monoids, and we derive them in a self-contained way in the language of coloring channels, as described in the last item of the following list.
\begin{itemize}
\item \emph{Complexity of the capacity.} We show that computing the capacity is \#P-hard in general, already up to an additive error $2^{-O(q\log q)}$ (Theorem~\ref{thm:hardness}). To the best of our knowledge, this is the first hardness result for Shearer's threshold with equal weights, that is, for the smallest positive root of $I(G,-z)$, where $I(G,x)$ is the independence polynomial of a graph $G$ with equal weights on its vertices. On the other hand, the hardness comes only from the number $t$ of colorings. We group the symbols by their signatures, that is, by the sets of colorings that contain them, and write $P_\profile(z)$ as a sum over families of pairwise disjoint signatures (Lemma~\ref{lm:signature_formula}). This gives an algorithm that computes $P_\profile(z)$ with $O(2^t\cdot q\cdot t)$ operations, and hence the capacity to any precision in polynomial time for every fixed $t$ (Theorem~\ref{thm:algorithm}).
\item \emph{Design of profiles.} Among the profiles that do not cover every pair, the capacity is largest exactly when a single pair is not covered (Corollary~\ref{cor:one_pair}). We then ask for the largest capacity of $t$ colorings of size $c$ (Problem~\ref{problem:design}). We show that the best uniform sunflowers are the only optimal profiles for $t\le3$ and for $c=2$ (Theorems~\ref{thm:three} and~\ref{thm:star}), and that no profile beats the best uniform sunflower in two classes of profiles, in which the colorings share few symbols or every shared symbol lies in many colorings (Theorems~\ref{thm:sharing} and~\ref{thm:blocks}). For $t\ge4$ and all $c$, the growth rate is at most $tc/2$, which improves the bound of~\cite{yu2026capacity} by a factor of at least $2$. For all $t\ge3$ and $c$, it is at most $1.695$ times the growth rate of the best uniform sunflower with a real core size, a factor that tends to $1$ as $t$ grows (Corollary~\ref{cor:half} and Theorem~\ref{thm:kappa}). The core size of a profile is an integer, and for a fixed $c$ the growth rate of the best uniform sunflower with an integer core size stays below this real maximum by a factor that does not tend to $1$. If every symbol lies in at most two colorings, the growth rate is smaller than $4(c-1)$, and this is tight (Theorem~\ref{thm:two_colorings}). This is the classical bound of Heilmann and Lieb~\cite{heilmann1972theory} for the roots of matching polynomials, and we give a direct proof with signatures. The profiles that show that it is tight are built on their Bethe trees. We conjecture that the best uniform sunflower is always optimal (Conjecture~\ref{conj:sunflower}).
\item \emph{Families of profiles.} We give the capacity in closed form for two colorings, and for paths and cycles with every intersection size, and for uniform paths with three colorings or with the intersection size $c/2$, extending the Chebyshev formulas of Heilmann and Lieb for paths and cycles of single edges. In particular, the cycle of length four, which was left open in~\cite{yu2026capacity}, has capacity $\log_2(2+\sqrt2)$, that is, $\log_4(2+\sqrt2)\approx0.8858$ in the normalization of~\cite{yu2026capacity}. For sunflowers with petals of different sizes, the capacity is the logarithm of the largest root of an explicit polynomial (Theorem~\ref{thm:family_capacities}). For two colorings, uniform sunflowers, paths and cycles, and for uniform paths with three colorings, we find the intersection size that maximizes the capacity (Theorem~\ref{thm:optimal}).
\item \emph{Reconstruction and capacity.} A profile reconstructs every input if and only if it covers every pair of symbols (Theorem~\ref{thm:covering_pairs}), which also follows from the projection lemma of Cori and Perrin. Hence the smallest profile with maximum rate has the size of a covering number. We also determine $\Tmin(q,c)$, the smallest $t$ such that every profile of $t$ distinct $c$-colorings is a $2$-covering design (Theorem~\ref{thm:t_max}), which was stated in~\cite{bariffi2025sequence}. We give an exact linear recursion for the number of outputs of every profile and every length, whose coefficients count the independent sets of the covered graph (Theorem~\ref{thm:clique_formula}). The capacity is the logarithm of the inverse of the smallest positive root of $P_\profile(z)$ (Theorem~\ref{thm:capacity}), which is the formula of Cartier and Foata. It contains all the exact capacities of~\cite{yu2026capacity} as special cases.
\end{itemize}

\subsection{Organization}
Section~\ref{sec:preliminaries} defines the coloring channel, the capacity and the growth rate, and states the problems that we study, including the design problem. Section~\ref{sec:reconstructability} characterizes the profiles that reconstruct every input and determines $\Tmin(q,c)$. Section~\ref{sec:clique_capacity} gives the exact recursion for the number of outputs and the formula for the growth rate. Section~\ref{sec:computing} introduces signatures, gives the algorithm, shows that the growth rate of a disjoint union is the largest growth rate of its parts, and proves the hardness result. Section~\ref{sec:capacity} computes the growth rates of sunflowers, paths, cycles and uniform paths, and the intersection sizes that maximize them. Section~\ref{sec:design} studies the design problem, and Section~\ref{sec:concl} concludes with open problems. Appendix~\ref{app:root} recalls how the smallest positive root of a polynomial is approximated, Appendix~\ref{app:hardness} contains the details of the hardness proof, and Appendices~\ref{app:families} and~\ref{app:design} contain the proofs of Theorem~\ref{thm:optimal} and of two results of Section~\ref{sec:design}.

\section{Preliminaries}\label{sec:preliminaries}
In this section we introduce the notation and main definitions needed throughout the paper. We formally introduce the channel model and formulate the information-theoretic problems we consider in the subsequent sections.

For a positive integer $q$ we denote by $\alphabet_q$ an alphabet of size $q$ (e.g., $\alphabet_q = \set{0, \ldots , q-1}$). We call a non-empty subset $\coloring \subseteq \alphabet_q$ a \emph{coloring} of $\alphabet_q$. If, additionally, $\coloring$ is of size $c$, we refer to $\coloring$ as a \emph{$c$-coloring}. The set of all $c$-colorings of $\alphabet_q$ is denoted by $\setcolorings{q,c} := \set{\coloring \subseteq \alphabet_q \suchthat \card{\coloring} = c}$.
We define an error-free channel based on a coloring $\coloring$, which takes as input a length-$n$ sequence over the alphabet $\alphabet_q$. It returns the subsequence that consists only of the entries belonging to the coloring, in the same order they appear in the input sequence. We refer to this as a \emph{coloring channel}, which can be interpreted as a deletion-like channel, where all symbols not belonging to the coloring are deleted. Formally, it is defined as follows.

\begin{definition}[$\coloring$-colored subsequence]\label{def:colored_subsequence}
    Let $\bfx \in \alphabet_q^n$ be an $n$-tuple and $\coloring \subseteq \alphabet_q$ a coloring of $\alphabet_q$. We define the \emph{$\coloring$-colored subsequence of $\bfx$}, denoted by $\bfy_{\coloring}(\bfx)$, as the subsequence of $\bfx$ consisting of the entries of $\bfx$ that lie in $\coloring$. The set of all $\coloring$-colored subsequences is denoted by
    $$\setoutput_{q}^{(n)}(\coloring) := \set{ \bfy_{\coloring}(\bfx) \suchthat \bfx \in \alphabet_q^n }.$$
\end{definition}

\begin{example}
    Consider the ternary alphabet $\alphabet_3 = \set{0, 1, 2}$, a sequence $\bfx = (1, 2, 0, 0, 2, 0, 1, 1, 0) \in \alphabet_3^9$, and the $2$-colorings $\coloring_1 = \set{0, 1}$ and $\coloring_2 = \set{1, 2}$. Then the $\coloring_1$- and $\coloring_2$-colored subsequences of $\bfx$ are
    \begin{align}
        \bfy_{\coloring_1}(\bfx) = (1, 0, 0, 0, 1, 1, 0) \quad \text{and} \quad \bfy_{\coloring_2}(\bfx) = (1, 2, 2, 1, 1).
    \end{align}
\end{example}
Extending this idea, we consider a $t$-tuple of distinct colorings, which we call a \textit{coloring profile}. We define a channel with respect to a coloring profile similarly: the output is a $t$-tuple of subsequences, whose $j$-th component is obtained from the input by deleting all entries that do not belong to the $j$-th coloring of the profile.
More formally, let $\coloring_1, \ldots, \coloring_t \subseteq \alphabet_q$ be distinct colorings of $\alphabet_q$. We call the $t$-tuple $\profile := (\coloring_1, \ldots, \coloring_t)$ a \textit{coloring profile of size $t$} of $\alphabet_q$. Repeating a coloring would not change the information contained in the output, which is why we require the colorings to be distinct.
Similarly, if $\profile$ consists of $c$-colorings only, we call $\profile$ a \emph{$c$-coloring profile of size $t$}, or a profile of $t$ colorings of size $c$.
We denote the set of all coloring profiles (respectively, $c$-coloring profiles) over $\alphabet_q$ of size $t$ by $\allprofiles^{(t)}(\alphabet_q)$ (respectively, $\setprofiles{c}^{(t)} (\alphabet_q)$). Whenever $\alphabet_q$ is clear from the context, we will simply write $\allprofiles^{(t)}$ and $\setprofiles{c}^{(t)}$, respectively.

Analogously to the case of a single coloring, we define the \emph{$\profile$-colored subsequence} of a sequence $\bfx \in \alphabet_q^n$.
\begin{definition}
    Given a sequence $\bfx \in \alphabet_q^n$ and a coloring profile $\profile = (\coloring_1, \ldots, \coloring_t)$, we define the \emph{$\profile$-colored subsequence} of $\bfx$ as
    \begin{align}
        \bfy_{\profile}(\bfx) = (\bfy_{\coloring_1}(\bfx), \ldots, \bfy_{\coloring_t}(\bfx)).
    \end{align}
\end{definition}
The set of all $\profile$-colored subsequences is denoted by
\begin{align}
    \setoutput_{q}^{(n)}(\profile) := \set{ \bfy_{\profile}(\bfx) \suchthat \bfx \in \alphabet_q^n }.
\end{align}
For $n=0$, the only input is the empty sequence, so $\card{\setoutput_q^{(0)}(\profile)}=1$.

\begin{figure}
    \centering
    \begin{tikzpicture}[scale = 1.3]
    \foreach \i in {2, 3.25, 4}{
        \draw[->] (-1,\i) -- (0, \i);
        \node[above] at (-0.5, \i) {\scriptsize $\bfx$};
        \draw (0, \i - 0.25) rectangle (1.5, \i + 0.25);
        \draw (1.5, \i) -- (3, \i);  
        }
    \node at (0.75, 2) (Chan) {\scriptsize Coloring $I_t$};
    \node at (0.75, 3.25) (Chan) {\scriptsize Coloring $I_2$};
    \node at (0.75, 4) (Chan) {\scriptsize Coloring $I_1$};
    \node at (0.75, 2.75) {$\vdots$};
    \draw[->] (3, 4) -- (3.75, 3.5);
    \node[above] at (2.25, 4) {\scriptsize $\bfy_{I_1}(\bfx)$};
    \draw[->] (3, 3.25) -- (3.75, 3.1);
    \node[above] at (2.25, 3.25) {\scriptsize $\bfy_{I_2}(\bfx)$};
    \draw[->] (3, 2) -- (3.75, 2.5);
    \draw (3.75, 2.25) rectangle (5.75, 3.75);
    \node[below] at (2.25, 2) {\scriptsize $\bfy_{I_t}(\bfx)$};
    \node[above] at (4.75, 3) {\scriptsize Reconstruction};
    \node[below] at (4.75, 3) {\scriptsize Algorithm $\mathcal{R}$};
    \draw[->] (5.75,3) -- (6.75, 3);
    \node[above] at (6.25,3) {\scriptsize $\Tilde{\bfx}$};
\end{tikzpicture}
    \caption{Illustration of reconstructing a sequence $\bfx$ over $t$ distinct coloring channels.}
    \label{fig:diagram_coloringsChannel}
\end{figure}
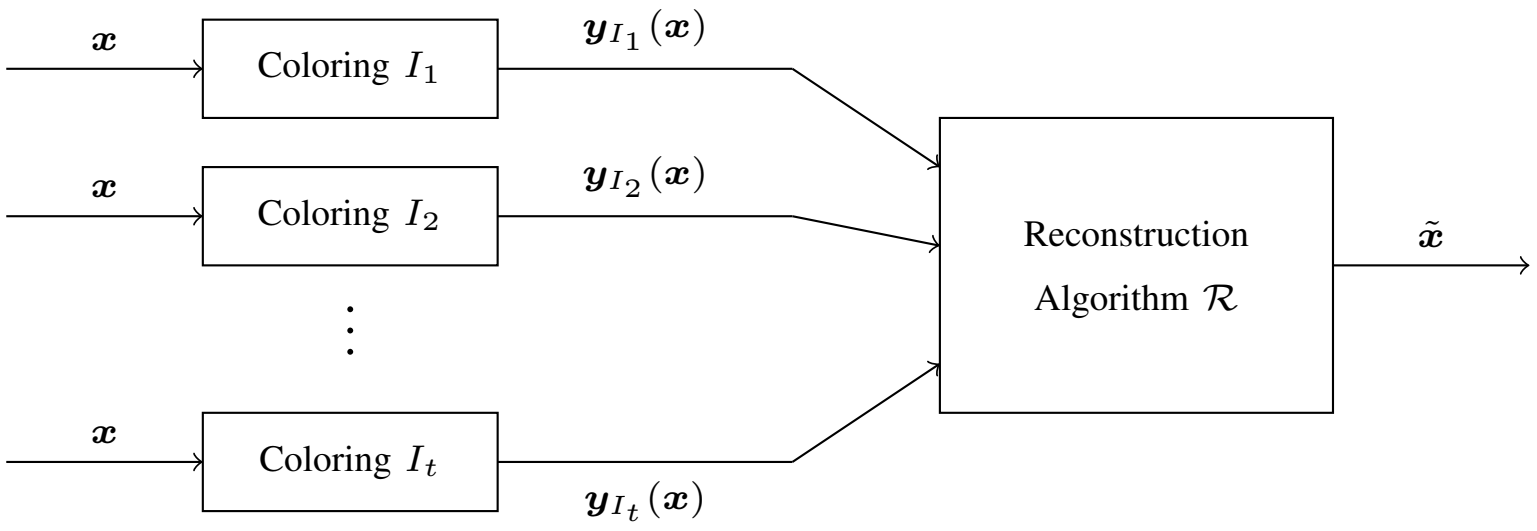

For a given coloring profile $\profile$ of size $t$, the model considers the $t$ coloring channels for the same input sequence $\bfx \in \alphabet_q^n$. We call $\bfx$ the \emph{input} and the $\profile$-colored subsequence $\bfy_{\profile}(\bfx)$ of the whole profile the \emph{$\profile$-output} of $\bfx$, or simply the \emph{output} when $\profile$ is clear from the context, and we say that $\bfx$ \emph{produces} $\bfy_{\profile}(\bfx)$. Thus $\setoutput_{q}^{(n)}(\profile)$ is the set of $\profile$-outputs of the inputs of length $n$.
Figure \ref{fig:diagram_coloringsChannel} illustrates this model for a coloring profile $\profile = (\coloring_1, \ldots, \coloring_t) \in \allprofiles^{(t)}(\alphabet_q)$ of size $t$.
Besides the deletions due to the colorings, we do not consider any other error in the transmission of the input sequence $\bfx \in \alphabet_q^n$. The goal then is to determine when $\bfx$ can be uniquely reconstructed from the $\profile$-colored subsequence $\bfy_{\profile}(\bfx)$ and, when this is not possible for every input, to determine the largest number of inputs that can be distinguished by their outputs.

If a sequence $\bfx \in \alphabet_q^n$ can be uniquely reconstructed from $\bfy_{\profile}(\bfx)$, that is, if $\bfy_{\profile}(\bfx') \neq \bfy_{\profile}(\bfx)$ for every $\bfx' \in \alphabet_q^n \setminus \set{\bfx}$, we say that the sequence $\bfx$ is \textit{$\profile$-reconstructible}. Here, the length $n$ of the input is known to the receiver. For instance, for the profile $\profile=(\alphabet_q)$, which consists of the single coloring $\alphabet_q$, we obtain $\bfy_{\profile}(\bfx) = \bfx$ for every $\bfx\in\alphabet_q^n$, so every sequence is $\profile$-reconstructible. On the other hand, if $\profile$ is a $1$-coloring profile with colorings $\coloring_j = \set{a_j}$, then $\bfy_{\profile}(\bfx)$ only reveals the number of occurrences of each $a_j$ in $\bfx$, but no information about the order of the entries. Hence, for $n \geq 2$, the only $\profile$-reconstructible sequences are the constant sequences $(a, \ldots, a)$ with $a \in \set{a_1, \ldots, a_t}$, together with $(b, \ldots, b)$ if $b$ is the only symbol of $\alphabet_q$ that lies in no coloring.

Ideally, every $\bfx \in \alphabet_q^n$ is $\profile$-reconstructible. This leads to the first problem we study.
\begin{problem}\label{problem:coloring_achieving_maxCapacity}
    Given an alphabet $\alphabet_q$ of size $q$ and two positive integers $n$ and $t$, characterize the coloring profiles $\profile = (\coloring_1, \ldots, \coloring_t) \in \allprofiles^{(t)}$ for which every input sequence $\bfx \in \alphabet_q^n$ is $\profile$-reconstructible.
\end{problem}
We will address Problem \ref{problem:coloring_achieving_maxCapacity} in Section \ref{sec:reconstructability}. Additionally, for $c$-coloring profiles we give a characterization in terms of design theory.
Once an answer is found to Problem \ref{problem:coloring_achieving_maxCapacity}, it is interesting to understand how many colorings are needed to fulfill the characterization: the smallest size of a profile that fulfills it, and the size beyond which every profile fulfills it. That leads to the following problem which we will additionally cover in Section \ref{sec:reconstructability}.
\begin{problem}\label{problem:tmin}
    Let $q$ and $c$ be positive integers with $2 \leq c \leq q$.
    \begin{enumerate}
        \item Find the smallest number $\tmin(q, c)$ for which there exists a $c$-coloring profile $\profile$ of size $\tmin(q, c)$ that allows for unique reconstruction of every input sequence.
        \item Find the smallest number $\Tmin(q, c)$ such that every $c$-coloring profile $\profile$ of size $\Tmin(q,c)$ allows for unique reconstruction of every input sequence.
    \end{enumerate}
\end{problem}
More formally, for an alphabet $\alphabet_q$ and $2 \leq c \leq q$, we define
\begin{align}
    \tmin(q, c) := \min\Big\{t\in \NN_{>0} \;\Big|\; &\text{there exists } \ \profile \in \setprofiles{c}^{(t)}(\alphabet_q) \ \text{s.t.} \ \text{for every $n \in \NN_{>0}$}, \nonumber\\
    &\text{every $\bfx \in \alphabet_q^n$ is $\profile$-reconstructible}\Big\}, \quad \text{and}\\
    \Tmin(q, c) := \min\Big\{t\in \NN_{>0} \;\Big|\; &\text{for every $\profile \in \setprofiles{c}^{(t)}(\alphabet_q)$ and every $n \in \NN_{>0}$}, \nonumber\\
    &\text{every $\bfx \in \alphabet_q^n$ is $\profile$-reconstructible}\Big\}.
\end{align}

We will see in Section~\ref{sec:reconstructability} that $\Tmin(q,c) \leq \binom{q}{c}$, so that $\setprofiles{c}^{(t)}(\alphabet_q) \neq \emptyset$ for $t = \Tmin(q,c)$, and hence $\tmin(q, c) \leq \Tmin(q,c)$. If $c = q$ the only $c$-coloring is $\alphabet_q$, so the channel is deletion-free (i.e., $\bfy_{(\alphabet_q)}(\bfx) = \bfx$) and hence $\tmin(q,q) = \Tmin(q,q) = 1$. Additionally, $\tmin(q, c)$ and $\Tmin(q, c)$ are only defined for $c \geq 2$, since for $c=1$ and $q\geq2$ we can never reconstruct all the sequences over the alphabet $\alphabet_q$. The existence of $\tmin(q, c)$ and $\Tmin(q, c)$ for $c \geq 2$ will be clear from Theorem \ref{thm:covering_pairs} in Section \ref{sec:reconstructability}.

\medskip

The rate and the capacity of $t$ joint coloring channels allow us to understand the reconstruction performance given any input sequence $\bfx \in \alphabet_q^n$.
Given a coloring profile $\profile$ over an alphabet $\alphabet_q$, the information rate and capacity of the coloring profile $\profile$ over $\alphabet_q$, respectively, are defined as
\begin{align}\label{equ:capacity_c-coloring}
    \rateN(q, \profile) &:= \frac{1}{n}\log_2\left(\card{\setoutput_q^{(n)}(\profile)}\right), \\
    \capacity{q, \profile} &:= \limsup_{n \rightarrow \infty} \rateN(q, \profile).
\end{align}
These quantities have a direct coding interpretation. A code $\mathcal{A} \subseteq \alphabet_q^n$ allows unique reconstruction of each of its codewords if and only if $\bfy_{\profile}$ is injective on $\mathcal{A}$. Choosing one input for every output gives such a code of size $\card{\setoutput_q^{(n)}(\profile)}$, and no such code can be larger. Hence $\rateN(q, \profile)$ is the largest rate of a code of length $n$ whose codewords can be uniquely reconstructed from their $\profile$-outputs, and $\capacity{q, \profile}$ is the zero-error capacity of the $t$ joint coloring channels.

Additionally, since $\card{\setoutput_q^{(n)} (\profile)} \leq \card{\alphabet_q^n }= q^n$ for any $\profile$ and any $n\in \NN_{>0}$, we have that $\rateN(q, \profile), \capacity{q, \profile} \leq \log_2(q)$. In particular, every $\bfx \in \alphabet_q^n$ is $\profile$-reconstructible if and only if $\rateN(q, \profile) = \log_2(q)$.
Thus, we study the following problem.
\begin{problem}\label{problem:info_rate}
    Given a coloring profile $\profile = (\coloring_1, \ldots, \coloring_t) \in \allprofiles^{(t)}(\alphabet_q)$, and a positive integer $n$, find the information rate $\rateN(q, \profile)$ and the capacity $\capacity{q, \profile}$.
\end{problem}
We give a complete answer to Problem~\ref{problem:info_rate} in Section~\ref{sec:clique_capacity}, where we derive an exact recursion for the number of outputs of every profile and express the capacity through the smallest positive root of a polynomial. Section~\ref{sec:computing} addresses the computation of this polynomial, Section~\ref{sec:capacity} gives explicit expressions for specific families of profiles, and Section~\ref{sec:design} studies the design problem that we state at the end of this section.

As a first step, we show that the capacity is an actual limit. Note that, for a coloring profile $\profile$, any sequence $\bfx = (x_1, \ldots, x_n) \in \alphabet_q^n$ with $n \geq 2$, and any $1\leq i\leq n-1$, we can write the output of $\bfx$ as a concatenation of outputs, taken coordinate-wise, as follows
\begin{align}\label{equ:concat_output}
    \bfy_{\profile}(\bfx) = \left(\bfy_{\profile} (x_1, \ldots, x_i ) \st \bfy_{\profile} (x_{i+1}, \ldots, x_n )\right) .
\end{align}
This property implies that the sequence $n \mapsto \card{\setoutput_q^{(n)}(\profile)}$ is submultiplicative as summarized in Lemma \ref{lemma:submultiplicative_Sq} below.
\begin{lemma}\label{lemma:submultiplicative_Sq}
    Let $\alphabet_q$ be a $q$-ary alphabet, $\profile$ a coloring profile over $\alphabet_q$, and $n \geq 2$ a positive integer. Then for any $1 \leq i \leq n-1$ we have
    \begin{align}
        \card{\setoutput_{q}^{(n)}(\profile)} \leq \card{\setoutput_{q}^{(i)}(\profile)} \card{\setoutput_{q}^{(n-i)}(\profile)}.
    \end{align}
\end{lemma}
\begin{proof}
   We define the following map
    \begin{align}
        \begin{array}{cccc}
            \Phi: & \setoutput_{q}^{(i)}(\profile) \times \setoutput_{q}^{(n-i)}(\profile) & \longrightarrow & \setoutput_{q}^{(n)}(\profile) \\
             & (\bfu, \bfv) & \longmapsto & (\bfu \st \bfv),
        \end{array}
    \end{align}
    where the concatenation is taken coordinate-wise. We denote by $\bfx_{[a:b]} := (x_a, \ldots , x_b)$, for $1 \leq a \leq b \leq n$. The map is well defined, since for $\bfu = \bfy_{\profile}(\bfx)$ and $\bfv = \bfy_{\profile}(\bfx')$ with $\bfx \in \alphabet_q^i$ and $\bfx' \in \alphabet_q^{n-i}$, we have $(\bfu \st \bfv) = \bfy_{\profile}(\bfx \st \bfx') \in \setoutput_{q}^{(n)}(\profile)$ by~\eqref{equ:concat_output}. Moreover, the map $\Phi$ is surjective, since every $\bfy_{\profile}(\bfx) \in \setoutput_{q}^{(n)}(\profile)$ satisfies $\bfy_{\profile}(\bfx) = \Phi\left(\bfy_{\profile}(\bfx_{[1:i]}), \bfy_{\profile}(\bfx_{[i+1:n]})\right)$ by~\eqref{equ:concat_output}. Hence, the desired result follows.
\end{proof}

By Lemma~\ref{lemma:submultiplicative_Sq}, we can show that the capacity $\capacity{q, \profile}$ is an actual limit.
\begin{corollary}\label{cor:capacity_limit}
    Let $\alphabet_q$ be a $q$-ary alphabet and $\profile = (\coloring_1, \ldots, \coloring_t)$ a coloring profile of $\alphabet_q$. Then it holds that
    \begin{align}
        \capacity{q, \profile} = \lim_{n \rightarrow \infty} \rateN(q, \profile) = \inf_{n \in \NN_{>0}} \rateN(q, \profile).
    \end{align}
\end{corollary}
\begin{proof}
    Let $a_n = \log_2 \card{\setoutput_q^{(n)}(\profile)}$ for $n \geq 1$. Since $\card{\setoutput_q^{(n)}(\profile)} \geq 1$, the numbers $a_n$ are non-negative, and by Lemma~\ref{lemma:submultiplicative_Sq}, $a_{i+j} \leq a_i + a_j$ for all $i, j \geq 1$, that is, the sequence $(a_n)_{n \geq 1}$ is subadditive. By Fekete's lemma \cite[Lemma 4.1.7]{LindMarcus1995}, the limit $\lim_{n \rightarrow \infty} a_n/n$ exists and equals $\inf_{n \in \NN_{>0}} a_n/n$. Since $\rateN(q, \profile) = a_n/n$, we conclude that $\capacity{q, \profile} = \lim_{n \rightarrow \infty} \rateN(q, \profile) = \inf_{n \in \NN_{>0}} \rateN(q, \profile)$.
\end{proof}

Given a coloring profile $\profile = (\coloring_1, \ldots, \coloring_t) \in \allprofiles^{(t)}$, we denote
\begin{align}
    \cup\profile := \bigcup_{j = 1}^t \coloring_j.
\end{align}
\begin{example}
    Consider the alphabet $\alphabet_{4} = \set{0, 1, 2, 3}$ and the profile $\profile = (\set{0, 1, 2}, \set{2, 3})$. Then, we have that
    \begin{align}
        \cup\profile = \set{0, 1, 2}\cup \set{2, 3} = \set{0, 1, 2, 3}.
    \end{align}
    For the profile $\profile' = (\set{0, 1}, \set{1, 2})$ over $\alphabet_4$, on the other hand, $\cup\profile' = \set{0, 1, 2} \neq \alphabet_4$, and the symbol $3$ is deleted by every coloring.
\end{example}
Symbols outside $\cup\profile$ are deleted by every coloring, so they carry no information. The following proposition shows that removing them from the alphabet does not change the capacity.

\begin{proposition}\label{rem:not_covering}
    Let $\profile$ be a coloring profile over $\alphabet_q$, write $\alphabet'=\cup\profile$ and $q'=\card{\alphabet'}$, and view $\profile$ as a profile over $\alphabet'$. Then, $\capacity{q,\profile}=\capacity{q',\profile}$.  Moreover, if $q'<q$, then for every $n\geq 0$,
    \begin{align}
    \card{\setoutput_q^{(n)}(\profile)}=\sum_{m=0}^{n}\card{\setoutput_{q'}^{(m)}(\profile)}.
    \end{align}
\end{proposition}
\begin{proof}
    Indeed, every input over $\alphabet'$ is also an input over $\alphabet_q$, so $\card{\setoutput_{q'}^{(n)}(\profile)}\le\card{\setoutput_q^{(n)}(\profile)}$. Conversely, the entries of an input $\bfx\in\alphabet_q^n$ that lie outside $\alphabet'$ are deleted by every coloring, so the output of $\bfx$ equals the output of the subsequence of $\bfx$ of its entries in $\alphabet'$, which is a sequence over $\alphabet'$ of some length $m\le n$. Moreover, appending a fixed symbol of $\alphabet'$ to the inputs of length $m$ maps distinct outputs to distinct outputs, so $\card{\setoutput_{q'}^{(m)}(\profile)}\le\card{\setoutput_{q'}^{(n)}(\profile)}$ for $m\le n$. Hence
    \begin{align}
        \card{\setoutput_{q'}^{(n)}(\profile)}\le\card{\setoutput_q^{(n)}(\profile)}\le\sum_{m=0}^{n}\card{\setoutput_{q'}^{(m)}(\profile)}\le(n+1)\card{\setoutput_{q'}^{(n)}(\profile)}.
    \end{align}
    Taking $\log_2$ and dividing by $n$ gives
    \begin{align}
        \frac1n\log_2\card{\setoutput_{q'}^{(n)}(\profile)}\le\frac1n\log_2\card{\setoutput_q^{(n)}(\profile)}\le\frac1n\log_2(n+1)+\frac1n\log_2\card{\setoutput_{q'}^{(n)}(\profile)}.
    \end{align}
    We now take the limit as $n\to\infty$. By Corollary~\ref{cor:capacity_limit}, the left-hand side tends to $\capacity{q',\profile}$. Since $\frac1n\log_2(n+1)\to0$, the right-hand side tends to $\capacity{q',\profile}$ as well. Hence, by the sandwich theorem, the middle term tends to $\capacity{q',\profile}$, that is, $\capacity{q,\profile}=\capacity{q',\profile}$.
    
    For the second part, assume that $q'<q$. As shown above, the output of every $\bfx\in\alphabet_q^n$ equals the output of the subsequence $\bfx'$ of its entries in $\alphabet'$, whose length $m$ satisfies $0\le m\le n$. Conversely, every sequence over $\alphabet'$ of length $m\le n$ is such a subsequence of some input of length $n$, obtained by appending $n-m$ copies of a symbol of $\alphabet_q\setminus\alphabet'$. Hence $\setoutput_q^{(n)}(\profile)$ is the union of the sets $\setoutput_{q'}^{(m)}(\profile)$ for $0\le m\le n$. These sets are pairwise disjoint. Indeed, every $a\in\alphabet'$ lies in some coloring $\coloring_j$ with $a\in\coloring_j$, so the number of occurrences of $a$ in $\bfx'$ can be read off from $\bfy_{\coloring_j}(\bfx')$, and hence the output determines $m$. This proves the identity.
\end{proof}

\begin{lemma}\label{lem:singletons}
    Let $\profile$ be a coloring profile over $\alphabet_q$ that contains at least one coloring of size at least $2$, and let $\profile'$ be the profile obtained from $\profile$ by deleting all the $1$-colorings. Then $\capacity{q,\profile}=\capacity{q,\profile'}$. Moreover, if every symbol of a $1$-coloring of $\profile$ also lies in another coloring of $\profile$, then $\card{\setoutput_q^{(n)}(\profile)}=\card{\setoutput_q^{(n)}(\profile')}$ for every $n\geq 0$.
\end{lemma}
\begin{proof}
    Assume that $\profile = (\coloring_1, \ldots , \coloring_t)$ consists of $k$ $1$-colorings, for some $1 \leq k \leq t-1$, and $t-k$ colorings of size at least $2$. Reordering the colorings only permutes the
    components of the outputs, so it changes neither the
    number of outputs nor the capacity. Thus, without loss of generality let $\coloring_1, \ldots, \coloring_k$ be $1$-colorings, so that $\profile' = (\coloring_{k+1}, \ldots, \coloring_t)$. Let $A=\set{a \in \alphabet_q \st a\notin\cup\profile'}$ be the set of the symbols of the $1$-colorings that lie
    in no other coloring of $\profile$.

    For $\bfx\in\alphabet_q^n$, the output $\bfy_{\profile'}(\bfx)$ consists of the last $t-k$ components of $\bfy_{\profile}(\bfx)$, so the function that maps $\bfy_{\profile}(\bfx)$ to $\bfy_{\profile'}(\bfx)$ is well defined and onto $\setoutput_q^{(n)}(\profile')$. Every other component is of the form $\bfy_{\set{a}}(\bfx)=(a,\ldots,a)$, and only records the number of occurrences of $a$ in $\bfx$. If $a\notin A$, then $a\in\coloring_j$ for some $j>k$, and this number can be read off from $\bfy_{\coloring_j}(\bfx)$. Hence $\bfy_{\profile}(\bfx)$ is determined by $\bfy_{\profile'}(\bfx)$ together with the numbers of occurrences of the symbols of $A$ in $\bfx$, each of which lies in $\set{0,\ldots,n}$. Therefore,
    \begin{align}
        \card{\setoutput_q^{(n)}(\profile')}
        \le\card{\setoutput_q^{(n)}(\profile)}
        \le(n+1)^{\card{A}}
        \card{\setoutput_q^{(n)}(\profile')}.
    \end{align}
    If $A=\emptyset$, this proves the identity. In general, taking $\log_2$, dividing by $n$ and letting $n\to\infty$, Corollary~\ref{cor:capacity_limit} and $\frac{\card{A}}{n}\log_2(n+1)\to 0$ give $\capacity{q,\profile}=\capacity{q,\profile'}$.
\end{proof}

By Proposition~\ref{rem:not_covering}, we may replace the alphabet by $\cup\profile$ without changing the capacity, and the exact number of outputs over $\alphabet_q$ follows from the numbers of outputs over $\cup\profile$. Hence, from Section~\ref{sec:clique_capacity} on, we assume that $\profile=(\coloring_1,\ldots,\coloring_t)$ is a coloring profile over $\alphabet_q$ with $\cup\profile=\alphabet_q$, unless stated otherwise.  Moreover, by Lemma~\ref{lem:singletons}, colorings of size $1$ do not change the capacity, so all the capacity results below also hold when they are removed.

By Corollary~\ref{cor:capacity_limit}, the limit
\begin{align*}
\theta_{\profile}=\lim_{n\to\infty}\card{\setoutput_q^{(n)}(\profile)}^{1/n}=2^{\capacity{q,\profile}}
\end{align*}
exists, and by Proposition~\ref{rem:not_covering} it does not depend on $q$ as long as $\cup\profile\subseteq\alphabet_q$. We call $\theta_{\profile}$ the \emph{growth rate} of $\profile$. The number of outputs of the inputs of length $n$ grows like $\theta_{\profile}^n$ up to factors that are subexponential in $n$, and the capacity is $\capacity{q,\profile}=\log_2\theta_{\profile}$. From Section~\ref{sec:clique_capacity} on, we state the results in terms of the growth rate, which is the natural quantity for the polynomials that determine it.

Finally, we consider the design of a profile. If a profile does not cover every pair of distinct symbols, its growth rate is smaller than $q$, and we would like to choose its colorings so that the growth rate is as large as possible. The growth rate of a profile depends only on its colorings, and renaming the symbols does not change it. Hence, in the design problem we do not fix the alphabet, and we rename the symbols of every profile $\profile$ so that $\cup\profile=\alphabet_q$, where $q=\card{\cup\profile}$. From now on we drop the alphabet from the notation, and write $\setprofiles{c}^{(t)}$ for the set of the $c$-coloring profiles $\profile$ of size $t$ with $\cup\profile=\alphabet_q$ for some $q$.

\begin{definition}\label{def:design}
Let $t\ge2$ and $c\ge2$ be integers. The \emph{largest growth rate} of $t$ colorings of size $c$ is
\begin{align*}
\Theta(t,c)=\max_{\profile\in\setprofiles{c}^{(t)}}\theta_{\profile},
\end{align*}
and the set of the \emph{optimal profiles} is
\begin{align*}
\mathcal O(t,c)=\set{\profile\in\setprofiles{c}^{(t)}\suchthat\theta_{\profile}=\Theta(t,c)}.
\end{align*}
\end{definition}

Every profile $\profile\in\setprofiles{c}^{(t)}$ has $c\le\card{\cup\profile}\le tc$, so the set $\setprofiles{c}^{(t)}$ is finite, the maximum exists and $\mathcal O(t,c)$ is non-empty. The largest capacity of $t$ colorings of size $c$ is $\log_2\Theta(t,c)$.

\begin{problem}\label{problem:design}
Given integers $t\ge2$ and $c\ge2$, find the largest growth rate $\Theta(t,c)$ and the set $\mathcal O(t,c)$ of the optimal profiles.
\end{problem}

In Problem~\ref{problem:design} the alphabet is not fixed. A profile in $\setprofiles{c}^{(t)}$ may use any number of symbols between $c$ and $tc$, and its capacity does not depend on the size of a larger alphabet that contains them. In protein identification, however, the symbols are amino acids, so a profile can use at most $20$ distinct symbols. The design problem with at most $q$ distinct symbols, for a given $q$ such as $q=20$, is a different problem. We do not study it in this paper, and it remains open. A uniform sunflower with $t$ colorings of size $c$ and core size $x$ uses $tc-(t-1)x$ symbols, so our results on the best uniform sunflower carry over to this problem only when this number is at most $q$ for an optimal core size $x$.

\section{Unique Reconstructibility}\label{sec:reconstructability}
Considering the scenario in Figure \ref{fig:diagram_coloringsChannel}, a fundamental question is the unique reconstructibility of sequences (see Problem~\ref{problem:coloring_achieving_maxCapacity}). That is, given an alphabet $\alphabet_q$ and a coloring profile $\profile$ of size $t$, what input sequences are $\profile$-reconstructible? Ideally, all inputs $\bfx \in \alphabet_q^n$, or almost all of them, are $\profile$-reconstructible.
In this section, we answer Problem \ref{problem:coloring_achieving_maxCapacity} by characterizing the profiles that achieve the maximum information rate $\rateN(q, \profile) = \log_2(q)$, i.e., for which every input is uniquely reconstructible (Theorem~\ref{thm:covering_pairs}). With this characterization, we are then able to discuss the values $\tmin$ and $\Tmin$ of Problem \ref{problem:tmin}. We start with the following definition.
\begin{definition}\label{def:pairs_covered}
    Given an alphabet $\alphabet_q$ and a coloring profile $\profile = (\coloring_1, \ldots, \coloring_t)$, for any distinct $a, b \in \alphabet_q$, we say that $\set{a, b}$ is \emph{covered} by $\profile$ if there exists $i \in \set{1, \ldots, t}$ such that $\set{a, b} \subseteq \coloring_i$. We denote the set of all pairs covered by $\profile$ by $\cover{\profile}$.
\end{definition}

\begin{example}\label{ex:pairs_covered}
    Consider $\profile = (\set{0, 1, 2}, \set{1, 3})$ over $\alphabet_4 = \set{0, 1, 2, 3}$. Then, the set of pairs covered by $\profile$ is
    \begin{align}
        \cover{\profile} = \set{\set{0,1}, \set{0, 2}, \set{1, 2}, \set{1,3}}.
    \end{align}
    The pairs $\set{0,3}$ and $\set{2,3}$ are not covered. For instance, the inputs $(0,3)$ and $(3,0)$ both produce the output $\big((0),(3)\big)$, so neither of them is $\profile$-reconstructible.
\end{example}

\begin{theorem}\label{thm:covering_pairs}
    Let $\profile$ be a coloring profile over $\alphabet_q$. It holds that $\capacity{q, \profile} = \log_2(q)$ and $\rateN(q, \profile) = \log_2(q)$ for all $n\in\NN_{>0}$ if and only if every pair of distinct symbols of $\alphabet_q$ is covered by $\profile$.
\end{theorem}
\begin{proof}
    For the first direction, assume that every pair of distinct symbols of $\alphabet_q$ is covered by $\profile$. We prove by induction on $n$ the statement $Q(n)$: for every two distinct $\bfx, \bfx' \in \alphabet_q^n$, we have $\bfy_{\profile}(\bfx) \neq \bfy_{\profile}(\bfx')$.
    For the base of the induction, $n = 1$, let $x, x' \in \alphabet_q$ with $x \neq x'$. There exists $i \in \set{1, \ldots , t}$ such that $x, x' \in \coloring_i$, so $\bfy_{\coloring_i}(x) = (x) \neq (x') = \bfy_{\coloring_i}(x')$, and therefore $\bfy_{\profile}(x) \neq \bfy_{\profile}(x')$.
    For the induction step, assume that $Q(n)$ holds for some $n\geq 1$, and let $\bfx, \bfx' \in \alphabet_q^{n+1}$ be distinct. We write
    \begin{align}
        \bfx = (a, \bfx^{(n)}) \quad \text{and} \quad \bfx' = (a', \bfx'^{(n)}),
    \end{align}
    where $a, a' \in \alphabet_q$ and $\bfx^{(n)}, \bfx'^{(n)} \in \alphabet_q^n$.
    If $a \neq a'$, let $\coloring_i$ be a coloring of $\profile$ with $a, a' \in \coloring_i$. Then the first entry of $\bfy_{\coloring_i}(\bfx)$ is $a$ and the first entry of $\bfy_{\coloring_i}(\bfx')$ is $a'$, so $\bfy_{\coloring_i}(\bfx) \neq \bfy_{\coloring_i}(\bfx')$, and hence $\bfy_{\profile}(\bfx) \neq \bfy_{\profile}(\bfx')$.
    If $a = a'$, then $\bfx^{(n)} \neq \bfx'^{(n)}$, and by $Q(n)$, $\bfy_{\profile}(\bfx^{(n)}) \neq \bfy_{\profile}(\bfx'^{(n)})$. By \eqref{equ:concat_output},
    \begin{align}
        \bfy_{\profile}(\bfx) = \left(\bfy_{\profile}(a) \st \bfy_{\profile}(\bfx^{(n)})\right) \quad \text{and} \quad \bfy_{\profile}(\bfx') = \left(\bfy_{\profile}(a) \st \bfy_{\profile}(\bfx'^{(n)})\right).
    \end{align}
    In every coordinate, both outputs start with the same prefix, namely the corresponding coordinate of $\bfy_{\profile}(a)$. Removing this prefix yields $\bfy_{\profile}(\bfx^{(n)})$ and $\bfy_{\profile}(\bfx'^{(n)})$, respectively. Since these differ, we also have $\bfy_{\profile}(\bfx) \neq \bfy_{\profile}(\bfx')$. This proves $Q(n+1)$. Hence every input is $\profile$-reconstructible, and $\rateN(q, \profile) = \log_2(q)$ for every $n \in \NN_{>0}$.

    For the second direction, assume that there are two distinct symbols $a, b \in \alphabet_q$ such that $\set{a,b} \not\in \cover{\profile}$.
    For $n\ge2$, let $\bfx, \bfx' \in \set{a,b}^n$ be distinct such that both contain the same number of $a$'s and $b$'s. Let $n_a$ and $n_b$ denote the number of $a$'s and $b$'s, respectively.
    For every $j\in\set{1,\ldots,t}$ we have
    \begin{align}
        \bfy_{\coloring_j}(\bfx) = \bfy_{\coloring_j}(\bfx') =
        \begin{cases}
            \underbrace{(a, \ldots, a)}_{n_a} & \text{if } a\in \coloring_j , \\
            \underbrace{(b, \ldots, b)}_{n_b} & \text{if } b \in \coloring_j , \\
            (\ ) & \text{if } a, b \not\in \coloring_j,
        \end{cases}
    \end{align}
    which implies that $\bfy_{\profile}(\bfx) = \bfy_{\profile}(\bfx')$.
    Thus, for every $n\ge2$ there exist sequences which are not $\profile$-reconstructible, and $\rateN(q, \profile) < \log_2(q)$.
    By Corollary \ref{cor:capacity_limit}, we have that $\capacity{q, \profile} = \inf_{n \in \NN_{>0}} \rateN(q, \profile)$. Thus, $\capacity{q, \profile} = \log_2(q)$ if and only if $\rateN(q, \profile) = \log_2(q)$ for every $n\in\NN_{>0}$, which holds if and only if every pair of distinct symbols of $\alphabet_q$ is covered by $\profile$.
\end{proof}
Theorem~\ref{thm:covering_pairs} can also be derived from the projection lemma of Cori and Perrin~\cite[Proposition~1.1]{cori1985automates}, see also~\cite[Proposition~2.1]{diekert1997partial}, which states when two words have the same projections onto a family of subalphabets.

The proof gives two further facts. First, if some pair is not covered, then $\rateN(q, \profile) < \log_2(q)$ for every $n \geq 2$, and hence, by Corollary~\ref{cor:capacity_limit}, the capacity is strictly smaller than the maximum, $\capacity{q, \profile} \leq \mathcal{R}_2(q, \profile) < \log_2(q)$. Second, the proof answers Problem~\ref{problem:coloring_achieving_maxCapacity} for each fixed $n \geq 2$: every input of length $n$ is $\profile$-reconstructible if and only if $\profile$ covers every pair. For $n = 1$ the condition is weaker: every input of length $1$ is $\profile$-reconstructible if and only if at most one symbol of $\alphabet_q$ lies outside $\cup\profile$.

Hence, by choosing a coloring profile $\profile$ that covers every pair, unique reconstruction is guaranteed for any input sequence. For any $c \geq 2$, the coloring profile consisting of all $\binom{q}{c}$ $c$-subsets of $\alphabet_q$ covers every pair. Moreover, every $c$-coloring profile of size $\binom{q}{c}$ consists of all $c$-colorings of $\alphabet_q$, in some order. Therefore, $\tmin(q,c)$ and $\Tmin(q,c)$ are well-defined for any $2\le c\le q$, and it holds that $\tmin \leq \Tmin \leq \binom{q}{c}$.

In design theory, $c$-coloring profiles satisfying the condition of Theorem \ref{thm:covering_pairs} are commonly known as $(q, c, 2)$-\textit{covering designs} with distinct blocks (see, for instance, \cite{mills1992coverings}), which are defined in the following way.
\begin{definition}\label{def:covering_design}
    Let $\mathcal{P}$ be a set of $q$ points, and let $\mathcal{B}$ be a collection of $c$-subsets of $\mathcal{P}$, called blocks. The pair $(\mathcal{P}, \mathcal{B})$ is a \textit{$(q, c, 2)$-covering design} if every two distinct points are contained together in at least one block.
\end{definition}
This definition extends to general $(\nu, k, \tau)$-covering designs, in which every $\tau$-subset of points is contained in at least one block. The smallest number $C(\nu,k,\tau)$ of blocks of a $(\nu, k, \tau)$-covering design, called the covering number, has been widely studied (see, for instance, \cite{gordon1995new,mills1992coverings,moore1896tactical} for an overview) and computed for many values of $\nu, k$ and $\tau$. Schönheim \cite{schonheim1964coverings} proved the classical lower bound
\begin{align}\label{eq:lowerbound_tmin}
    C(\nu, k, \tau) \geq \ceil{\tfrac{\nu}{k}\ceil{\tfrac{\nu-1}{k-1} \cdots \ceil{\tfrac{\nu-\tau+1}{k-\tau+1}}}}.
\end{align}
By Theorem~\ref{thm:covering_pairs}, a $c$-coloring profile allows unique reconstruction of every input if and only if its colorings form a $(q, c, 2)$-covering design. A covering design of minimum size has no repeated blocks, since removing a repeated block leaves a covering design. For $\nu = q$, $k = c$ and $\tau = 2$, the bound in \eqref{eq:lowerbound_tmin} therefore yields the following corollary.
\begin{corollary}\label{cor:achieving_2_or_q-1}
    Given integers $q$ and $c$ with $2\leq c \leq q$, we have that $\tmin(q, c) = C(q, c, 2)$. In particular,
    \begin{align}
        \tmin(q, c) &\geq \ceil{\tfrac{q}{c}\ceil{\tfrac{q-1}{c-1}}}.\label{eq:lowerbound_tmin_ourcase}
    \end{align}
\end{corollary}
The bound in \eqref{eq:lowerbound_tmin_ourcase} is attained in several cases. For $c = 2$, every $2$-coloring covers exactly one pair, so $\tmin(q,2) = \binom{q}{2}$. For $c = q-1$ with $q \geq 3$, a profile of one or two $(q-1)$-colorings leaves out at most two symbols $a$ and $b$, and it does not cover $\set{a,b}$ (if only one symbol is left out, choose $b$ arbitrarily). On the other hand, three distinct $(q-1)$-colorings leave out three distinct symbols, and every pair avoids one of them. Hence $\tmin(q, q-1) = 3$. For $c = 3$, the bound is attained for every $q$ \cite{fort1958minimal}. For $q \equiv 1, 3 \pmod 6$ the optimal coverings are the Steiner triple systems \cite{reiss1859ueber,moore1896tactical}. For $c = 4$, it is attained for every $q \notin \set{7, 9, 10, 19}$, while $C(q,4,2)$ exceeds the bound by $1$ for $q \in \set{7, 9, 10}$ and by $2$ for $q = 19$ \cite{gordon2007coverings}. For $c = 5$, the covering numbers are known except for a small number of values of $q$ \cite{gordon2007coverings}.
Upper bounds on covering numbers were later studied in \cite{bluskov1998new,etzion1995bounds,gordon1995new,nurmela1993upper}. This reduces the first question of Problem~\ref{problem:tmin} to the determination of the covering numbers $C(q,c,2)$, a well-studied problem that we do not pursue further in this paper.

With the characterization of Theorem \ref{thm:covering_pairs}, we determine $\Tmin(q,c)$ for every $2 \leq c \leq q$ in Theorem \ref{thm:t_max}, which answers the second question of Problem \ref{problem:tmin}.
\begin{theorem}\label{thm:t_max}
    Let $q$ and $c$ be integers with $2 \leq c \leq q$. The smallest $t$ such that every $c$-coloring profile of size $t$ over $\alphabet_q$ allows unique reconstruction of every input sequence is
    \begin{align}\label{eq:Tmin}
        \Tmin(q, c) = \binom{q}{c} - \binom{q-2}{c-2} + 1 = \binom{q-1}{c} + \binom{q-2}{c-1} + 1.
    \end{align}
    In particular, $\Tmin(q,2) = \binom{q}{2}$, $\Tmin(q,q-1) = 3$ for $q \geq 3$, and $\Tmin(q,q) = 1$.
\end{theorem}
\begin{proof}
    By Theorem \ref{thm:covering_pairs}, a $c$-coloring profile allows unique reconstruction of every input sequence, for every $n$, if and only if it covers every pair $\set{a,b} \subseteq \alphabet_q$ of distinct symbols. Let $a, b \in \alphabet_q$ with $a \neq b$. Define the set of colorings over $\alphabet_q$ that do not cover $\{a, b\}$ by
    \begin{align}
        \mathcal{V}_{a, b} = \set{\coloring \in \setcolorings{q,c} \suchthat \set{a, b} \not\subseteq \coloring}.
    \end{align}
    The $c$-colorings that cover $\set{a,b}$ are those that contain both $a$ and $b$, and there are $\binom{q-2}{c-2}$ of them. Hence
    \begin{align}
        \card{\mathcal{V}_{a, b}} = \binom{q}{c} - \binom{q-2}{c-2} =: V,
    \end{align}
    which does not depend on the choice of $\set{a,b}$.

    Let $t \leq V$. Any $t$ distinct elements of $\mathcal{V}_{a,b}$ form a $c$-coloring profile of size $t$ that does not cover $\set{a,b}$, so by Theorem~\ref{thm:covering_pairs} not every input sequence is reconstructible. Hence no $t \leq V$ has the required property, and
    \begin{align}\label{eq:Tmin_lower}
        \Tmin(q, c) \geq V + 1.
    \end{align}

    On the other hand, since $\binom{q-2}{c-2} \geq 1$, we have $V + 1 \leq \binom{q}{c}$, so $c$-coloring profiles of size $V+1$ exist. Let $\profile' = (\coloring'_1, \ldots, \coloring'_{V+1})$ be any $c$-coloring profile. Assume that $\profile'$ fails to cover some pair $\set{a, b}$. Then, for all $i \in \set{1, \ldots, V+1}$, it holds $\coloring'_i \in \mathcal{V}_{a, b}$. Since the colorings are pairwise distinct, we get $V+1 \leq \card{\mathcal{V}_{a, b}} = V$, which is a contradiction. Hence, every $c$-coloring profile of size $V+1$ covers every pair, and
    \begin{align}\label{eq:Tmin_upper}
       \Tmin(q, c) \leq V + 1.
    \end{align}
    Combining \eqref{eq:Tmin_lower} and \eqref{eq:Tmin_upper} yields the first expression in \eqref{eq:Tmin}. The second follows from $\binom{q}{c} = \binom{q-1}{c} + \binom{q-2}{c-1} + \binom{q-2}{c-2}$, which is Pascal's rule applied twice. Substituting $c = 2$, $c = q-1$ and $c = q$ gives the special cases.
\end{proof}

If some pair of symbols is not covered, Theorem~\ref{thm:covering_pairs} shows that not every input can be reconstructed. In Section~\ref{sec:clique_capacity} we determine exactly how many distinct outputs remain.

\section{The Capacity of Coloring Profiles}\label{sec:clique_capacity}

By Theorem~\ref{thm:covering_pairs}, a profile reconstructs every input if and only if it covers every pair of symbols. If some pair $\set{a,b}$ is not covered, then no coloring contains both $a$ and $b$, so the inputs $(\ldots,a,b,\ldots)$ and $(\ldots,b,a,\ldots)$ have the same output, and for $n\ge2$ the number of outputs drops below $q^n$. In this section we compute this number exactly for every profile, and as a consequence its capacity. The answer depends only on the sets of symbols in which no two symbols are covered together. The resulting formula is an instance of a classical result of Cartier and Foata on partially commutative monoids~\cite{CartierFoata1969}. We give a self-contained proof in the language of coloring channels.

Our main result, Theorem~\ref{thm:clique_formula}, shows that the number of outputs of the inputs of length $n$ is an alternating sum of the numbers of outputs of shorter inputs. Consequently, the capacity is determined by the smallest positive root of a polynomial (Theorem~\ref{thm:capacity}).
The proof has two steps. In Subsection~\ref{subsec:first_symbols}, for every set $T$ of symbols, we count the outputs that can be produced by an input that starts with $a$, for every $a\in T$. In Subsection~\ref{subsec:incl_excl} we combine these counts by inclusion and exclusion.
The main role is played by the sets of symbols in which no two symbols are covered together, which are the independent sets of the following graph.

\begin{definition}\label{def:uncov_graph}
Let $\profile$ be a coloring profile over $\alphabet_q$. The \emph{covered graph} of $\profile$ is the graph $\covgraph{\profile}=(V_{\profile},E_{\profile})$ with
\begin{align*}
V_{\profile}=\alphabet_q \quad\text{and}\quad E_{\profile}=\cover{\profile}.
\end{align*}
An \emph{independent set} of $\profile$ is an independent set of $\covgraph{\profile}$, that is, a set $A\subseteq\alphabet_q$ such that $\set{a,b}\notin\cover{\profile}$ for every two distinct $a,b\in A$.
\end{definition}

That is, the vertices of $\covgraph{\profile}$ are the symbols of the alphabet, and its edges are all the pairs of symbols that are covered by $\profile$.
In other words, the symbols of every coloring of $\profile$ are pairwise adjacent in $\covgraph{\profile}$, and $\covgraph{\profile}$ is the union of these complete graphs.

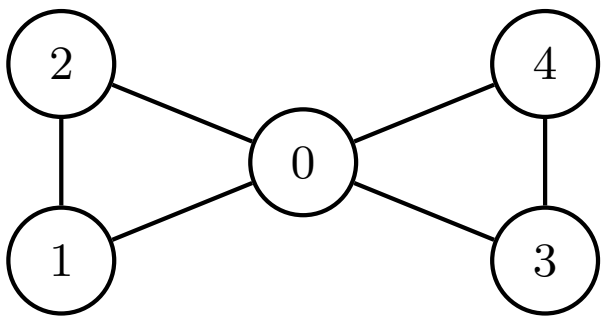
\begin{figure}[htbp]
\centering
\begin{tikzpicture}[font=\small, every node/.style={circle,draw,thick,minimum size=7mm,inner sep=0pt}]
  \node (0) at (1.6,0.65) {$0$};
  \node (1) at (0,0
  ) {$1$};
  \node (2) at (0,1.3) {$2$};
  \node (3) at (3.2,0) {$3$};
  \node (4) at (3.2,1.3) {$4$};
  \draw[thick] (0)--(1)--(2)--(0) (0)--(3)--(4)--(0);
\end{tikzpicture}
\caption{The covered graph of the profile $\profile=\big(\set{0,1,2},\set{0,3,4}\big)$.}
\label{fig:uncov_graph}
\end{figure}

\begin{example}\label{ex:clique_running}
    Consider the profile $\profile=\big(\set{0,1,2},\set{0,3,4}\big)$ over $\alphabet_5=\set{0,1,2,3,4}$. The covered pairs are $\set{0,1}$, $\set{0,2}$, $\set{1,2}$, $\set{0,3}$, $\set{0,4}$ and $\set{3,4}$, and the covered graph $\covgraph{\profile}$ is shown in Figure~\ref{fig:uncov_graph}. The independent sets of $\profile$ are the empty set, the five singletons and the four pairs $\set{1,3}$, $\set{1,4}$, $\set{2,3}$ and $\set{2,4}$.
\end{example}

\subsection{Inputs with Common First Symbols}\label{subsec:first_symbols}

Since the output does not record the relative order of two symbols that are not covered, an output may be produced by inputs that start with different symbols. We therefore consider, for every symbol $a\in\alphabet_q$, the set of outputs of the inputs of length $n\ge1$ that start with $a$,
\begin{align*}
B_a^{(n)}(\profile)=\set{\bfy_{\profile}(\bfx) \suchthat \bfx=(a,x_2,\ldots,x_n)\in\alphabet_q^n},
\end{align*}
and for a set $T\subseteq\alphabet_q$ we write
\begin{align*}
B_T^{(n)}(\profile)=\bigcap_{a\in T}B_a^{(n)}(\profile),
\end{align*}
with $B_{\emptyset}^{(n)}(\profile)=\setoutput_q^{(n)}(\profile)$. That is, $B_T^{(n)}(\profile)$ is the set of outputs $\bfy$ such that for every $a\in T$ there exists an input $\bfx=(a,x_2,\ldots,x_n)\in\alphabet_q^n$ with $\bfy_{\profile}(\bfx)=\bfy$.

\begin{example}\label{ex:first_symbols}
    Consider the profile of Example~\ref{ex:clique_running} and the output $\bfy=\big((1,0,2),(3,0,4)\big)$. The inputs that produce $\bfy$ are
\begin{align*}
(1,3,0,2,4),\quad(1,3,0,4,2),\quad(3,1,0,2,4)\quad\text{and}\quad(3,1,0,4,2).
\end{align*}
Hence $\bfy\in B_1^{(5)}(\profile)$ and $\bfy\in B_3^{(5)}(\profile)$, so $\bfy\in B_{\set{1,3}}^{(5)}(\profile)$. On the other hand, $\bfy\notin B_0^{(5)}(\profile)$, $\bfy\notin B_2^{(5)}(\profile)$ and $\bfy\notin B_4^{(5)}(\profile)$, since no input that produces $\bfy$ starts with $0$, $2$ or $4$.
\end{example}

The first lemma shows that every output in $B_T^{(n)}(\profile)$ is produced by an input that starts with all the symbols of $T$.

\begin{lemma}\label{lm:BT_prefix}
Let $\profile$ be a coloring profile over $\alphabet_q$, let $n\ge1$, let $T=\set{t_1,\ldots,t_r}\subseteq\alphabet_q$, and let $\bfy\in B_T^{(n)}(\profile)$. Then $T$ is an independent set of $\profile$, $r\le n$, and there exists $\bfs\in\alphabet_q^{n-r}$ such that $\bfy_{\profile}\big((t_1,\ldots,t_r,\bfs)\big)=\bfy$.
\end{lemma}

\begin{proof}
For every $1\le j\le r$, since $\bfy\in B_{t_j}^{(n)}(\profile)$, there exists an input $\bfx^{(j)}=(t_j,x^{(j)}_2,\ldots,x^{(j)}_n)$ with $\bfy_{\profile}(\bfx^{(j)})=\bfy$. In particular, for every coloring $\coloring$ of $\profile$ with $t_j\in\coloring$, the first entry of $\bfy_{\coloring}(\bfx^{(j)})$ is $t_j$.

Assume towards a contradiction that $T$ is not an independent set. Then there exist $j\neq j'$ and a coloring $\coloring$ of $\profile$ with $t_j,t_{j'}\in\coloring$. The first entry of $\bfy_{\coloring}(\bfx^{(j)})$ is $t_j$, and the first entry of $\bfy_{\coloring}(\bfx^{(j')})$ is $t_{j'}$. However, $\bfy_{\coloring}(\bfx^{(j)})=\bfy_{\coloring}(\bfx^{(j')})$, since both $\bfx^{(j)}$ and $\bfx^{(j')}$ produce $\bfy$, a contradiction. Hence $T$ is an independent set.

Now let $\bfx\in\alphabet_q^n$ be an input with $\bfy_{\profile}(\bfx)=\bfy$. Since $\cup\profile=\alphabet_q$, every $t_j$ lies in some coloring $\coloring$, so $t_j$ is an entry of $\bfy_{\coloring}(\bfx)=\bfy_{\coloring}(\bfx^{(j)})$, and hence of $\bfx$. Therefore $r\le n$.

Let $\bfs\in\alphabet_q^{n-r}$ be obtained from $\bfx$ by deleting the first occurrence of every $t_j$, and let $\bfx'=(t_1,\ldots,t_r,\bfs)$. Let $\coloring$ be a coloring of $\profile$. Since $T$ is an independent set, either $\coloring\cap T=\set{t_j}$ for some $j$, or $\coloring\cap T=\emptyset$. If $\coloring\cap T=\set{t_j}$, then the first entry of $\bfy_{\coloring}(\bfx)=\bfy_{\coloring}(\bfx^{(j)})$ is $t_j$. Hence $\bfy_{\coloring}(\bfx)=\big(t_j,\bfy_{\coloring}(\bfs)\big)=\bfy_{\coloring}(\bfx')$. If $\coloring\cap T=\emptyset$, then the deleted entries do not lie in $\coloring$. Hence $\bfy_{\coloring}(\bfx)=\bfy_{\coloring}(\bfs)=\bfy_{\coloring}(\bfx')$. Therefore $\bfy_{\profile}(\bfx')=\bfy_{\profile}(\bfx)=\bfy$.
\end{proof}

In particular, if $T$ is not an independent set, or $\card{T}>n$, then $\card{B_T^{(n)}(\profile)}=0$. The second lemma counts the outputs in $B_T^{(n)}(\profile)$ in the remaining case.

\begin{lemma}\label{lm:BT_count}
Let $\profile$ be a coloring profile over $\alphabet_q$, let $n\ge1$, and let $T$ be an independent set of $\profile$ with $\card{T}=r\le n$. Then $\card{B_T^{(n)}(\profile)}=\card{\setoutput_q^{(n-r)}(\profile)}$.
\end{lemma}

\begin{proof}
Write $T=\set{t_1,\ldots,t_r}$. We show that the function
\begin{align*}
f:\setoutput_q^{(n-r)}(\profile)\to B_T^{(n)}(\profile),\qquad f\big(\bfy_{\profile}(\bfs)\big)=\bfy_{\profile}\big((t_1,\ldots,t_r,\bfs)\big)
\end{align*}
is a well-defined bijection. Since $T$ is an independent set, every coloring $\coloring$ contains at most one element of $T$. Since $\bfy_{\coloring}(\bfx)$ is the subsequence of the entries of $\bfx$ that lie in $\coloring$, for every $\bfs\in\alphabet_q^{n-r}$ we have $\bfy_{\coloring}\big((t_1,\ldots,t_r,\bfs)\big)=\big(t_j,\bfy_{\coloring}(\bfs)\big)$ if $\coloring$ contains $t_j$, and $\bfy_{\coloring}\big((t_1,\ldots,t_r,\bfs)\big)=\bfy_{\coloring}(\bfs)$ if $\coloring$ contains no element of $T$. Hence $\bfy_{\profile}(\bfs)$ and $\bfy_{\profile}\big((t_1,\ldots,t_r,\bfs)\big)$ determine each other, so $f$ is well defined and one-to-one. The same computation shows that the output of $(t_1,\ldots,t_r,\bfs)$ does not depend on the order of $t_1,\ldots,t_r$. Hence, for every $j$, it is also the output of an input that starts with $t_j$, so $f$ maps into $B_T^{(n)}(\profile)$.

Finally, by Lemma~\ref{lm:BT_prefix}, every $\bfy\in B_T^{(n)}(\profile)$ is equal to $\bfy_{\profile}\big((t_1,\ldots,t_r,\bfs)\big)=f\big(\bfy_{\profile}(\bfs)\big)$ for some $\bfs\in\alphabet_q^{n-r}$, so $f$ is onto.
\end{proof}

\subsection{Counting by Inclusion and Exclusion}\label{subsec:incl_excl}

We now count the outputs. Every output of an input of length $n\ge1$ lies in $B_a^{(n)}(\profile)$, where $a$ is the first symbol of that input. We use the principle of inclusion and exclusion to count the outputs that lie in none of the sets $B_a^{(n)}(\profile)$, which is zero.

Recall the principle. Let $U$ be a finite set and let $A_1,\ldots,A_q\subseteq U$. For $T\subseteq\set{1,\ldots,q}$ write $A_T=\bigcap_{i\in T}A_i$, with $A_{\emptyset}=U$. Then the number of elements of $U$ that lie in none of the sets $A_i$ is
\begin{align}
\Big|U\setminus\bigcup_{i=1}^{q}A_i\Big|=\sum_{T\subseteq\set{1,\ldots,q}}(-1)^{\card{T}}\card{A_T}.
\end{align}
The right-hand side counts every element $u\in U$ once for every set $T$ with $u\in A_T$, and these multiplicities cancel out by the identity $\sum_{k=0}^{m}(-1)^k\binom{m}{k}=0$ for $m\ge1$.

We apply the principle with $U=\setoutput_q^{(n)}(\profile)$ and the sets $B_a^{(n)}(\profile)$, $a\in\alphabet_q$, so that the intersections are the sets $B_T^{(n)}(\profile)$ counted in Lemmas~\ref{lm:BT_prefix} and~\ref{lm:BT_count}. Since this count depends on the independent set $T$ only through its size, the result depends only on the number of independent sets of every size.

\begin{definition}\label{def:cliquenum}
Let $\profile$ be a coloring profile over $\alphabet_q$. For $k\ge0$, denote by $\cliquenum{k}(\profile)$ the number of independent sets of $\profile$ of size $k$. In particular, $\cliquenum{0}(\profile)=1$, counting the empty set, $\cliquenum{1}(\profile)=q$, and $\cliquenum{k}(\profile)=0$ for $k>q$.
\end{definition}

\begin{theorem}\label{thm:clique_formula}
Let $\profile=(\coloring_1,\ldots,\coloring_t)$ be a coloring profile over $\alphabet_q$, and set $\card{\setoutput_q^{(m)}(\profile)}=0$ for $m<0$. Then for every $n\ge1$,
\begin{align}
\card{\setoutput_q^{(n)}(\profile)}=\sum_{k=1}^{q}(-1)^{k+1}\cliquenum{k}(\profile)\,\card{\setoutput_q^{(n-k)}(\profile)}.
\end{align}
\end{theorem}

\begin{proof}
Let $n\ge1$. Every $\bfy\in\setoutput_q^{(n)}(\profile)$ lies in some $B_a^{(n)}(\profile)$. Hence, by the principle of inclusion and exclusion,
\begin{align}
0=\sum_{T\subseteq\alphabet_q}(-1)^{\card{T}}\card{B_T^{(n)}(\profile)}.
\end{align}
If $T$ is not an independent set, or $\card{T}>n$, then $\card{B_T^{(n)}(\profile)}=0$ by Lemma~\ref{lm:BT_prefix}. If $T$ is an independent set with $\card{T}\le n$, then $\card{B_T^{(n)}(\profile)}=\card{\setoutput_q^{(n-\card{T})}(\profile)}$ by Lemma~\ref{lm:BT_count}, and this also holds for $T=\emptyset$. Since $\card{\setoutput_q^{(m)}(\profile)}=0$ for $m<0$, we get $\card{B_T^{(n)}(\profile)}=\card{\setoutput_q^{(n-\card{T})}(\profile)}$ for every independent set $T$. Grouping the independent sets by their sizes,
\begin{align}
0=\sum_{k=0}^{q}(-1)^k\cliquenum{k}(\profile)\,\card{\setoutput_q^{(n-k)}(\profile)}.
\end{align}
Separating the term $k=0$, where $\cliquenum{0}(\profile)=1$, proves the theorem.
\end{proof}

\begin{example}\label{ex:clique_counts}
    Consider the profile $\profile=\big(\set{0,1,2},\set{0,3,4}\big)$ over $\alphabet_5$ of Example~\ref{ex:clique_running}. By the independent sets listed there, $\cliquenum{1}(\profile)=5$, $\cliquenum{2}(\profile)=4$ and $\cliquenum{k}(\profile)=0$ for $k\ge3$. Hence Theorem~\ref{thm:clique_formula} gives, for every $n\ge2$,
    \begin{align}
        \card{\setoutput_5^{(n)}(\profile)} = 5\card{\setoutput_5^{(n-1)}(\profile)} - 4\card{\setoutput_5^{(n-2)}(\profile)},
    \end{align}
    with the initial conditions $\card{\setoutput_5^{(0)}(\profile)}=1$ and $\card{\setoutput_5^{(1)}(\profile)}=5$. Solving the recursion gives $\card{\setoutput_5^{(n)}(\profile)}=\frac{4^{n+1}-1}{3}$ for every $n\ge0$.
\end{example}

By Theorem~\ref{thm:clique_formula}, the number of outputs depends on the profile only through the numbers $\cliquenum{k}(\profile)$.

\begin{corollary}\label{cor:cover_equal}
Let $\profile$ and $\profile'$ be coloring profiles over $\alphabet_q$. If $\cliquenum{k}(\profile)=\cliquenum{k}(\profile')$ for every $k$, then $\card{\setoutput_q^{(n)}(\profile)}=\card{\setoutput_q^{(n)}(\profile')}$ for every $n\ge0$. In particular, $\theta_{\profile}=\theta_{\profile'}$.
\end{corollary}

\begin{proof}
The numbers $\card{\setoutput_q^{(n)}(\profile)}$ and $\card{\setoutput_q^{(n)}(\profile')}$ satisfy the same recursion of Theorem~\ref{thm:clique_formula} with the same initial conditions, so they are equal for every $n$.
\end{proof}

In particular, if $\cover{\profile}=\cover{\profile'}$, then $\covgraph{\profile}=\covgraph{\profile'}$, and Corollary~\ref{cor:cover_equal} applies. This was also obtained in~\cite[Theorem~9]{yu2026capacity}. The converse does not hold, as the following example shows.

\begin{figure}[htbp]
\centering
\begin{tikzpicture}[font=\small, every node/.style={circle,draw,thick,minimum size=7mm,inner sep=0pt}]
  \begin{scope}
    \node (0) at (0,0) {$0$};
    \node (1) at (1.5,0) {$1$};
    \node (2) at (0.75,1.2) {$2$};
    \node (3) at (-1.4,0) {$3$};
    \node (4) at (2.9,0) {$4$};
    \draw[thick] (0)--(1)--(2)--(0) (0)--(3) (1)--(4);
    \node[draw=none] at (0.75,-1.5) {(a) $\covgraph{\profile}$};
  \end{scope}
  \begin{scope}[xshift=6.5cm]
    \node (0) at (0,0) {$0$};
    \node (1) at (1.2,0.75) {$1$};
    \node (4) at (2.4,0) {$4$};
    \node (2) at (1.2,-0.75) {$2$};
    \node (3) at (-1.4,0) {$3$};
    \draw[thick] (0)--(1)--(4)--(2)--(0) (0)--(3);
    \node[draw=none] at (0.6,-1.5) {(b) $\covgraph{\profile'}$};
  \end{scope}
\end{tikzpicture}
\caption{The covered graphs of the profiles (a) $\profile=\big(\set{0,1,2},\set{0,3},\set{1,4}\big)$ and (b) $\profile'=\big(\set{0,1},\set{0,2},\set{0,3},\set{1,4},\set{2,4}\big)$.}
\label{fig:same_kappa}
\end{figure}
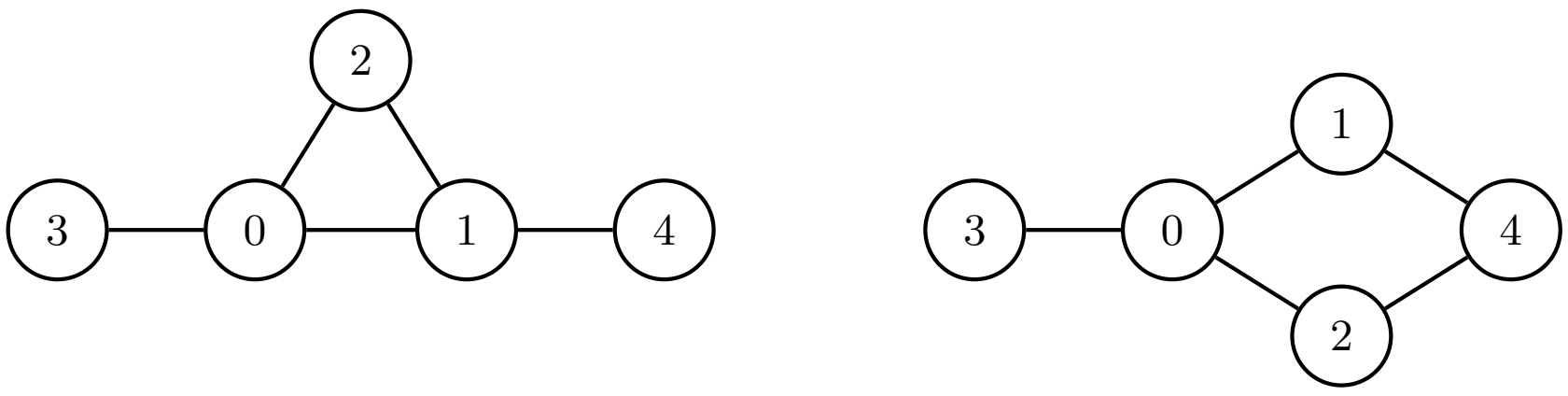

\begin{example}\label{ex:same_kappa}
Consider the profiles
\begin{align*}
\profile=\big(\set{0,1,2},\set{0,3},\set{1,4}\big)\quad\text{and}\quad\profile'=\big(\set{0,1},\set{0,2},\set{0,3},\set{1,4},\set{2,4}\big)
\end{align*}
over $\alphabet_5$. Their covered graphs are shown in Figure~\ref{fig:same_kappa}. These graphs are not isomorphic, since only $\covgraph{\profile}$ contains a triangle. The independent sets of the two profiles are as follows.
\begin{center}
\renewcommand{\arraystretch}{1.3}
\begin{tabular}{c|l|l|c}
$k$ & independent sets of $\profile$ & independent sets of $\profile'$ & $\cliquenum{k}(\profile)=\cliquenum{k}(\profile')$\\\hline
$1$ & $\set{0},\set{1},\set{2},\set{3},\set{4}$ & $\set{0},\set{1},\set{2},\set{3},\set{4}$ & $5$\\
$2$ & $\set{0,4},\set{1,3},\set{2,3},\set{2,4},\set{3,4}$ & $\set{0,4},\set{1,2},\set{1,3},\set{2,3},\set{3,4}$ & $5$\\
$3$ & $\set{2,3,4}$ & $\set{1,2,3}$ & $1$
\end{tabular}
\end{center}
Hence $\cliquenum{k}(\profile)=\cliquenum{k}(\profile')$ for every $k$, and by Corollary~\ref{cor:cover_equal}, the two profiles have the same number of outputs for every $n$, and the same growth rate.
\end{example}

Moreover, the number of outputs is monotone in the set of covered pairs, as also observed in~\cite[Corollary~10]{yu2026capacity}.

\begin{proposition}\label{cl:cover_monotone}
Let $\profile$ and $\profile'$ be coloring profiles over $\alphabet_q$ in which every coloring has size at least $2$. If $\cover{\profile}\subseteq\cover{\profile'}$, then $\card{\setoutput_q^{(n)}(\profile)}\le\card{\setoutput_q^{(n)}(\profile')}$ for every $n\ge0$. In particular, $\theta_{\profile}\le\theta_{\profile'}$.
\end{proposition}

\begin{proof}
Let $\coverprofile$ be the profile whose colorings are the pairs in $\cover{\profile}$, that is, $\coverprofile=(\set{a,b})_{\set{a,b}\in\cover{\profile}}$, and define $\coverprofile'$ similarly for $\profile'$. Every symbol lies in a coloring of $\profile$ of size at least $2$, so it lies in some pair of $\cover{\profile}$, and hence $\cup\coverprofile=\alphabet_q$. Moreover, $\cover{\coverprofile}=\cover{\profile}$, so $\covgraph{\coverprofile}=\covgraph{\profile}$ and $\cliquenum{k}(\coverprofile)=\cliquenum{k}(\profile)$ for every $k$. Hence, by Corollary~\ref{cor:cover_equal}, $\card{\setoutput_q^{(n)}(\profile)}=\card{\setoutput_q^{(n)}(\coverprofile)}$ and $\card{\setoutput_q^{(n)}(\profile')}=\card{\setoutput_q^{(n)}(\coverprofile')}$ for every $n$.

Since $\cover{\profile}\subseteq\cover{\profile'}$, every coloring of $\coverprofile$ is a coloring of $\coverprofile'$. Hence, for every input $\bfx$, the $\coverprofile$-output $\bfy_{\coverprofile}(\bfx)$ consists of some of the components of the $\coverprofile'$-output $\bfy_{\coverprofile'}(\bfx)$. Therefore, the function that maps $\bfy_{\coverprofile'}(\bfx)$ to $\bfy_{\coverprofile}(\bfx)$ is well defined and onto $\setoutput_q^{(n)}(\coverprofile)$, and
\begin{align*}
\card{\setoutput_q^{(n)}(\profile)}=\card{\setoutput_q^{(n)}(\coverprofile)}\le\card{\setoutput_q^{(n)}(\coverprofile')}=\card{\setoutput_q^{(n)}(\profile')}.
\end{align*}
The inequality of the growth rates follows from the definition of the growth rate.
\end{proof}

Theorem~\ref{thm:clique_formula} computes the number of outputs for every length $n$, while the growth rate is an asymptotic quantity. It is determined by the following polynomial, whose coefficients are, up to sign, the coefficients of the recursion of Theorem~\ref{thm:clique_formula}.

\begin{definition}\label{def:gf_poly}
Let $\profile$ be a coloring profile over $\alphabet_q$. The \emph{independence polynomial} of $\profile$ is
\begin{align}
P_\profile(z)=\sum_{k\ge0}(-1)^k\cliquenum{k}(\profile)z^k.
\end{align}
\end{definition}

That is, $P_\profile(z)=I(\covgraph{\profile},-z)$, where $I(G,x)$ is the independence polynomial of a graph $G$, whose coefficient of $x^k$ is the number of independent sets of size $k$ in $G$.

\begin{theorem}\label{thm:capacity}
Let $\profile$ be a coloring profile over $\alphabet_q$. Then $P_\profile(z)$ has a positive root, and if $\rho$ is its smallest positive root, then
\begin{align*}
\theta_{\profile}=1/\rho\quad\text{and}\quad\capacity{q,\profile}=\log_2(1/\rho).
\end{align*}
\end{theorem}

\begin{proof}
Write $s_m=\card{\setoutput_q^{(m)}(\profile)}$, with $s_m=0$ for $m<0$ as in Theorem~\ref{thm:clique_formula}, and let $G(z)=\sum_{n\ge0}s_nz^n$ be the generating function of the numbers of outputs. Multiplying gives
\begin{align*}
P_\profile(z)\,G(z)=\sum_{n\ge0}\Big(\sum_{k=0}^{q}(-1)^k\cliquenum{k}(\profile)\,s_{n-k}\Big)z^n.
\end{align*}
For $n=0$ the coefficient of $z^0$ is $\cliquenum{0}(\profile)s_0=1$, and for $n\ge1$ the coefficient of $z^n$ is $0$ by Theorem~\ref{thm:clique_formula}. Hence $G(z)=1/P_\profile(z)$. This is a special case of the correspondence between linear recursions with constant coefficients and rational generating functions~\cite[Theorem~4.1.1]{stanley2011enumerative}, in which the initial conditions $s_0=1$ and $s_m=0$ for $m<0$ give the numerator $1$.

Hence $G(z)$ is a rational function whose poles are exactly the roots of $P_\profile(z)$. Since $s_n\ge1$ for every $n$, the series $G(z)$ is not a polynomial, so $P_\profile(z)$ is not constant, and the radius of convergence $R$ of $G(z)$ is the smallest modulus of a root of $P_\profile(z)$. Since the coefficients of $G(z)$ are non-negative, Pringsheim's theorem~\cite[Theorem~IV.6]{flajolet2009analytic} shows that $z=R$ is a singularity of $G(z)$, that is, $P_\profile(R)=0$. Hence $R$ is a positive root of $P_\profile(z)$, and since every positive root has modulus at least $R$, we get $R=\rho$. Finally, by the exponential growth formula~\cite[Theorem~IV.7]{flajolet2009analytic}, $\limsup_{n\to\infty}s_n^{1/n}=1/\rho$, and therefore, by the definition of the capacity,
\begin{align*}
\theta_{\profile}=\limsup_{n\to\infty}s_n^{1/n}=1/\rho\quad\text{and}\quad\capacity{q,\profile}=\limsup_{n\to\infty}\frac1n\log_2 s_n=\log_2(1/\rho).
\end{align*}
\end{proof}

Goldwurm and Santini~\cite{goldwurm2000clique} showed moreover that $\rho$ is the unique root of $P_\profile(z)$ of smallest modulus. Equivalently, $\theta_{\profile}$ is the largest positive root of $\theta^qP_\profile(1/\theta)$, which is the characteristic polynomial of the recursion of Theorem~\ref{thm:clique_formula}. More generally, if $P_\profile(z)$ has degree at most $d$, then for $\theta>0$ the number $1/\theta$ is a root of $P_\profile(z)$ if and only if $\theta$ is a root of $\theta^dP_\profile(1/\theta)$, so $\theta_{\profile}$ is the largest positive root of $\theta^dP_\profile(1/\theta)$.

\begin{example}\label{ex:clique_capacity}
    Consider the profile $\profile=\big(\set{0,1,2},\set{0,3,4}\big)$ over $\alphabet_5$ of Example~\ref{ex:clique_running}. By Example~\ref{ex:clique_counts}, the independence polynomial is
    \begin{align}
        P_{\profile}(z)=1-5z+4z^2=(1-z)(1-4z),
    \end{align}
    whose smallest positive root is $\rho=\tfrac14$. Hence, by Theorem~\ref{thm:capacity}, $\theta_{\profile}=4$ and
    \begin{align}
        \capacity{5, \profile} = \log_2 4 = 2.
    \end{align}
\end{example}

\section{Computing the Capacity}\label{sec:computing}
By Theorem~\ref{thm:capacity}, the capacity of a profile is determined by its independence polynomial. The covered graph has a vertex for every symbol, so summing over its independent sets takes time exponential in the size $q$ of the alphabet. In this section we group the symbols by the set of colorings that contain them. Symbols in the same group are pairwise covered and are covered with the same other symbols, so they play the same role in the independent sets. This gives a formula for the independence polynomial as a sum over a graph with at most $2^t-1$ vertices, and an algorithm that computes it with $O(2^t\cdot q\cdot t)$ operations. The same formula is the starting point for the families of Section~\ref{sec:capacity} and for the bounds of Section~\ref{sec:design}. We then show that, in general, computing the capacity is \#P-hard, so that an algorithm that is polynomial in both $q$ and $t$ is not expected. Throughout this section, $\profile=(\coloring_1,\ldots,\coloring_t)$ and $[t]=\set{1,\ldots,t}$.


\subsection{Signatures}\label{subsec:signatures}

\begin{definition}\label{def:signature}
The \emph{signature} of a symbol $a\in\alphabet_q$ is the set
\begin{align*}
J(a)=\set{j\in[t]\suchthat a\in\coloring_j}
\end{align*}
of the indices of the colorings that contain $a$. For a non-empty set $J\subseteq[t]$, the \emph{weight} $w_J$ is the number of symbols $a\in\alphabet_q$ with $J(a)=J$. We call $J$ a signature of $\profile$ if $w_J\ge1$. The \emph{signature graph} $\siggraph{\profile}$ is the graph whose vertices are the signatures of $\profile$, in which two distinct signatures are adjacent if they intersect, and in which every vertex $J$ carries the weight $w_J$.
\end{definition}

Since $\cup\profile=\alphabet_q$, every signature is non-empty, so $\profile$ has at most $\min\set{q,2^t-1}$ signatures, and the weights of all the signatures sum to $q$. Two distinct symbols $a$ and $b$ are covered if and only if some coloring contains both of them, that is, if and only if $J(a)\cap J(b)\ne\emptyset$. In particular, the symbols with the same signature are pairwise covered, and they are covered with the same other symbols. Hence the signature graph is obtained from the covered graph $\covgraph{\profile}$ by merging every set of symbols with the same signature into a single vertex, whose weight is the number of merged symbols.

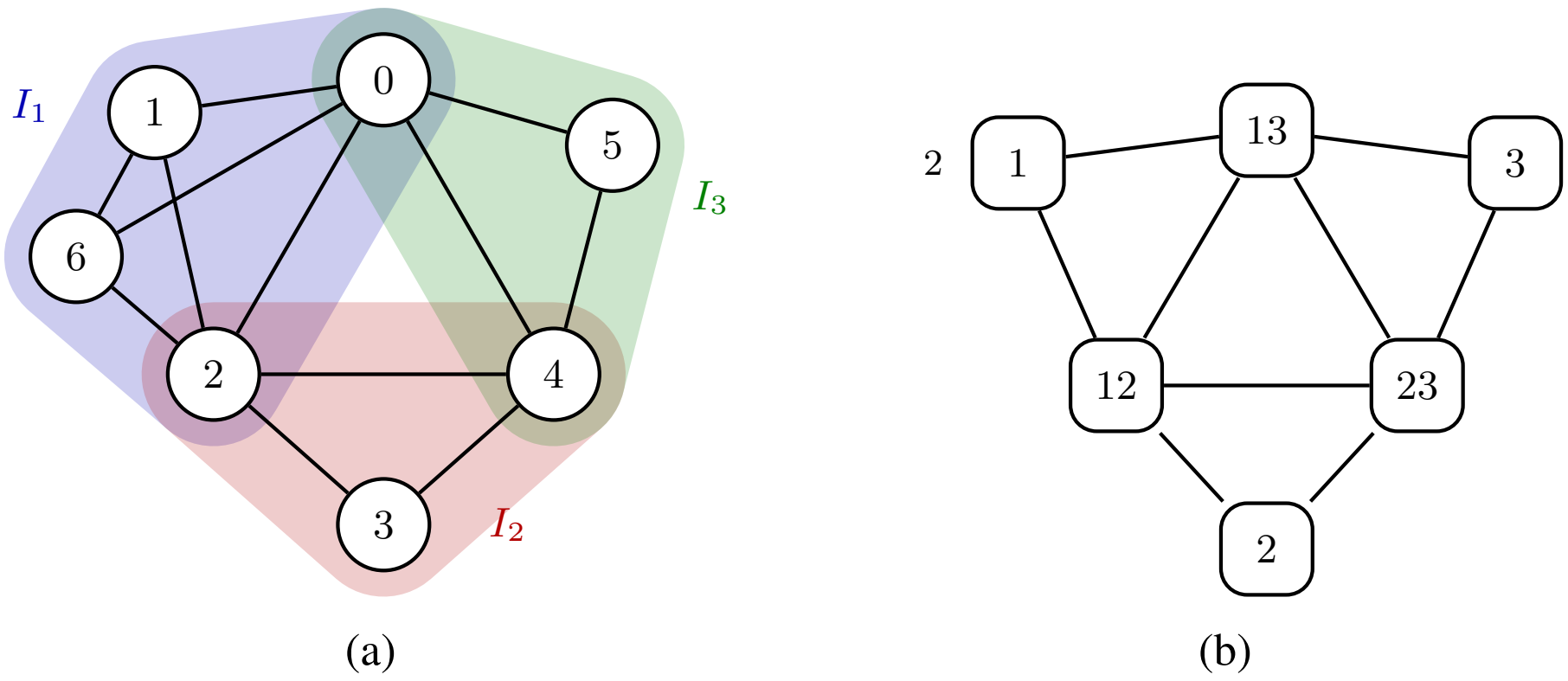
\begin{figure}[htbp]
\centering
\begin{tabular}{@{}c@{\hspace{10mm}}c@{}}
\begin{tabular}[b]{@{}c@{}}
\begin{tikzpicture}[font=\small, every node/.style={circle,draw,thick,minimum size=7mm,inner sep=0pt,fill=white}]
  \coordinate (c0) at (0,1.5); \coordinate (c2) at (-1.3,-0.75); \coordinate (c4) at (1.3,-0.75);
  \coordinate (c1) at (-1.75,1.25); \coordinate (c6) at (-2.35,0.15); \coordinate (c3) at (0,-1.9); \coordinate (c5) at (1.75,1.0);
  \begin{scope}[transparency group,opacity=0.2]
    \draw[line width=11mm,line join=round,blue!70!black,fill=blue!70!black] (c0)--(c1)--(c6)--(c2)--cycle;
  \end{scope}
  \begin{scope}[transparency group,opacity=0.2]
    \draw[line width=11mm,line join=round,red!70!black,fill=red!70!black] (c2)--(c3)--(c4)--cycle;
  \end{scope}
  \begin{scope}[transparency group,opacity=0.2]
    \draw[line width=11mm,line join=round,green!50!black,fill=green!50!black] (c0)--(c5)--(c4)--cycle;
  \end{scope}
  \node (0) at (c0) {$0$}; \node (2) at (c2) {$2$}; \node (4) at (c4) {$4$};
  \node (1) at (c1) {$1$}; \node (6) at (c6) {$6$}; \node (3) at (c3) {$3$}; \node (5) at (c5) {$5$};
  \draw[thick] (0)--(1) (0)--(2) (0)--(6) (1)--(2) (1)--(6) (2)--(6);
  \draw[thick] (2)--(3) (2)--(4) (3)--(4);
  \draw[thick] (0)--(4) (0)--(5) (4)--(5);
  \node[draw=none,fill=none,blue!70!black] at (-2.7,1.3) {$\coloring_1$};
  \node[draw=none,fill=none,red!70!black] at (0.95,-1.9) {$\coloring_2$};
  \node[draw=none,fill=none,green!50!black] at (2.5,0.6) {$\coloring_3$};
\end{tikzpicture}\\[1mm](a)\end{tabular}
&
\begin{tabular}[b]{@{}c@{}}
\begin{tikzpicture}[font=\small, every node/.style={rounded corners=2mm,draw,thick,minimum size=7mm,inner sep=1pt,fill=white}]
  \node (s13) at (0,1.2) {$13$};
  \node (s12) at (-1.15,-0.75) {$12$};
  \node (s23) at (1.15,-0.75) {$23$};
  \node (s1) at (-1.9,0.95) {$1$};
  \node (s2) at (0,-2.0) {$2$};
  \node (s3) at (1.9,0.95) {$3$};
  \draw[thick] (s12)--(s13)--(s23)--(s12) (s1)--(s12) (s1)--(s13) (s2)--(s12) (s2)--(s23) (s3)--(s23) (s3)--(s13);
  \node[draw=none,fill=none,font=\footnotesize] at (-2.55,0.95) {$2$};
\end{tikzpicture}\\[1mm](b)\end{tabular}
\end{tabular}
\caption{(a) The covered graph of the profile $\profile=\big(\set{0,1,2,6},\set{2,3,4},\set{0,4,5}\big)$. Every coloring is a clique, and is shaded in its own color. (b) Its signature graph. A vertex is labelled by the elements of its signature, for instance $13$ stands for $\set{1,3}$. The weight of $\set{1}$ is $2$, since $J(1)=J(6)=\set{1}$, and the other weights are $1$.}
\label{fig:algorithm}
\end{figure}

\begin{example}\label{ex:signatures}
Consider the profile $\profile=\big(\set{0,1,2,6},\set{2,3,4},\set{0,4,5}\big)$ over $\alphabet_7$, whose covered graph is shown in Figure~\ref{fig:algorithm}(a). Here
\begin{align*}
J(1)=J(6)=\set{1},\quad J(3)=\set{2},\quad J(5)=\set{3},\quad J(2)=\set{1,2},\quad J(4)=\set{2,3},\quad J(0)=\set{1,3}.
\end{align*}
Hence $\profile$ has six signatures. The signature $\set{1}$ has the weight $2$, and the other five signatures have the weight $1$. The signature graph is shown in Figure~\ref{fig:algorithm}(b). The three signatures of size $2$ pairwise intersect, and every signature of size $1$ is adjacent to the two signatures of size $2$ that contain it.
\end{example}

In Lemma~\ref{lm:signature_formula} we show that the independence polynomial of $\profile$ is determined by the signature graph. In the statement, a \emph{family of pairwise disjoint sets} is a set $\mathcal J=\set{J_1,\ldots,J_k}$ of non-empty subsets of $[t]$ with $J_i\cap J_{i'}=\emptyset$ for $i\ne i'$, including the empty family, and we write $\cup\mathcal J=J_1\cup\cdots\cup J_k$.

\begin{lemma}\label{lm:signature_formula}
Let $\profile=(\coloring_1,\ldots,\coloring_t)$ be a coloring profile over $\alphabet_q$. Then
\begin{align*}
P_\profile(z)=\sum_{\mathcal J}\ \prod_{J\in\mathcal J}\big(-w_Jz\big),
\end{align*}
where the sum runs over all the families $\mathcal J$ of pairwise disjoint non-empty subsets of $[t]$.
\end{lemma}

\begin{proof}
Let $B$ be an independent set of $\profile$. Every two distinct symbols $a,b\in B$ are not covered, so $J(a)\cap J(b)=\emptyset$. Since signatures are non-empty, the signatures of the symbols of $B$ are pairwise distinct, and $\mathcal J(B)=\set{J(a)\suchthat a\in B}$ is a family of $\card B$ pairwise disjoint sets. Conversely, let $\mathcal J$ be a family of pairwise disjoint non-empty sets. If we choose, for every $J\in\mathcal J$, one of the $w_J$ symbols with signature $J$, the chosen symbols have pairwise disjoint signatures, so they form an independent set $B$ with $\mathcal J(B)=\mathcal J$ and $\card B=\card{\mathcal J}$, and every independent set $B$ with $\mathcal J(B)=\mathcal J$ arises in this way exactly once. Hence the independent sets $B$ with $\mathcal J(B)=\mathcal J$ contribute $(-z)^{\card{\mathcal J}}\prod_{J\in\mathcal J}w_J$ to $P_\profile(z)$. If some $J\in\mathcal J$ has $w_J=0$, no independent set $B$ has $\mathcal J(B)=\mathcal J$, and the contribution of $\mathcal J$ is $0$. Summing over all the families gives the formula.
\end{proof}

Only the families that consist of signatures of $\profile$ contribute to the sum, and these are exactly the independent sets of the signature graph. Thus Lemma~\ref{lm:signature_formula} states that $P_\profile(z)$ is the independence polynomial of the signature graph, where every vertex $J$ is counted with the multiplicity $w_J$.

\begin{example}\label{ex:signature_formula}
Consider again the profile $\profile=\big(\set{0,1,2,6},\set{2,3,4},\set{0,4,5}\big)$ of Example~\ref{ex:signatures}, whose signature graph is shown in Figure~\ref{fig:algorithm}(b). The families of pairwise disjoint signatures of $\profile$, grouped by their number of sets, are the following.
\begin{center}
\renewcommand{\arraystretch}{1.3}
\begin{tabular}{c|>{\raggedright\arraybackslash}p{0.5\linewidth}|c}
$k$ & families of $k$ pairwise disjoint signatures & $\sum\prod_{J\in\mathcal J}w_J$\\\hline
$0$ & the empty family & $1$\\
$1$ & $\set{\set1}$, $\set{\set2}$, $\set{\set3}$, $\set{\set{1,2}}$, $\set{\set{2,3}}$, $\set{\set{1,3}}$ & $2+1+1+1+1+1=7$\\
$2$ & $\set{\set1,\set2}$, $\set{\set1,\set3}$, $\set{\set2,\set3}$, $\set{\set1,\set{2,3}}$, $\set{\set2,\set{1,3}}$, $\set{\set3,\set{1,2}}$ & $2+2+1+2+1+1=9$\\
$3$ & $\set{\set1,\set2,\set3}$ & $2$
\end{tabular}
\end{center}
No family has four sets, since four pairwise disjoint non-empty subsets of $[3]$ do not exist. By Lemma~\ref{lm:signature_formula},
\begin{align*}
P_\profile(z)=1-7z+9z^2-2z^3.
\end{align*}
For instance, the family $\set{\set1,\set{2,3}}$ corresponds to the $2\cdot1=2$ independent sets $\set{1,4}$ and $\set{4,6}$, since the symbols with the signature $\set1$ are $1$ and $6$, and the only symbol with the signature $\set{2,3}$ is $4$.
\end{example}

The signatures of size $1$ play a special role. A symbol with the signature $\set j$ lies only in $\coloring_j$, and we call it a \emph{private} symbol of $\coloring_j$. We write $p_j=w_{\set j}$ for the number of private symbols of $\coloring_j$. The other symbols lie in at least two colorings, and we call them and their signatures \emph{shared}. Grouping the private symbols in Lemma~\ref{lm:signature_formula} gives the following form, which we use for the families of Section~\ref{sec:capacity} and for the bounds of Section~\ref{sec:design}.

\begin{corollary}\label{cor:block_formula}
Let $\profile=(\coloring_1,\ldots,\coloring_t)$ be a coloring profile over $\alphabet_q$. Then
\begin{align*}
P_\profile(z)=\sum_{\mathcal J}\ \prod_{J\in\mathcal J}\big(-w_Jz\big)\prod_{j\in[t]\setminus\cup\mathcal J}\big(1-p_jz\big),
\end{align*}
where the sum runs over all the families $\mathcal J$ of pairwise disjoint subsets of $[t]$ of size at least $2$.
\end{corollary}

\begin{proof}
Every family of pairwise disjoint non-empty subsets of $[t]$ is the union of a unique family $\mathcal J$ of pairwise disjoint sets of size at least $2$ and a unique set of singletons $\set j$ with $j\in[t]\setminus\cup\mathcal J$. For a fixed $\mathcal J$, the set of these singletons is an arbitrary subset $S\subseteq[t]\setminus\cup\mathcal J$, and
\begin{align*}
\sum_{S\subseteq[t]\setminus\cup\mathcal J}\ \prod_{j\in S}\big(-p_jz\big)=\prod_{j\in[t]\setminus\cup\mathcal J}\big(1-p_jz\big).
\end{align*}
Substituting this in Lemma~\ref{lm:signature_formula} gives the formula.
\end{proof}

In particular, if every symbol is private, that is, if the colorings are pairwise disjoint, then only the empty family remains and $P_\profile(z)=\prod_{j=1}^t(1-\card{\coloring_j}z)$.

A second consequence concerns profiles that split into parts with disjoint alphabets. It is not needed for the algorithm or for the hardness result below, but we use it in Sections~\ref{sec:capacity} and~\ref{sec:design}. Let $[t]=T_1\sqcup\cdots\sqcup T_k$ with non-empty sets $T_\ell$, and for every $\ell$ let $\profile_\ell=(\coloring_j)_{j\in T_\ell}$ and $A_\ell=\cup\profile_\ell$. If the sets $A_1,\ldots,A_k$ are pairwise disjoint, we call $\profile$ the \emph{disjoint union} of the profiles $\profile_1,\ldots,\profile_k$, where $\profile_\ell$ is a profile over $A_\ell$. In Corollary~\ref{cor:disjoint} we show that its independence polynomial is the product of the polynomials of the parts, so its growth rate is the largest growth rate of a part.

\begin{corollary}\label{cor:disjoint}
Let $\profile$ be the disjoint union of $\profile_1,\ldots,\profile_k$. Then
\begin{align*}
P_\profile(z)=\prod_{\ell=1}^kP_{\profile_\ell}(z)\quad\text{and}\quad\theta_{\profile}=\max_{1\le\ell\le k}\theta_{\profile_\ell}.
\end{align*}
\end{corollary}

\begin{proof}
A symbol of $A_\ell$ lies only in colorings $\coloring_j$ with $j\in T_\ell$, so the weight $w_J$ of a set $J\subseteq[t]$ in $\profile$ is $0$ unless $J$ is contained in one of the sets $T_\ell$, and in that case it is the weight of $J$ in $\profile_\ell$. Hence, in Lemma~\ref{lm:signature_formula} for $\profile$, only the families $\mathcal J$ whose sets are contained in the sets $T_\ell$ contribute. Every such family splits uniquely as $\mathcal J=\mathcal J_1\sqcup\cdots\sqcup\mathcal J_k$, where $\mathcal J_\ell$ consists of the sets of $\mathcal J$ that are contained in $T_\ell$, and every choice of families $\mathcal J_\ell$ of pairwise disjoint non-empty subsets of $T_\ell$ gives such a family. The contribution of $\mathcal J$ is the product of the contributions of the families $\mathcal J_\ell$, so by Lemma~\ref{lm:signature_formula} for $\profile$ and for every $\profile_\ell$, the sum is the product of the polynomials $P_{\profile_\ell}(z)$. Hence the smallest positive root of $P_\profile(z)$ is the smallest of the smallest positive roots of the polynomials $P_{\profile_\ell}(z)$, and Theorem~\ref{thm:capacity} gives the growth rate.
\end{proof}

The growth rate part of Corollary~\ref{cor:disjoint} agrees with~\cite[Lemma~1]{yu2026capacity}, where profiles that split into two such parts are called separable. For pairwise disjoint colorings of equal size, the exact number of outputs was obtained in~\cite[Theorem~3]{bariffi2025sequence}.

\subsection{The Algorithm}\label{subsec:algorithm}

The sum in Lemma~\ref{lm:signature_formula} has many terms, but it can be computed by a recursion over the subsets of $[t]$. For $U\subseteq[t]$, let $R_U(z)$ be the same sum restricted to the families $\mathcal J$ with $\cup\mathcal J\subseteq U$. Then $R_\emptyset(z)=1$, and $R_{[t]}(z)=P_\profile(z)$ by Lemma~\ref{lm:signature_formula}. Algorithm~\ref{alg:polynomial} computes all the polynomials $R_U(z)$, in increasing order of $\card U$.

\begin{algorithm}[htbp]
\caption{Computing the independence polynomial of a coloring profile}\label{alg:polynomial}
\begin{algorithmic}[1]
\Require A coloring profile $\profile=(\coloring_1,\ldots,\coloring_t)$ over $\alphabet_q$
\Ensure The independence polynomial $P_\profile(z)$
\State Compute $J(a)$ for every symbol $a\in\alphabet_q$, the set $\mathcal S$ of the signatures of $\profile$, and their weights
\State $R_\emptyset(z)\gets1$
\For{every non-empty $U\subseteq[t]$, in increasing order of $\card{U}$}
    \State $\ell\gets\min U$
    \State $R_U(z)\gets R_{U\setminus\set{\ell}}(z)-z\sum_{J\in\mathcal S:\,\ell\in J\subseteq U}w_J\,R_{U\setminus J}(z)$
\EndFor
\State \Return $R_{[t]}(z)$
\end{algorithmic}
\end{algorithm}

\begin{theorem}\label{thm:algorithm}
Let $\profile=(\coloring_1,\ldots,\coloring_t)$ be a coloring profile over $\alphabet_q$ with $s$ signatures. Then Algorithm~\ref{alg:polynomial} computes the independence polynomial $P_\profile(z)$ with $O(q\cdot t+2^t\cdot s\cdot t)$ arithmetic operations on integers of $O(t\log q)$ bits. Since $s\le q$, this is $O(2^t\cdot q\cdot t)$.
\end{theorem}

\begin{proof}
For $U\subseteq[t]$, let $S_U(z)$ be the sum of Lemma~\ref{lm:signature_formula} restricted to the families $\mathcal J$ with $\cup\mathcal J\subseteq U$. We prove by induction on $\card U$ the statement that the algorithm computes $R_U(z)=S_U(z)$. For the base of the induction, $U=\emptyset$, only the empty family has $\cup\mathcal J\subseteq\emptyset$, so $S_\emptyset(z)=1=R_\emptyset(z)$. For the induction step, let $U\ne\emptyset$, assume the statement for all the sets of size smaller than $\card U$, and let $\ell=\min U$. Since the sets of a family are pairwise disjoint, at most one of them contains $\ell$. The families with $\cup\mathcal J\subseteq U$ in which no set contains $\ell$ are exactly the families with $\cup\mathcal J\subseteq U\setminus\set\ell$, and they contribute $S_{U\setminus\set\ell}(z)$. A family in which the set $J$ contains $\ell$ is $\set J\cup\mathcal J'$, where $\mathcal J'$ is a family with $\cup\mathcal J'\subseteq U\setminus J$, and it contributes $-w_Jz$ times the contribution of $\mathcal J'$. Terms with $w_J=0$ vanish, so it suffices to sum over the signatures $J\in\mathcal S$. Hence
\begin{align*}
S_U(z)=S_{U\setminus\set\ell}(z)-z\sum_{J\in\mathcal S:\,\ell\in J\subseteq U}w_J\,S_{U\setminus J}(z).
\end{align*}
The sets $U\setminus\set\ell$ and $U\setminus J$ are smaller than $U$, so by the induction hypothesis the right-hand side equals the polynomial $R_U(z)$ computed by the algorithm, and $R_U(z)=S_U(z)$. In particular, the algorithm returns $R_{[t]}(z)=S_{[t]}(z)=P_\profile(z)$.

The signatures and their weights are computed by a single pass over the colorings, with $O(q\cdot t)$ operations. A family of pairwise disjoint non-empty subsets of $[t]$ has at most $t$ sets, so every polynomial $R_U(z)$ has degree at most $t$. For each of the $2^t$ sets $U$, the sum runs over at most $s$ signatures, and each term takes $O(t)$ operations. Hence the total number of operations is $O(q\cdot t+2^t\cdot s\cdot t)$. By the proof of Lemma~\ref{lm:signature_formula}, the absolute value of the coefficient of $z^k$ in $R_U(z)$ is the number of independent sets of size $k$ whose symbols have signatures contained in $U$, which is at most $\binom qk\le q^t$. Hence all the integers involved have $O(t\log q)$ bits.
\end{proof}

\begin{example}\label{ex:algorithm}
For the profile of Example~\ref{ex:signatures}, Algorithm~\ref{alg:polynomial} computes the following polynomials.
\begin{center}
\renewcommand{\arraystretch}{1.3}
\begin{tabular}{c|c|l}
$U$ & signatures contained in $U$ & $R_U(z)$\\\hline
$\emptyset$ & none & $1$\\
$\set{1}$ & $\set1$ & $1-2z$\\
$\set{2}$ & $\set2$ & $1-z$\\
$\set{3}$ & $\set3$ & $1-z$\\
$\set{1,2}$ & $\set1,\set2,\set{1,2}$ & $1-4z+2z^2$\\
$\set{1,3}$ & $\set1,\set3,\set{1,3}$ & $1-4z+2z^2$\\
$\set{2,3}$ & $\set2,\set3,\set{2,3}$ & $1-3z+z^2$\\
$\set{1,2,3}$ & all six & $1-7z+9z^2-2z^3$
\end{tabular}
\end{center}
For instance, for $U=\set{1,2,3}$ and $\ell=1$, the signatures that contain $1$ are $\set1$, $\set{1,2}$ and $\set{1,3}$, with the weights $2$, $1$ and $1$, and
\begin{align*}
R_{\set{1,2,3}}(z)=R_{\set{2,3}}(z)-z\big(2R_{\set{2,3}}(z)+R_{\set{3}}(z)+R_{\set{2}}(z)\big)=1-7z+9z^2-2z^3,
\end{align*}
in accordance with Example~\ref{ex:signature_formula}.
\end{example}

The capacity is obtained from the smallest positive root of $P_\profile(z)$, which can be approximated efficiently using a classical result on the real roots of polynomials with integer coefficients~\cite[Chapter~10]{basu2006algorithms}. The proofs of the following theorem and corollary are given in Appendix~\ref{app:root}.

\begin{theorem}\label{thm:root}
Let $\profile=(\coloring_1,\ldots,\coloring_t)$ be a coloring profile over $\alphabet_q$, and let $P_\profile(z)$ be its independence polynomial. Then, given $P_\profile(z)$ and $0<\varepsilon<1$, the smallest positive root $\rho$ of $P_\profile(z)$ can be computed up to an additive error $\varepsilon$ with $\mathrm{poly}\big(t,\log q,\log(1/\varepsilon)\big)$ operations.
\end{theorem}

\begin{corollary}\label{cor:algorithm_capacity}
Let $\profile=(\coloring_1,\ldots,\coloring_t)$ be a coloring profile over $\alphabet_q$, and let $0<\varepsilon<1$. Then $\capacity{q,\profile}$ can be computed up to an additive error $\varepsilon$ with $O(2^t\cdot q\cdot t)+\mathrm{poly}\big(t,\log q,\log(1/\varepsilon)\big)$ operations.
\end{corollary}

\subsection{Hardness}\label{subsec:hardness}

We now show that the exponential dependence on $t$ in Theorem~\ref{thm:algorithm} cannot be replaced by a polynomial dependence in general, unless $\mathrm{P}=\mathrm{NP}$. We reduce from the problem of counting the independent sets of a graph, which is \#P-complete~\cite{valiant1979enumeration,provan1983complexity}. Let $H=(V,E)$ be a simple graph. Its edges form a profile over $V$, which we also denote by $E$, whose covered graph is $H$. Hence $\cliquenum{k}(E)$ is the number of independent sets of size $k$ in $H$, and computing $P_E(z)$ is \#P-hard. An isolated vertex of $H$ only multiplies $P_E(z)$ by $1-z$, so we may assume that $H$ has no isolated vertices.

The capacity of a profile gives only the smallest positive root of its independence polynomial. To recover the whole polynomial $P_E(z)$, we add new symbols to all the colorings. For $m\ge1$, let $h_1,\ldots,h_m$ be symbols not in $V$, and let $E_m$ be the profile over $V\cup\set{h_1,\ldots,h_m}$ that consists of the colorings $\set{u,v}\cup\set{h_1,\ldots,h_m}$ for every edge $\set{u,v}\in E$.

\begin{lemma}\label{lm:hub_gadget}
Let $H=(V,E)$ be a simple graph with at least one edge and no isolated vertices, and let $m\ge1$. Then
\begin{align*}
P_{E_m}(z)=P_E(z)-mz.
\end{align*}
\end{lemma}

\begin{proof}
Every symbol $h_i$ lies in every coloring of $E_m$, so it is covered with every other symbol. Hence an independent set of $E_m$ either contains no symbol $h_i$, or consists of a single symbol $h_i$. The independent sets of the first kind are the independent sets of $E$, and the $m$ independent sets of the second kind contribute $-mz$.
\end{proof}

For $m\ge1$, let $\rho_m$ be the smallest positive root of $P_{E_m}(z)$, so that $\capacity{n+m,E_m}=\log_2(1/\rho_m)$ by Theorem~\ref{thm:capacity}, where $n=\card V$. The roots $\rho_m$ for $n+1$ values of $m$ determine the numbers $\cliquenum{k}(E)$ by a system of linear equations.

\begin{proposition}\label{prop:system}
Let $H=(V,E)$ be a simple graph with $n$ vertices, at least one edge and no isolated vertices, and let $M\ge1$. Then $\big(\cliquenum{0}(E),\ldots,\cliquenum{n}(E)\big)$ is the unique solution $(c_0,\ldots,c_n)$ of the system of linear equations
\begin{align*}
\sum_{k=0}^{n}(-1)^kc_k\,\rho_m^k=m\rho_m,\qquad m=M,\ldots,M+n.
\end{align*}
\end{proposition}

\begin{proof}
By Lemma~\ref{lm:hub_gadget}, $P_{E_m}(\rho_m)=0$ gives $P_E(\rho_m)=m\rho_m$, so $\big(\cliquenum{0}(E),\ldots,\cliquenum{n}(E)\big)$ is a solution. If $\rho_m=\rho_{m'}$, then $m\rho_m=P_E(\rho_m)=m'\rho_m$, and since $\rho_m>0$, we get $m=m'$. Hence the roots $\rho_M,\ldots,\rho_{M+n}$ are distinct, the matrix of the system is an invertible Vandermonde matrix, and the solution is unique.
\end{proof}

An algorithm for the capacity gives the roots $\rho_m$ only approximately, so the system of Proposition~\ref{prop:system} can only be solved with approximations of the roots. For $m=8n,\ldots,9n$, the roots are separated by at least $1/O(n^2)$, and hence, by an elementary bound on polynomial interpolation, approximations up to $2^{-O(n\log n)}$ suffice for the solution to differ from $\big(\cliquenum{0}(E),\ldots,\cliquenum{n}(E)\big)$ by less than $\frac12$ in every coordinate. Rounding the solution then gives the numbers $\cliquenum{k}(E)$, and we obtain the following theorem, whose full proof is given in Appendix~\ref{app:hardness}.

\begin{theorem}\label{thm:hardness}
The following problem is \#P-hard under polynomial-time Turing reductions: given a coloring profile $\profile$ over $\alphabet_q$ and a rational $\varepsilon>0$, compute $\capacity{q,\profile}$ up to an additive error $\varepsilon$. This holds already for $\varepsilon=2^{-O(q\log q)}$, and also when all the colorings have the same size $c$, for every fixed $c\ge2$.
\end{theorem}

In particular, a polynomial-time algorithm for the capacity would decide whether a graph has an independent set of size $k$, which is NP-complete.

The smallest positive root of $P_\profile(z)$ is the threshold of Shearer's bound for the Lov\'asz local lemma with equal probabilities, where the covered graph is the dependency graph~\cite{shearer1985problem}. Earlier hardness results for the independence polynomial concern its evaluation at a given point~\cite{galanis2023implementations,bezakova2020inapproximability} and membership in the multivariate Shearer region~\cite{harvey2018computing}. The reduction of Harvey, Srivastava and Vondr\'ak~\cite[Appendix~E]{harvey2018computing} also adds to the graph one vertex that is adjacent to all the other vertices, with a weight that differs from the weights of the other vertices, and it shows that membership in the Shearer region is \#P-hard already with a slack of the same order as the precision in Theorem~\ref{thm:hardness}. The new part of Theorem~\ref{thm:hardness} is that all the weights are equal. We obtain it by replacing the single vertex by $m$ hub symbols with equal weights, as in Lemma~\ref{lm:hub_gadget}, and by interpolation over $m$. Theorem~\ref{thm:hardness} concerns the root itself, with equal weights on all the vertices. As a consequence, deciding whether a uniform vector $(p,\ldots,p)$ with a rational $p$ lies in the Shearer region of a given graph is \#P-hard, since such a decision procedure gives the smallest positive root of $I(G,-z)$ to any precision by binary search.

\def\cA{blue!70!black}\def\cB{red!70!black}\def\cC{green!50!black}\def\cD{orange!80!black}\def\cE{violet!80!black}

\section{Capacity of Specific Families of Coloring Profiles}\label{sec:capacity}

In this section we compute the capacity of four families of profiles: sunflowers, paths, cycles and uniform paths. All the independence polynomials are obtained from the signature formula of Section~\ref{sec:computing}. 

In Subsection~\ref{subsec:families_def} we define the four families and describe their signature graphs. In Subsection~\ref{subsec:families_poly} we compute their independence polynomials, and in Subsection~\ref{subsec:families_capacity} their capacities. Finally, Subsection~\ref{subsec:optimal} finds the intersection sizes that maximize the capacity. The results are summarized in Tables~\ref{tab:capacities} and~\ref{tab:optimal}.

Some of these families were studied by Yu and Schwartz~\cite{yu2026capacity}, who count the types of the outputs and maximize entropy expressions. They normalize the capacity by $\log_2q$, so a capacity $\log_2\theta_{\profile}$ in our notation is $\log_q\theta_{\profile}$ in~\cite{yu2026capacity}. For a $(k,p,t)$-sunflower, that is, $t$ colorings of size $k+p$ with a common core of size $k$, they expressed the capacity as the value of an entropy expression at the unique root in $(0,1)$ of an algebraic equation~\cite[Theorem~3]{yu2026capacity}, and for two colorings as the value of an entropy expression at an explicit point~\cite[Theorem~4]{yu2026capacity}. For a path of $L$ pairs of consecutive symbols, they expressed the capacity by an entropy expression that is determined by $2+2\cos\frac{2\pi}{L+3}$ and a recursively defined sequence~\cite[Theorem~8]{yu2026capacity}, and for a cycle of $L$ such pairs they gave lower and upper bounds~\cite[Theorem~12]{yu2026capacity}. We obtain all these capacities as the logarithm of the largest root of an explicit polynomial, in closed form for two colorings and for every path and every cycle. We also extend them to sunflowers with petals of different sizes, and to paths and cycles with every intersection size $x$ and every private size $p$. In particular, we determine the capacity of the cycle of four pairs, for which only an interval was known.


\subsection{Sunflowers, Paths, Cycles and Uniform Paths}\label{subsec:families_def}

\begin{definition}\label{def:families}
Let $\profile=(\coloring_1,\ldots,\coloring_t)$ be a coloring profile with $t\ge2$, and for every $i$, let $Q_i$ be the set of private symbols of $\coloring_i$, that is, of the symbols that lie in $\coloring_i$ and in no other coloring of $\profile$.
\begin{enumerate}
\item The profile $\profile$ is a \emph{sunflower} with \emph{core} $K$ if $\coloring_i\cap\coloring_j=K$ for all $i\ne j$. Then $Q_i=\coloring_i\setminus K$ are the \emph{petals}. We call $x=\card{K}$ the \emph{core size} and $m_i=\card{Q_i}$ the \emph{petal sizes}, and we denote the growth rate of $\profile$ by $\theta_{\mathrm{sun}}(m_1,\ldots,m_t;x)$. If all the colorings have the same size $c$, we write $\theta_{\mathrm{sun}}(t,c;x)$, and for $t=2$ and colorings of sizes $c_1\le c_2$, we call $\profile$ a \emph{pair} and write $\theta_{\mathrm{pair}}(c_1,c_2;x)$.
\item The profile $\profile$ is a \emph{path} with \emph{intersection size} $x\ge1$ and \emph{private size} $p\ge0$ if $\card{\coloring_i\cap\coloring_{i+1}}=x$ for every $i\in[t-1]$, $\coloring_i\cap\coloring_j=\emptyset$ whenever $\card{i-j}\ge2$, and $\card{Q_i}=p$ for every $i$, where $p\ge1$ if $t=2$. With $c=p+2x$, we denote its growth rate by $\theta_{\mathrm{path}}(t,c;x)$.
\item The profile $\profile$ is a \emph{cycle} with \emph{intersection size} $x\ge1$ and \emph{private size} $p\ge0$ if $t\ge3$, $\card{\coloring_i\cap\coloring_{i+1}}=x$ for every $i\in[t]$, where $\coloring_{t+1}=\coloring_1$, $\coloring_i\cap\coloring_j=\emptyset$ whenever $i$ and $j$ are not consecutive modulo $t$, $\card{Q_i}=p$ for every $i$, and $\coloring_1\cap\coloring_2\cap\coloring_3=\emptyset$ if $t=3$. With $c=p+2x$, we denote its growth rate by $\theta_{\mathrm{cyc}}(t,c;x)$.
\item The profile $\profile$ is a \emph{uniform path} with intersection size $x\ge1$ and private size $p\ge0$ if $\card{\coloring_i\cap\coloring_{i+1}}=x$ for every $i\in[t-1]$, $\coloring_i\cap\coloring_j=\emptyset$ whenever $\card{i-j}\ge2$, $\card{Q_1}=\card{Q_t}=p+x$, and $\card{Q_i}=p$ for $1<i<t$. With $c=p+2x$, we denote its growth rate by $\theta_{\mathrm{unip}}(t,c;x)$.
\end{enumerate}
A profile is \emph{uniform} if all its colorings have the same size $c$. A sunflower is uniform if all its petals have the same size, and a cycle is always uniform, with colorings of size $c=p+2x$. A path with $t\ge3$ colorings is never uniform, since its end colorings have only one neighbor and are smaller by $x$ than the other colorings. This is the reason for the uniform path, whose end colorings have $x$ more private symbols, so that all its colorings have the size $c=p+2x$.
\end{definition}

Two profiles of the same family with the same parameters differ only by the names of the symbols, so they have the same growth rate, and the notation is well defined. The last condition for cycles is needed only for $t=3$, where every two colorings are consecutive. For $t\ge4$, and for paths and uniform paths, a symbol in three colorings would lie in two colorings that are not consecutive, so every symbol lies in at most two colorings. The condition $p\ge1$ for paths with $t=2$ ensures that the two colorings are distinct. A sunflower with $x=0$ consists of pairwise disjoint colorings, and by Corollary~\ref{cor:disjoint} its growth rate is the size of its largest coloring, and every profile of two colorings is a sunflower with core $\coloring_1\cap\coloring_2$. For $c=2$, the uniform path is the profile considered in~\cite[Definition~4]{yu2026capacity}.

For a path, a uniform path or a cycle, let $X_i=\coloring_i\cap\coloring_{i+1}$ be the intersections of consecutive colorings, where $X_0=X_t=\emptyset$ for a path and a uniform path, and $X_0=X_t=\coloring_t\cap\coloring_1$ for a cycle. In Lemma~\ref{lm:family_structure} we decompose the alphabet of each family into these sets and the sets $Q_i$, and we read off the signatures and their weights, which are all that the signature formula needs.

\begin{lemma}\label{lm:family_structure}
\begin{enumerate}
\item Let $\profile$ be a sunflower. Then $\alphabet_q=K\sqcup Q_1\sqcup\cdots\sqcup Q_t$. Moreover, $w_{[t]}=x$, $w_{\set i}=m_i$ for every $i\in[t]$, and every other non-empty subset of $[t]$ has the weight $0$.
\item Let $\profile$ be a path, a uniform path or a cycle. Then $\coloring_i=X_{i-1}\sqcup Q_i\sqcup X_i$ for every $i$, and the sets $X_i$ and $Q_i$ are pairwise disjoint and cover $\alphabet_q$. Moreover, $w_{\set i}=p$ for every $i\in[t]$ and $w_{\set{i,i+1}}=x$ for every $i\in[t-1]$. In a uniform path, the only difference is $w_{\set1}=w_{\set t}=p+x$. In a cycle, also $w_{\set{1,t}}=x$. Every other non-empty subset of $[t]$ has the weight $0$.
\item In a cycle, every coloring has the size $c=p+2x$. In a path, the end colorings $\coloring_1$ and $\coloring_t$ have the size $p+x$, and the other colorings have the size $c=p+2x$. In a uniform path, every coloring has the size $c=p+2x$.
\end{enumerate}
\end{lemma}

\begin{proof}
1) The petals are disjoint from $K$ and from each other, since $Q_i\cap Q_j\subseteq(\coloring_i\cap\coloring_j)\setminus K=\emptyset$, and they cover $\alphabet_q=\cup\profile$ together with $K$. A symbol of $K$ lies in every coloring, and a symbol of $Q_i$ lies only in $\coloring_i$. Hence the symbols of $K$ have the signature $[t]$, the symbols of $Q_i$ have the signature $\set i$, and no symbol has another signature.

2) By the discussion after Definition~\ref{def:families}, every symbol lies in one or two colorings, and if it lies in two, they are consecutive. The symbols that lie only in $\coloring_i$ form $Q_i$, and the symbols that lie in $\coloring_i$ and $\coloring_{i+1}$ form $X_i$. Hence the sets $X_i$ and $Q_i$ are pairwise disjoint, and since $\cup\profile=\alphabet_q$, they cover $\alphabet_q$. The symbols of $\coloring_i$ are those of $Q_i$, $X_{i-1}$ and $X_i$. Thus the symbols of $Q_i$ have the signature $\set i$, and the symbols of $X_i$ have the signature $\set{i,i+1}$, where $\set{t,t+1}$ stands for $\set{1,t}$ in a cycle. Since $\card{Q_i}=p$, except for $\card{Q_1}=\card{Q_t}=p+x$ in a uniform path, and $\card{X_i}=x$ for these indices, this gives the weights.

3) This follows from $\card{\coloring_i}=\card{X_{i-1}}+\card{Q_i}+\card{X_i}$, since $\card{X_i}=x$ except for $X_0=X_t=\emptyset$ in a path and in a uniform path.
\end{proof}

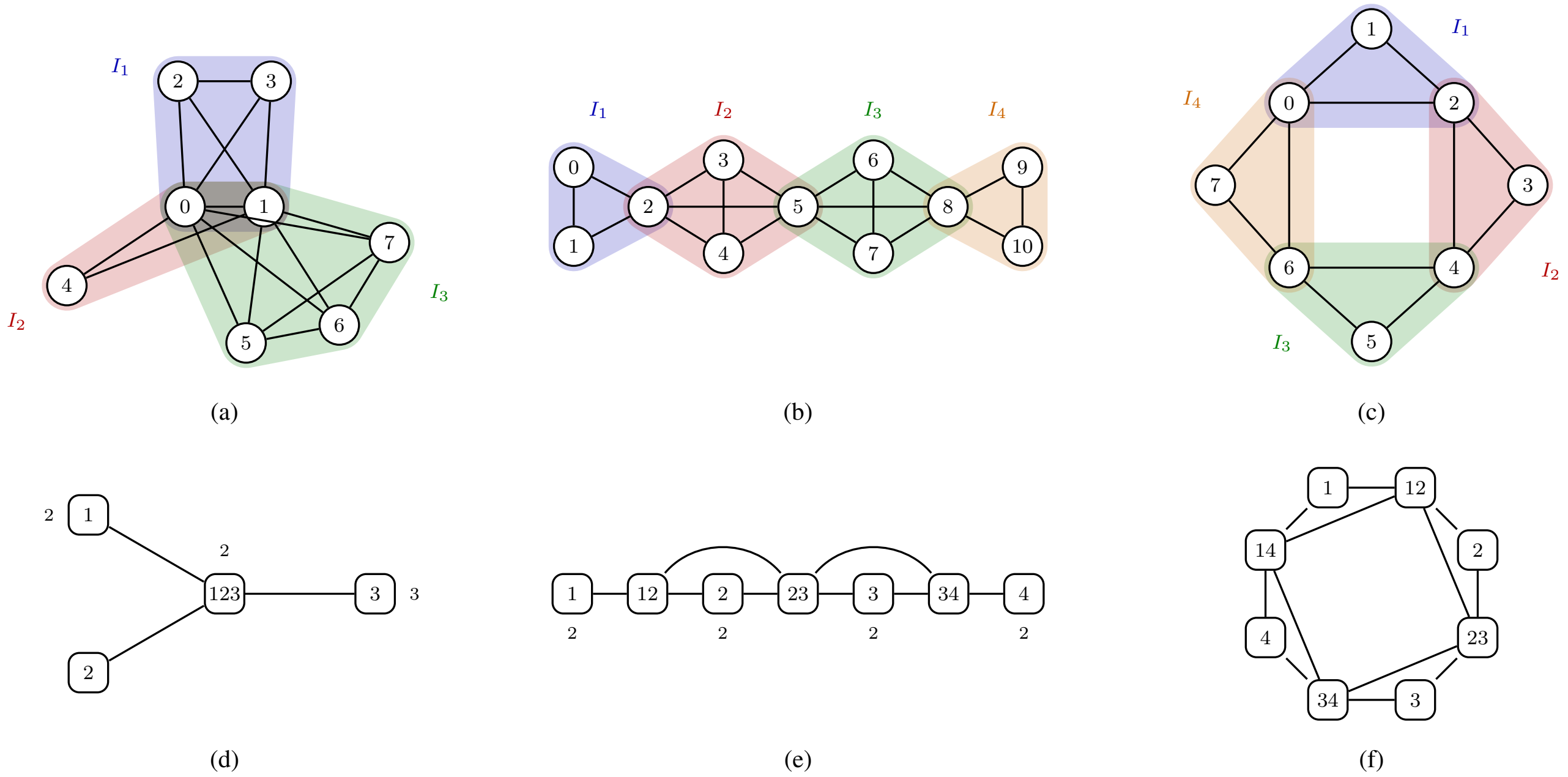
\begin{figure*}[t]
\centering
\resizebox{\textwidth}{!}{%
\begin{tabular}{@{}c@{\hspace{6mm}}c@{\hspace{6mm}}c@{}}
\begin{tabular}[b]{@{}c@{}}\begin{tikzpicture}[font=\footnotesize, every node/.style={circle,draw,thick,minimum size=5.5mm,inner sep=0pt,fill=white}]
  \path[use as bounding box] (-3.7,-2.45) rectangle (3.7,2.35);
  \begin{scope}[transparency group,opacity=0.2]\draw[line width=7mm,line join=round,\cA,fill=\cA] (-0.55,0.00)--(-0.65,1.75)--(0.65,1.75)--(0.55,0.00)--cycle;\end{scope}
  \begin{scope}[transparency group,opacity=0.2]\draw[line width=7mm,line join=round,\cB,fill=\cB] (-0.55,0.00)--(0.55,0.00)--(-2.20,-1.10)--cycle;\end{scope}
  \begin{scope}[transparency group,opacity=0.2]\draw[line width=7mm,line join=round,\cC,fill=\cC] (-0.55,0.00)--(0.30,-1.90)--(1.60,-1.65)--(2.30,-0.50)--(0.55,0.00)--cycle;\end{scope}
  \node (v0) at (-0.55,0.00) {$0$};
  \node (v1) at (0.55,0.00) {$1$};
  \node (v2) at (-0.65,1.75) {$2$};
  \node (v3) at (0.65,1.75) {$3$};
  \node (v4) at (-2.20,-1.10) {$4$};
  \node (v5) at (0.30,-1.90) {$5$};
  \node (v6) at (1.60,-1.65) {$6$};
  \node (v7) at (2.30,-0.50) {$7$};
  \draw[thick] (v0)--(v1) (v0)--(v2) (v0)--(v3) (v0)--(v4) (v0)--(v5) (v0)--(v6) (v0)--(v7) (v1)--(v2) (v1)--(v3) (v1)--(v4) (v1)--(v5) (v1)--(v6) (v1)--(v7) (v2)--(v3) (v5)--(v6) (v5)--(v7) (v6)--(v7);
  \node[draw=none,fill=none,\cA] at (-1.45,1.95) {$\coloring_1$};
  \node[draw=none,fill=none,\cB] at (-2.90,-1.60) {$\coloring_2$};
  \node[draw=none,fill=none,\cC] at (3.00,-1.20) {$\coloring_3$};
\end{tikzpicture}\\[1mm](a)\end{tabular} &
\begin{tabular}[b]{@{}c@{}}\begin{tikzpicture}[font=\footnotesize, every node/.style={circle,draw,thick,minimum size=5.5mm,inner sep=0pt,fill=white}]
  \path[use as bounding box] (-3.7,-2.45) rectangle (3.7,2.35);
  \begin{scope}[transparency group,opacity=0.2]\draw[line width=7mm,line join=round,\cA,fill=\cA] (-3.13,0.55)--(-2.09,0.00)--(-3.13,-0.55)--cycle;\end{scope}
  \begin{scope}[transparency group,opacity=0.2]\draw[line width=7mm,line join=round,\cB,fill=\cB] (-2.09,0.00)--(-1.04,0.65)--(0.00,0.00)--(-1.04,-0.65)--cycle;\end{scope}
  \begin{scope}[transparency group,opacity=0.2]\draw[line width=7mm,line join=round,\cC,fill=\cC] (0.00,0.00)--(1.05,0.65)--(2.09,0.00)--(1.05,-0.65)--cycle;\end{scope}
  \begin{scope}[transparency group,opacity=0.2]\draw[line width=7mm,line join=round,\cD,fill=\cD] (2.09,0.00)--(3.13,0.55)--(3.13,-0.55)--cycle;\end{scope}
  \node (v0) at (-3.13,0.55) {$0$};
  \node (v1) at (-3.13,-0.55) {$1$};
  \node (v2) at (-2.09,0.00) {$2$};
  \node (v3) at (-1.04,0.65) {$3$};
  \node (v4) at (-1.04,-0.65) {$4$};
  \node (v5) at (0.00,0.00) {$5$};
  \node (v6) at (1.05,0.65) {$6$};
  \node (v7) at (1.05,-0.65) {$7$};
  \node (v8) at (2.09,0.00) {$8$};
  \node (v9) at (3.13,0.55) {$9$};
  \node (v10) at (3.13,-0.55) {$10$};
  \draw[thick] (v0)--(v1) (v0)--(v2) (v1)--(v2) (v2)--(v3) (v2)--(v4) (v2)--(v5) (v3)--(v4) (v3)--(v5) (v4)--(v5) (v5)--(v6) (v5)--(v7) (v5)--(v8) (v6)--(v7) (v6)--(v8) (v7)--(v8) (v8)--(v9) (v8)--(v10) (v9)--(v10);
  \node[draw=none,fill=none,\cA] at (-2.78,1.35) {$\coloring_1$};
  \node[draw=none,fill=none,\cB] at (-1.04,1.35) {$\coloring_2$};
  \node[draw=none,fill=none,\cC] at (1.05,1.35) {$\coloring_3$};
  \node[draw=none,fill=none,\cD] at (2.78,1.35) {$\coloring_4$};
\end{tikzpicture}\\[1mm](b)\end{tabular} &
\begin{tabular}[b]{@{}c@{}}\begin{tikzpicture}[font=\footnotesize, every node/.style={circle,draw,thick,minimum size=5.5mm,inner sep=0pt,fill=white}]
  \path[use as bounding box] (-3.7,-2.75) rectangle (3.7,3.0);
  \begin{scope}[transparency group,opacity=0.2]\draw[line width=7mm,line join=round,\cA,fill=\cA] (-1.15,1.15)--(0.00,2.18)--(1.15,1.15)--cycle;\end{scope}
  \begin{scope}[transparency group,opacity=0.2]\draw[line width=7mm,line join=round,\cB,fill=\cB] (1.15,1.15)--(2.18,0.00)--(1.15,-1.15)--cycle;\end{scope}
  \begin{scope}[transparency group,opacity=0.2]\draw[line width=7mm,line join=round,\cC,fill=\cC] (1.15,-1.15)--(0.00,-2.18)--(-1.15,-1.15)--cycle;\end{scope}
  \begin{scope}[transparency group,opacity=0.2]\draw[line width=7mm,line join=round,\cD,fill=\cD] (-1.15,-1.15)--(-2.18,0.00)--(-1.15,1.15)--cycle;\end{scope}
  \node (v0) at (-1.15,1.15) {$0$};
  \node (v1) at (0.00,2.18) {$1$};
  \node (v2) at (1.15,1.15) {$2$};
  \node (v3) at (2.18,0.00) {$3$};
  \node (v4) at (1.15,-1.15) {$4$};
  \node (v5) at (0.00,-2.18) {$5$};
  \node (v6) at (-1.15,-1.15) {$6$};
  \node (v7) at (-2.18,0.00) {$7$};
  \draw[thick] (v0)--(v1) (v0)--(v2) (v0)--(v6) (v0)--(v7) (v1)--(v2) (v2)--(v3) (v2)--(v4) (v3)--(v4) (v4)--(v5) (v4)--(v6) (v5)--(v6) (v6)--(v7);
  \node[draw=none,fill=none,\cA] at (1.25,2.20) {$\coloring_1$};
  \node[draw=none,fill=none,\cB] at (2.50,-1.20) {$\coloring_2$};
  \node[draw=none,fill=none,\cC] at (-1.25,-2.20) {$\coloring_3$};
  \node[draw=none,fill=none,\cD] at (-2.50,1.20) {$\coloring_4$};
\end{tikzpicture}\\[1mm](c)\end{tabular}\\[4mm]
\begin{tabular}[b]{@{}c@{}}\begin{tikzpicture}[font=\footnotesize, every node/.style={rounded corners=1.5mm,draw,thick,minimum size=5.5mm,inner sep=1pt,fill=white}]
  \path[use as bounding box] (-3.7,-1.9) rectangle (3.7,1.9);
  \node (k) at (0,0) {$123$};
  \node (s1) at (-1.9,1.1) {$1$};
  \node (s2) at (-1.9,-1.1) {$2$};
  \node (s3) at (2.1,0) {$3$};
  \draw[thick] (k)--(s1) (k)--(s2) (k)--(s3);
  \node[draw=none,fill=none,font=\scriptsize] at (0,0.6) {$2$};
  \node[draw=none,fill=none,font=\scriptsize] at (-2.45,1.1) {$2$};
  \node[draw=none,fill=none,font=\scriptsize] at (2.65,0) {$3$};
\end{tikzpicture}\\[1mm](d)\end{tabular} &
\begin{tabular}[b]{@{}c@{}}\begin{tikzpicture}[font=\footnotesize, every node/.style={rounded corners=1.5mm,draw,thick,minimum size=5.5mm,inner sep=1pt,fill=white}]
  \path[use as bounding box] (-3.7,-1.9) rectangle (3.7,1.9);
  \node (p0) at (-3.15,0) {$1$};
  \node (p1) at (-2.10,0) {$12$};
  \node (p2) at (-1.05,0) {$2$};
  \node (p3) at (0.00,0) {$23$};
  \node (p4) at (1.05,0) {$3$};
  \node (p5) at (2.10,0) {$34$};
  \node (p6) at (3.15,0) {$4$};
  \draw[thick] (p0)--(p1) (p1)--(p2) (p2)--(p3) (p3)--(p4) (p4)--(p5) (p5)--(p6);
  \draw[thick] (p1) to[bend left=50] (p3) (p3) to[bend left=50] (p5);
  \node[draw=none,fill=none,font=\scriptsize] at (-3.15,-0.55) {$2$};
  \node[draw=none,fill=none,font=\scriptsize] at (-1.05,-0.55) {$2$};
  \node[draw=none,fill=none,font=\scriptsize] at (1.05,-0.55) {$2$};
  \node[draw=none,fill=none,font=\scriptsize] at (3.15,-0.55) {$2$};
\end{tikzpicture}\\[1mm](e)\end{tabular} &
\begin{tabular}[b]{@{}c@{}}\begin{tikzpicture}[font=\footnotesize, every node/.style={rounded corners=1.5mm,draw,thick,minimum size=5.5mm,inner sep=1pt,fill=white}]
  \path[use as bounding box] (-3.7,-1.9) rectangle (3.7,1.9);
  \node (c0) at (-0.61,1.48) {$1$};
  \node (c1) at (0.61,1.48) {$12$};
  \node (c2) at (1.48,0.61) {$2$};
  \node (c3) at (1.48,-0.61) {$23$};
  \node (c4) at (0.61,-1.48) {$3$};
  \node (c5) at (-0.61,-1.48) {$34$};
  \node (c6) at (-1.48,-0.61) {$4$};
  \node (c7) at (-1.48,0.61) {$14$};
  \draw[thick] (c0)--(c1) (c1)--(c2) (c2)--(c3) (c3)--(c4) (c4)--(c5) (c5)--(c6) (c6)--(c7) (c7)--(c0);
  \draw[thick] (c1)--(c3) (c3)--(c5) (c5)--(c7) (c7)--(c1);
\end{tikzpicture}\\[1mm](f)\end{tabular}
\end{tabular}}
\caption{Top: the covered graphs of the profiles of Example~\ref{ex:families}, namely (a) a sunflower with core $K=\set{0,1}$ and petal sizes $2,1,3$, (b) a path with $t=4$, $x=1$ and $p=2$, and (c) a cycle with $t=4$, $x=1$ and $p=1$. Every coloring is a clique, shaded in its own color. Bottom: (d), (e) and (f) are the corresponding signature graphs. A vertex is labelled by the elements of its signature, for instance $12$ stands for $\set{1,2}$, and its weight is written next to it when it is larger than $1$.}
\label{fig:families}
\end{figure*}

The signature graph of a sunflower with $x\ge1$ is a star, whose center is the core. In a path or a cycle with $p\ge1$, the signatures that contain an index $i$ of a coloring with two neighbors are $\set{i-1,i}$, $\set i$ and $\set{i,i+1}$, with indices modulo $t$ for a cycle. They pairwise intersect, so they form a triangle of the signature graph. Thus the signature graph of a cycle is a ring of $t$ triangles, in which consecutive triangles share a vertex. The signature graph of a path is a chain of the $t-2$ triangles of its inner colorings, together with the two edges that join $\set1$ to $\set{1,2}$ and $\set t$ to $\set{t-1,t}$. A uniform path has the same signature graph as a path, and only the weights of $\set1$ and $\set t$ change. Figure~\ref{fig:families} shows an example of each of the other families, together with its covered graph and its signature graph.

\subsection{Independence Polynomials}\label{subsec:families_poly}

The independence polynomials of paths and cycles are given by the following polynomials. For $x\ge0$ and $p\ge0$, let $D_0(z)=1$, $D_1(z)=1-pz$, and
\begin{align}\label{eq:path_recursion}
D_n(z)=(1-pz)\,D_{n-1}(z)-xz\,D_{n-2}(z)\quad\text{for }n\ge2.
\end{align}
The weights of a path, of a cycle and of a uniform path agree on the sets $\set i$ and $\set{i,i+1}$ of the inner indices. In Lemma~\ref{lm:path_sums} we compute the part of the signature formula that involves only such weights, namely the sum over the families whose sets lie in an interval of indices. We then use it in Proposition~\ref{prop:family_polys} to compute the independence polynomials of the four families from their weights in Lemma~\ref{lm:family_structure}.

\begin{lemma}\label{lm:path_sums}
Let $x\ge0$, $p\ge0$ and $n\ge0$, and let $a$ be an integer. Assign to every non-empty subset $J$ of $I=\set{a+1,\ldots,a+n}$ the weight $w_J=p$ if $J=\set i$, $w_J=x$ if $J=\set{i,i+1}$, and $w_J=0$ otherwise. Then
\begin{align*}
\sum_{\mathcal J}\prod_{J\in\mathcal J}(-w_Jz)=D_n(z),
\end{align*}
where the sum is over the families $\mathcal J$ of pairwise disjoint non-empty subsets of $I$, including the empty family.
\end{lemma}

\begin{proof}
The weights depend only on the positions of the indices relative to $a$, so it suffices to consider $a=0$, that is, $I=[n]$. For $k\ge0$, let $S_k(z)$ denote the sum for the interval $[k]$. We prove by induction on $k\ge1$ the statement that $S_{k-1}(z)=D_{k-1}(z)$ and $S_k(z)=D_k(z)$. For the base of the induction, $k=1$, only the empty family consists of subsets of $\emptyset$, so $S_0(z)=1=D_0(z)$, and the families of subsets of $\set1$ are the empty family and $\set{\set1}$, so $S_1(z)=1-pz=D_1(z)$. For the induction step, assume the statement for some $k\ge1$. Since the sets of a family are pairwise disjoint, at most one of them contains $k+1$, and the subsets of $[k+1]$ that contain $k+1$ and may have a non-zero weight are $\set{k+1}$, with the weight $p$, and $\set{k,k+1}$, with the weight $x$. The families of subsets of $[k+1]$ in which no set contains $k+1$ contribute $S_k(z)$. The families that contain $\set{k+1}$ are $\set{\set{k+1}}\cup\mathcal J'$, where $\mathcal J'$ is a family of subsets of $[k]$, and they contribute $-pz\,S_k(z)$. The families that contain $\set{k,k+1}$ are $\set{\set{k,k+1}}\cup\mathcal J'$, where $\mathcal J'$ is a family of subsets of $[k-1]$, and they contribute $-xz\,S_{k-1}(z)$. Hence, by the induction hypothesis and~\eqref{eq:path_recursion},
\begin{align*}
S_{k+1}(z)=(1-pz)\,S_k(z)-xz\,S_{k-1}(z)=(1-pz)\,D_k(z)-xz\,D_{k-1}(z)=D_{k+1}(z).
\end{align*}
This completes the induction, and the case $n=0$ is $S_0(z)=1=D_0(z)$.
\end{proof}

\begin{proposition}\label{prop:family_polys}
\begin{enumerate}
\item Let $\profile$ be a sunflower with core size $x$ and petal sizes $m_1,\ldots,m_t$. Then
\begin{align*}
P_\profile(z)=\prod_{i=1}^t(1-m_iz)-xz.
\end{align*}
\item Let $\profile$ be a path with $t$ colorings, intersection size $x$ and private size $p$. Then $P_\profile(z)=D_t(z)$.
\item Let $\profile$ be a cycle with $t$ colorings, intersection size $x$ and private size $p$. Then
\begin{align*}
P_\profile(z)=D_t(z)-xz\,D_{t-2}(z)=\lambda_+(z)^t+\lambda_-(z)^t,\qquad\lambda_\pm(z)=\frac{1-pz\pm\sqrt{(1-pz)^2-4xz}}{2}.
\end{align*}
\item Let $\profile$ be a uniform path with $t$ colorings, intersection size $x$ and private size $p$. Then
\begin{align*}
P_\profile(z)=D_t(z)-2xz\,D_{t-1}(z)+x^2z^2D_{t-2}(z).
\end{align*}
\end{enumerate}
\end{proposition}

\begin{proof}
1) By Lemma~\ref{lm:family_structure}, the only subset of $[t]$ of size at least $2$ with a positive weight is $[t]$, with the weight $x$. Hence, in Corollary~\ref{cor:block_formula}, only the empty family and the family $\set{[t]}$ contribute. The empty family contributes $\prod_{i=1}^t(1-m_iz)$, and the family $\set{[t]}$ contributes $-xz$, since no index lies outside $[t]$.

2) By Lemma~\ref{lm:family_structure}, the weights of a path are those of Lemma~\ref{lm:path_sums} with $I=[t]$. Hence, by Lemma~\ref{lm:signature_formula} and Lemma~\ref{lm:path_sums}, $P_\profile(z)=D_t(z)$.

3) By Lemma~\ref{lm:family_structure}, the weights of a cycle are those of a path with $t$ colorings, intersection size $x$ and private size $p$, together with the weight $x$ of $\set{1,t}$. In Lemma~\ref{lm:signature_formula}, the families that do not contain $\set{1,t}$ involve only the weights of the path, so by part~2) they contribute $D_t(z)$. The families that contain $\set{1,t}$ are $\set{\set{1,t}}\cup\mathcal J'$, where the sets of $\mathcal J'$ are disjoint from $\set{1,t}$, that is, $\cup\mathcal J'\subseteq\set{2,\ldots,t-1}$. By Lemma~\ref{lm:path_sums} for this interval of $t-2$ indices, they contribute $-xz\,D_{t-2}(z)$. Hence $P_\profile(z)=D_t(z)-xz\,D_{t-2}(z)$.
We have $\lambda_++\lambda_-=1-pz$ and $\lambda_+\lambda_-=xz$. Fix $z$ with $\lambda_+(z)\ne\lambda_-(z)$. The sequence $\frac{\lambda_+^{n+1}-\lambda_-^{n+1}}{\lambda_+-\lambda_-}$ satisfies the recursion~\eqref{eq:path_recursion} with the initial values $1$ and $\lambda_++\lambda_-=1-pz$, so it equals $D_n(z)$ for every $n\ge0$. Hence
\begin{align*}
D_t-\lambda_+\lambda_-D_{t-2}=\frac{\lambda_+^{t+1}-\lambda_-^{t+1}-\lambda_+\lambda_-\big(\lambda_+^{t-1}-\lambda_-^{t-1}\big)}{\lambda_+-\lambda_-}=\lambda_+^t+\lambda_-^t.
\end{align*}
Both sides are polynomials in $z$, since $\lambda_+^t+\lambda_-^t$ is a symmetric polynomial in $\lambda_+$ and $\lambda_-$, and they agree for all but at most two values of $z$, so they are equal.

4) By Lemma~\ref{lm:family_structure}, the weights of a uniform path are those of a path, except for $w_{\set1}=w_{\set t}=p+x$. Consider the sum of Lemma~\ref{lm:signature_formula} as a function $F(a,b)$ of the weights $a=w_{\set1}$ and $b=w_{\set t}$, where all the other weights are those of a path with intersection size $x$ and private size $p$. A family contains the set $\set1$ at most once, so $F$ is a polynomial of degree at most $1$ in $a$, and similarly in $b$. Hence
\begin{align*}
F(p+x,p+x)=F(p,p)+x\,\frac{\partial F}{\partial a}(p,p)+x\,\frac{\partial F}{\partial b}(p,p)+x^2\,\frac{\partial^2F}{\partial a\,\partial b}.
\end{align*}
Here $F(p,p)=D_t(z)$ by Lemma~\ref{lm:path_sums} with $I=[t]$. The derivative of $F$ with respect to $a$ is $-z$ times the sum over the families $\mathcal J'$ whose sets are disjoint from $\set1$, that is, $\cup\mathcal J'\subseteq\set{2,\ldots,t}$, and at $b=p$ this sum is $D_{t-1}(z)$ by Lemma~\ref{lm:path_sums} with $I=\set{2,\ldots,t}$. In the same way, $\frac{\partial F}{\partial b}(p,p)=-z\,D_{t-1}(z)$, and $\frac{\partial^2F}{\partial a\,\partial b}$ is $z^2$ times the sum over the families $\mathcal J'$ with $\cup\mathcal J'\subseteq\set{2,\ldots,t-1}$, which is $z^2D_{t-2}(z)$ by Lemma~\ref{lm:path_sums} with $I=\set{2,\ldots,t-1}$. Since $P_\profile(z)=F(p+x,p+x)$, this gives the formula for $P_\profile(z)$.
\end{proof}

\begin{example}\label{ex:families}
Consider the three profiles of Figure~\ref{fig:families}.
\begin{enumerate}
\item The sunflower $\big(\set{0,1,2,3},\set{0,1,4},\set{0,1,5,6,7}\big)$ over $\alphabet_8$ has the core $K=\set{0,1}$ and petal sizes $2,1,3$. Its signature graph is the star of Figure~\ref{fig:families}(d), and by Proposition~\ref{prop:family_polys}, $P_\profile(z)=(1-2z)(1-z)(1-3z)-2z=1-8z+11z^2-6z^3$.
\item The path $\big(\set{0,1,2},\set{2,3,4,5},\set{5,6,7,8},\set{8,9,10}\big)$ over $\alphabet_{11}$ has $t=4$, $x=1$ and $p=2$, and $P_\profile(z)=D_4(z)=1-11z+37z^2-44z^3+16z^4$.
\item The cycle $\big(\set{0,1,2},\set{2,3,4},\set{4,5,6},\set{6,7,0}\big)$ over $\alphabet_8$ has $t=4$, $x=1$ and $p=1$, and $P_\profile(z)=D_4(z)-z\,D_2(z)=1-8z+16z^2-8z^3+z^4$.
\end{enumerate}
\end{example}

\subsection{Growth Rates}\label{subsec:families_capacity}

To find the smallest positive roots of the polynomials of paths and cycles, we use the Chebyshev polynomials $U_n$ and $T_n$ of the second and the first kind. They are defined by $U_0(s)=T_0(s)=1$, $U_1(s)=2s$, $T_1(s)=s$, and $U_n(s)=2sU_{n-1}(s)-U_{n-2}(s)$ and $T_n(s)=2sT_{n-1}(s)-T_{n-2}(s)$ for $n\ge2$. The largest zero of $U_n$ is $\cos\frac{\pi}{n+1}$, the largest zero of $T_n$ is $\cos\frac{\pi}{2n}$, and $U_n-U_{n-2}=2T_n$ for $n\ge2$, see, for instance,~\cite[Chapters~1 and~2]{mason2003chebyshev}.

\begin{lemma}\label{lm:chebyshev_root}
Let $x>0$, $p\ge0$ and $n\ge2$.
\begin{enumerate}
\item The smallest positive root of $D_n(z)$ is $1/\theta$, where $\theta=\big(\gamma\sqrt x+\sqrt{\gamma^2x+p}\big)^2$ and $\gamma=\cos\frac{\pi}{n+1}$.
\item The smallest positive root of $D_n(z)-xz\,D_{n-2}(z)$ is $1/\theta$, where $\theta=\big(\gamma\sqrt x+\sqrt{\gamma^2x+p}\big)^2$ and $\gamma=\cos\frac{\pi}{2n}$.
\end{enumerate}
\end{lemma}

\begin{proof}
Let $z_{\max}=1/p$ if $p>0$, and $z_{\max}=\infty$ if $p=0$. For $z\in(0,z_{\max})$, let $r(z)=\sqrt{xz}$ and $y(z)=(1-pz)/r(z)$. Since $1-pz=r\,y$ and $xz=r^2$, the recursion~\eqref{eq:path_recursion} reads $\frac{D_n}{r^n}=y\frac{D_{n-1}}{r^{n-1}}-\frac{D_{n-2}}{r^{n-2}}$, with $\frac{D_0}{r^0}=1$ and $\frac{D_1}{r}=y$. These are the recursion and the initial values of $U_n(y/2)$, so
\begin{align*}
D_n(z)=r(z)^nU_n\big(y(z)/2\big)\quad\text{and}\quad D_n(z)-xz\,D_{n-2}(z)=r(z)^n\cdot2T_n\big(y(z)/2\big).
\end{align*}
Let $g=U_n$ in the first case and $g=T_n$ in the second case, so that $\gamma>0$ is the largest zero of $g$. Hence $z\in(0,z_{\max})$ is a root if and only if $y(z)/2$ is a zero of $g$. The function $y$ is continuous and strictly decreasing on $(0,z_{\max})$, and it tends to $\infty$ as $z\to0$ and to $0$ as $z\to z_{\max}$. Let $z^*\in(0,z_{\max})$ be the point with $y(z^*)=2\gamma$. Then $z^*$ is a root, and for $z\in(0,z^*)$ we have $y(z)/2>\gamma$, so $z$ is not a root. Hence $z^*$ is the smallest positive root. The equation $y(z^*)=2\gamma$ reads $1-pz^*=2\gamma\sqrt{xz^*}$, and multiplying by $\theta=1/z^*$ gives $\theta-2\gamma\sqrt x\sqrt\theta-p=0$. The positive root of this quadratic equation in $\sqrt\theta$ is $\sqrt\theta=\gamma\sqrt x+\sqrt{\gamma^2x+p}$.
\end{proof}

For $p=0$ and $x=1$, the polynomials $w^nD_n(1/w^2)$ and $w^n\big(D_n(1/w^2)-w^{-2}D_{n-2}(1/w^2)\big)$ are the matching polynomials of a path and of a cycle with $n$ vertices, which are expressed by the Chebyshev polynomials $U_n$ and $T_n$ in~\cite[Section~III, Examples~1 and~2]{heilmann1972theory}. Lemma~\ref{lm:chebyshev_root} extends this to every intersection size $x$ and every private size $p$.

In Theorem~\ref{thm:family_capacities} we compute the growth rates of Definition~\ref{def:families}. 

\begin{theorem}\label{thm:family_capacities}
The growth rates of Definition~\ref{def:families} are as follows.
\begin{enumerate}
\item Sunflowers: $\theta_{\mathrm{sun}}(m_1,\ldots,m_t;x)$ is the largest root of $\prod_{i=1}^t(\theta-m_i)-x\theta^{t-1}$. In particular:
\begin{enumerate}
\item Uniform sunflowers: $\theta_{\mathrm{sun}}(t,c;x)$ is the largest root of $(\theta-c+x)^t-x\theta^{t-1}$.
\item Pairs:
\begin{align*}
\theta_{\mathrm{pair}}(c_1,c_2;x)=\frac{c_1+c_2-x+\sqrt{(c_1-c_2)^2+x(2c_1+2c_2-3x)}}{2}.
\end{align*}
\end{enumerate}
\item Paths:
\begin{align*}
\theta_{\mathrm{path}}(t,c;x)=\Big(\sqrt x\cos\frac{\pi}{t+1}+\sqrt{x\cos^2\frac{\pi}{t+1}+c-2x}\Big)^2.
\end{align*}
\item Cycles:
\begin{align*}
\theta_{\mathrm{cyc}}(t,c;x)=\Big(\sqrt x\cos\frac{\pi}{2t}+\sqrt{x\cos^2\frac{\pi}{2t}+c-2x}\Big)^2.
\end{align*}
\item Uniform paths: if $c$ is even, then
\begin{align*}
\theta_{\mathrm{unip}}(t,c;c/2)=\frac c2\Big(2+2\cos\frac{2\pi}{t+3}\Big),
\end{align*}
and for three colorings,
\begin{align*}
\theta_{\mathrm{unip}}(3,c;x)=\frac{2c-x+\sqrt{x(8c-7x)}}{2}.
\end{align*}
\end{enumerate}
\end{theorem}

\begin{proof}
By Theorem~\ref{thm:capacity}, the growth rate $\theta_{\profile}$ of a profile $\profile$ is the largest positive root of $\theta^dP_\profile(1/\theta)$ for every $d$ that is at least the degree of $P_\profile(z)$.

1) By Proposition~\ref{prop:family_polys}, $\theta^tP_\profile(1/\theta)=\prod_{i=1}^t(\theta-m_i)-x\theta^{t-1}$, so $\theta_{\profile}$ is its largest positive root, which is its largest root, since the polynomial is non-positive at $\theta=\max_im_i>0$. A uniform sunflower has $m_i=c-x$ for every $i$. For two colorings, $m_1=c_1-x$ and $m_2=c_2-x$, and the polynomial is $\theta^2-(c_1+c_2-x)\theta+(c_1-x)(c_2-x)$. Its discriminant is $(c_1+c_2-x)^2-4(c_1-x)(c_2-x)=(c_1-c_2)^2+x(2c_1+2c_2-3x)$, which gives the stated largest root.

2) and 3) These follow from Proposition~\ref{prop:family_polys} and Lemma~\ref{lm:chebyshev_root} with $n=t$ and $p=c-2x$.

4) For $x=c/2$, that is, $p=0$, applying~\eqref{eq:path_recursion} twice gives
\begin{align*}
D_{t+2}(z)=D_{t+1}(z)-xz\,D_t(z)=D_t(z)-2xz\,D_{t-1}(z)+x^2z^2D_{t-2}(z),
\end{align*}
so by Proposition~\ref{prop:family_polys}, $P_\profile(z)=D_{t+2}(z)$. By Lemma~\ref{lm:chebyshev_root} with $n=t+2$ and $p=0$, $\theta=4x\cos^2\frac{\pi}{t+3}=\frac c2\big(2+2\cos\frac{2\pi}{t+3}\big)$. For $t=3$, we have $p=c-2x$, and Proposition~\ref{prop:family_polys} gives
\begin{align*}
\theta^3P_\profile(1/\theta)=\big(\theta-(c-x)\big)\Big(\theta^2-(2c-x)\theta+(c-x)(c-2x)\Big).
\end{align*}
The discriminant of the quadratic factor is $x(8c-7x)\ge0$, and its largest root is at least $\frac12(2c-x)\ge c-x$, so $\theta_{\profile}$ is this largest root.
\end{proof}

Theorem~\ref{thm:family_capacities} contains the capacities that Yu and Schwartz obtained by other methods. For uniform sunflowers and for pairs, parts~1a) and~1b) agree with the capacities of~\cite[Theorem~3]{yu2026capacity} and~\cite[Theorem~4]{yu2026capacity}, and for paths of pairs, part~2) agrees with~\cite[Theorem~8]{yu2026capacity}, as we show in Example~\ref{ex:families_capacity}. For cycles,~\cite[Theorem~12]{yu2026capacity} gives lower and upper bounds, and part~3) gives the exact value. For uniform paths with $c=2$, part~4) is again~\cite[Theorem~8]{yu2026capacity}.

\begin{example}\label{ex:families_capacity}
For the profiles of Example~\ref{ex:families}, Theorem~\ref{thm:family_capacities} gives $\theta_{\profile}\approx6.436$ for the sunflower, $\theta_{\profile}=\big(\cos\frac\pi5+\sqrt{\cos^2\frac\pi5+2}\big)^2\approx5.945$ for the path, and $\theta_{\profile}=\big(\cos\frac\pi8+\sqrt{\cos^2\frac\pi8+1}\big)^2\approx5.223$ for the cycle.

For $x=1$ and $p=0$, the colorings of a cycle are the pairs of consecutive symbols along a cycle of $t$ symbols, and Theorem~\ref{thm:family_capacities} gives $\theta_{\profile}=4\cos^2\frac{\pi}{2t}=2+2\cos\frac\pi t$. For instance, for $t=4$ we get $\theta_{\profile}=2+\sqrt2$, that is, $\log_4(2+\sqrt2)\approx0.8858$ in the normalization of~\cite{yu2026capacity}, where only the interval $[0.7925,0.9500]$ was known~\cite[Theorem~12]{yu2026capacity}.

For $x=1$ and $p=0$, the end colorings $\coloring_1$ and $\coloring_t$ of a path consist of a single symbol, which is contained in the neighboring coloring, so removing them does not change the covered pairs. The remaining $L=t-2$ colorings are the pairs of consecutive symbols along a path of $L+1$ symbols, and Theorem~\ref{thm:family_capacities} gives $\theta_{\profile}=4\cos^2\frac{\pi}{t+1}=2+2\cos\frac{2\pi}{L+3}$, which agrees with~\cite[Theorem~8]{yu2026capacity}.
\end{example}

The growth rates of this section are summarized in Table~\ref{tab:capacities}.

\begin{table*}[htbp]
\centering
\caption{The growth rates of the families and the previous results.}
\label{tab:capacities}
\renewcommand{\arraystretch}{1.6}
\begin{tabular}{>{\raggedright}p{3.6cm}|l|>{\raggedright\arraybackslash}p{3.4cm}}
Profile & Growth rate & Previous results\\\hline
Disjoint colorings & $\max_i\card{\coloring_i}$ & \cite[Cor.~2]{yu2026capacity}\\
Sunflower & largest root of $\prod_i(\theta-m_i)=x\theta^{t-1}$ & \cite[Thm.~3]{yu2026capacity} (uniform)\\
Pair & $\frac12\big(s+\sqrt{s^2-4m_1m_2}\big)$, $s=m_1+m_2+x$ & \cite[Thm.~4]{yu2026capacity}\\
Path & $\big(\sqrt x\cos\frac{\pi}{t+1}+\sqrt{x\cos^2\frac{\pi}{t+1}+p}\big)^2$ & \cite[Thm.~8]{yu2026capacity} ($x=1$, $p=0$)\\
Cycle & $\big(\sqrt x\cos\frac{\pi}{2t}+\sqrt{x\cos^2\frac{\pi}{2t}+p}\big)^2$ & \cite[Thm.~12]{yu2026capacity} (bounds)\\
Uniform path & largest root of $\theta^tP_\profile(1/\theta)$ & ---\\
Uniform path, $x=c/2$ & $\frac c2\big(2+2\cos\frac{2\pi}{t+3}\big)$ & \cite[Thm.~8]{yu2026capacity} ($c=2$)\\
Uniform path, $t=3$ & $\frac12\big(2c-x+\sqrt{x(8c-7x)}\big)$ & ---
\end{tabular}
\end{table*}

\subsection{Optimal Intersection Size}\label{subsec:optimal}

For colorings of given sizes, the growth rate of a uniform sunflower, of a pair, of a path, of a cycle and of a uniform path depends only on the intersection size $x$. A larger intersection covers a larger fraction of the pairs of symbols, but it also decreases the number of symbols. For instance, two colorings of size $c$ with $x$ common symbols use $2c-x$ symbols and cover $2\binom c2-\binom x2$ pairs, so a larger intersection covers fewer pairs in total. We now find the intersection size that balances the two effects.

We would like to find the integer intersection sizes that maximize these growth rates. By Theorem~\ref{thm:family_capacities}, $\theta_{\mathrm{sun}}(t,c;x)$ is the largest real root of the polynomial $(\theta-c+x)^t-x\theta^{t-1}$. This root is defined for every real $x\in[0,c]$, and we extend $\theta_{\mathrm{sun}}(t,c;x)$ to all the real $x$ in the interval $[0,c]$, which we call its \emph{domain}. In the same way, the formulas of Theorem~\ref{thm:family_capacities} extend $\theta_{\mathrm{pair}}(c_1,c_2;x)$ to the domain $[0,c_1]$, and $\theta_{\mathrm{path}}(t,c;x)$, $\theta_{\mathrm{cyc}}(t,c;x)$ and $\theta_{\mathrm{unip}}(3,c;x)$ to the domain $[0,c/2]$. We study these functions with analytic tools, so it is natural to first maximize them over the whole domain. Each of them is continuous on its domain, which is a closed interval, so it attains its maximum there. For a uniform sunflower, we denote this maximum by $\Theta^{\mathbb{R}}_{\mathrm{sun}}(t,c)$, the \emph{real maximum}, and a point of $[0,c]$ where it is attained by $x^{\mathbb{R}}_{\mathrm{sun}}(t,c)$, the \emph{real maximizer}. In the same way we define $\Theta^{\mathbb{R}}_{\mathrm{pair}}(c_1,c_2)$ and $x^{\mathbb{R}}_{\mathrm{pair}}(c_1,c_2)$, $\Theta^{\mathbb{R}}_{\mathrm{path}}(t,c)$ and $x^{\mathbb{R}}_{\mathrm{path}}(t,c)$, $\Theta^{\mathbb{R}}_{\mathrm{cyc}}(t,c)$ and $x^{\mathbb{R}}_{\mathrm{cyc}}(t,c)$, and $\Theta^{\mathbb{R}}_{\mathrm{unip}}(c)$ and $x^{\mathbb{R}}_{\mathrm{unip}}(c)$ for $\theta_{\mathrm{unip}}(3,c;x)$. In general, a continuous function may attain its maximum at more than one point. We say that a function $f$ on an interval $[0,b]$ is \emph{strictly unimodal} if there exists $x_0\in[0,b]$ such that $f$ is strictly increasing on $[0,x_0]$ and strictly decreasing on $[x_0,b]$. Then $x_0$ is the only point where $f$ attains its maximum. In Theorem~\ref{thm:optimal} we show that all our functions are strictly unimodal, so the real maximizers are unique, and we give the real maximizer and the real maximum of each family.

\begin{theorem}\label{thm:optimal}
Let $t\ge2$, $c\ge1$ and $1\le c_1\le c_2$ be integers. The functions $\theta_{\mathrm{sun}}(t,c;x)$ and $\theta_{\mathrm{pair}}(c_1,c_2;x)$, and for $t\ge3$ the functions $\theta_{\mathrm{path}}(t,c;x)$ and $\theta_{\mathrm{cyc}}(t,c;x)$, and the function $\theta_{\mathrm{unip}}(3,c;x)$, are strictly unimodal in $x$ on their domains. Their real maximizers and real maxima are as follows.
\begin{enumerate}
\item For uniform sunflowers, with $u=t^{1/(t-1)}$,
\begin{align*}
x^{\mathbb{R}}_{\mathrm{sun}}(t,c)=\frac{c}{tu-t+1}\quad\text{and}\quad\Theta^{\mathbb{R}}_{\mathrm{sun}}(t,c)=\frac{c\,tu}{tu-t+1}.
\end{align*}
Moreover, $x^{\mathbb{R}}_{\mathrm{sun}}(t,c)/c$ is strictly decreasing in $t$ and tends to $0$ as $t\to\infty$.
\item For pairs, with $R=\sqrt{c_1^2-c_1c_2+c_2^2}$,
\begin{align*}
x^{\mathbb{R}}_{\mathrm{pair}}(c_1,c_2)=\frac{c_1+c_2-R}{3}\quad\text{and}\quad\Theta^{\mathbb{R}}_{\mathrm{pair}}(c_1,c_2)=\frac{c_1+c_2+2R}{3}.
\end{align*}
\item For paths, with $u=\cos\frac{2\pi}{t+1}$,
\begin{align*}
x^{\mathbb{R}}_{\mathrm{path}}(t,c)=\frac{(1+u)c}{2(3-u)}\quad\text{and}\quad\Theta^{\mathbb{R}}_{\mathrm{path}}(t,c)=\frac{4c}{3-u}.
\end{align*}
\item For cycles, with $v=\cos\frac{\pi}{t}$,
\begin{align*}
x^{\mathbb{R}}_{\mathrm{cyc}}(t,c)=\frac{(1+v)c}{2(3-v)}\quad\text{and}\quad\Theta^{\mathbb{R}}_{\mathrm{cyc}}(t,c)=\frac{4c}{3-v}.
\end{align*}
\item For uniform paths with three colorings,
\begin{align*}
x^{\mathbb{R}}_{\mathrm{unip}}(c)=\frac{(4-\sqrt2)c}{7}\quad\text{and}\quad\Theta^{\mathbb{R}}_{\mathrm{unip}}(c)=\frac{(5+4\sqrt2)c}{7}.
\end{align*}
\end{enumerate}
\end{theorem}

The proof is given in Appendix~\ref{app:families}.

\begin{figure}[!htb]
\centering
\begin{tikzpicture}
\begin{axis}[scale only axis,width=0.5\textwidth,height=0.36\textwidth,xmin=0,xmax=0.5,ymin=1,xtick={0,0.1,0.2,0.3,0.4,0.5},xticklabel style={/pgf/number format/fixed},xtick={0,0.1,0.2,0.3,0.4,0.5},xlabel={$x/c$},ylabel={$\theta_{\profile}/c$},grid=both,grid style={gray!20},legend style={at={(1.03,0.5)},anchor=west,legend columns=1,font=\scriptsize,draw=none},legend cell align=left,font=\small]
\addplot[thick,orange!80!black] coordinates {(0.0000,1.0000) (0.0050,1.1867) (0.0100,1.2385) (0.0150,1.2750) (0.0200,1.3040) (0.0250,1.3283) (0.0300,1.3494) (0.0350,1.3681) (0.0400,1.3849) (0.0450,1.4002) (0.0500,1.4141) (0.0550,1.4270) (0.0600,1.4390) (0.0650,1.4501) (0.0700,1.4605) (0.0750,1.4703) (0.0800,1.4795) (0.0850,1.4881) (0.0900,1.4963) (0.0950,1.5040) (0.1000,1.5113) (0.1050,1.5182) (0.1100,1.5247) (0.1150,1.5310) (0.1200,1.5369) (0.1250,1.5425) (0.1300,1.5479) (0.1350,1.5529) (0.1400,1.5578) (0.1450,1.5624) (0.1500,1.5667) (0.1550,1.5709) (0.1600,1.5749) (0.1650,1.5786) (0.1700,1.5822) (0.1750,1.5856) (0.1800,1.5888) (0.1850,1.5918) (0.1900,1.5947) (0.1950,1.5974) (0.2000,1.6000) (0.2050,1.6024) (0.2100,1.6047) (0.2150,1.6069) (0.2200,1.6089) (0.2250,1.6108) (0.2300,1.6125) (0.2350,1.6142) (0.2400,1.6157) (0.2450,1.6171) (0.2500,1.6184) (0.2550,1.6195) (0.2600,1.6206) (0.2650,1.6215) (0.2700,1.6224) (0.2750,1.6232) (0.2800,1.6238) (0.2850,1.6244) (0.2900,1.6248) (0.2950,1.6252) (0.3000,1.6255) (0.3050,1.6256) (0.3100,1.6257) (0.3150,1.6257) (0.3200,1.6257) (0.3250,1.6255) (0.3300,1.6253) (0.3350,1.6249) (0.3400,1.6245) (0.3450,1.6240) (0.3500,1.6235) (0.3550,1.6228) (0.3600,1.6221) (0.3650,1.6213) (0.3700,1.6204) (0.3750,1.6195) (0.3800,1.6185) (0.3850,1.6174) (0.3900,1.6162) (0.3950,1.6150) (0.4000,1.6137) (0.4050,1.6123) (0.4100,1.6109) (0.4150,1.6094) (0.4200,1.6078) (0.4250,1.6061) (0.4300,1.6044) (0.4350,1.6027) (0.4400,1.6008) (0.4450,1.5989) (0.4500,1.5970) (0.4550,1.5949) (0.4600,1.5929) (0.4650,1.5907) (0.4700,1.5885) (0.4750,1.5862) (0.4800,1.5839) (0.4850,1.5815) (0.4900,1.5790) (0.4950,1.5765) (0.5000,1.5739)};
\addlegendentry{Uniform sunflower}
\addplot[thick,red!70!black] coordinates {(0.0000,1.0000) (0.0050,1.1196) (0.0100,1.1671) (0.0150,1.2026) (0.0200,1.2319) (0.0250,1.2570) (0.0300,1.2793) (0.0350,1.2994) (0.0400,1.3176) (0.0450,1.3344) (0.0500,1.3500) (0.0550,1.3645) (0.0600,1.3780) (0.0650,1.3908) (0.0700,1.4027) (0.0750,1.4141) (0.0800,1.4248) (0.0850,1.4349) (0.0900,1.4445) (0.0950,1.4537) (0.1000,1.4623) (0.1050,1.4706) (0.1100,1.4785) (0.1150,1.4860) (0.1200,1.4932) (0.1250,1.5000) (0.1300,1.5065) (0.1350,1.5127) (0.1400,1.5186) (0.1450,1.5243) (0.1500,1.5297) (0.1550,1.5348) (0.1600,1.5397) (0.1650,1.5443) (0.1700,1.5487) (0.1750,1.5529) (0.1800,1.5569) (0.1850,1.5607) (0.1900,1.5643) (0.1950,1.5676) (0.2000,1.5708) (0.2050,1.5738) (0.2100,1.5766) (0.2150,1.5793) (0.2200,1.5817) (0.2250,1.5840) (0.2300,1.5862) (0.2350,1.5881) (0.2400,1.5899) (0.2450,1.5916) (0.2500,1.5931) (0.2550,1.5944) (0.2600,1.5956) (0.2650,1.5966) (0.2700,1.5975) (0.2750,1.5983) (0.2800,1.5989) (0.2850,1.5994) (0.2900,1.5997) (0.2950,1.5999) (0.3000,1.6000) (0.3050,1.5999) (0.3100,1.5997) (0.3150,1.5994) (0.3200,1.5989) (0.3250,1.5984) (0.3300,1.5976) (0.3350,1.5968) (0.3400,1.5958) (0.3450,1.5947) (0.3500,1.5935) (0.3550,1.5922) (0.3600,1.5907) (0.3650,1.5891) (0.3700,1.5874) (0.3750,1.5856) (0.3800,1.5836) (0.3850,1.5816) (0.3900,1.5794) (0.3950,1.5770) (0.4000,1.5746) (0.4050,1.5720) (0.4100,1.5694) (0.4150,1.5666) (0.4200,1.5636) (0.4250,1.5606) (0.4300,1.5574) (0.4350,1.5541) (0.4400,1.5507) (0.4450,1.5472) (0.4500,1.5435) (0.4550,1.5397) (0.4600,1.5358) (0.4650,1.5318) (0.4700,1.5276) (0.4750,1.5234) (0.4800,1.5189) (0.4850,1.5144) (0.4900,1.5097) (0.4950,1.5049) (0.5000,1.5000)};
\addlegendentry{Cycle}
\addplot[thick,green!50!black] coordinates {(0.0000,1.0000) (0.0050,1.0973) (0.0100,1.1358) (0.0150,1.1646) (0.0200,1.1882) (0.0250,1.2086) (0.0300,1.2267) (0.0350,1.2430) (0.0400,1.2578) (0.0450,1.2715) (0.0500,1.2842) (0.0550,1.2961) (0.0600,1.3072) (0.0650,1.3177) (0.0700,1.3275) (0.0750,1.3369) (0.0800,1.3457) (0.0850,1.3542) (0.0900,1.3622) (0.0950,1.3699) (0.1000,1.3772) (0.1050,1.3842) (0.1100,1.3909) (0.1150,1.3973) (0.1200,1.4035) (0.1250,1.4094) (0.1300,1.4150) (0.1350,1.4205) (0.1400,1.4257) (0.1450,1.4307) (0.1500,1.4355) (0.1550,1.4401) (0.1600,1.4446) (0.1650,1.4489) (0.1700,1.4530) (0.1750,1.4569) (0.1800,1.4607) (0.1850,1.4644) (0.1900,1.4679) (0.1950,1.4712) (0.2000,1.4745) (0.2050,1.4775) (0.2100,1.4805) (0.2150,1.4834) (0.2200,1.4861) (0.2250,1.4887) (0.2300,1.4912) (0.2350,1.4935) (0.2400,1.4958) (0.2450,1.4979) (0.2500,1.5000) (0.2550,1.5019) (0.2600,1.5038) (0.2650,1.5055) (0.2700,1.5072) (0.2750,1.5088) (0.2800,1.5102) (0.2850,1.5116) (0.2900,1.5129) (0.2950,1.5141) (0.3000,1.5152) (0.3050,1.5162) (0.3100,1.5172) (0.3150,1.5180) (0.3200,1.5188) (0.3250,1.5195) (0.3300,1.5201) (0.3350,1.5207) (0.3400,1.5212) (0.3450,1.5216) (0.3500,1.5219) (0.3550,1.5221) (0.3600,1.5223) (0.3650,1.5224) (0.3700,1.5224) (0.3750,1.5224) (0.3800,1.5222) (0.3850,1.5221) (0.3900,1.5218) (0.3950,1.5215) (0.4000,1.5211) (0.4050,1.5207) (0.4100,1.5201) (0.4150,1.5196) (0.4200,1.5189) (0.4250,1.5182) (0.4300,1.5174) (0.4350,1.5166) (0.4400,1.5157) (0.4450,1.5147) (0.4500,1.5137) (0.4550,1.5126) (0.4600,1.5114) (0.4650,1.5102) (0.4700,1.5089) (0.4750,1.5076) (0.4800,1.5062) (0.4850,1.5047) (0.4900,1.5032) (0.4950,1.5016) (0.5000,1.5000)};
\addlegendentry{Uniform path}
\addplot[thick,blue!70!black] coordinates {(0.0000,1.0000) (0.0050,1.0946) (0.0100,1.1304) (0.0150,1.1562) (0.0200,1.1770) (0.0250,1.1944) (0.0300,1.2094) (0.0350,1.2225) (0.0400,1.2342) (0.0450,1.2447) (0.0500,1.2541) (0.0550,1.2627) (0.0600,1.2705) (0.0650,1.2775) (0.0700,1.2840) (0.0750,1.2899) (0.0800,1.2952) (0.0850,1.3001) (0.0900,1.3046) (0.0950,1.3086) (0.1000,1.3123) (0.1050,1.3156) (0.1100,1.3186) (0.1150,1.3213) (0.1200,1.3236) (0.1250,1.3257) (0.1300,1.3275) (0.1350,1.3290) (0.1400,1.3303) (0.1450,1.3314) (0.1500,1.3322) (0.1550,1.3328) (0.1600,1.3332) (0.1650,1.3333) (0.1700,1.3333) (0.1750,1.3331) (0.1800,1.3326) (0.1850,1.3320) (0.1900,1.3312) (0.1950,1.3303) (0.2000,1.3292) (0.2050,1.3278) (0.2100,1.3264) (0.2150,1.3247) (0.2200,1.3230) (0.2250,1.3210) (0.2300,1.3189) (0.2350,1.3167) (0.2400,1.3143) (0.2450,1.3117) (0.2500,1.3090) (0.2550,1.3062) (0.2600,1.3032) (0.2650,1.3001) (0.2700,1.2968) (0.2750,1.2934) (0.2800,1.2899) (0.2850,1.2862) (0.2900,1.2825) (0.2950,1.2785) (0.3000,1.2745) (0.3050,1.2703) (0.3100,1.2659) (0.3150,1.2615) (0.3200,1.2569) (0.3250,1.2522) (0.3300,1.2473) (0.3350,1.2423) (0.3400,1.2372) (0.3450,1.2320) (0.3500,1.2266) (0.3550,1.2211) (0.3600,1.2155) (0.3650,1.2097) (0.3700,1.2038) (0.3750,1.1978) (0.3800,1.1917) (0.3850,1.1854) (0.3900,1.1789) (0.3950,1.1724) (0.4000,1.1657) (0.4050,1.1588) (0.4100,1.1519) (0.4150,1.1448) (0.4200,1.1375) (0.4250,1.1301) (0.4300,1.1225) (0.4350,1.1148) (0.4400,1.1070) (0.4450,1.0990) (0.4500,1.0908) (0.4550,1.0825) (0.4600,1.0740) (0.4650,1.0654) (0.4700,1.0566) (0.4750,1.0476) (0.4800,1.0385) (0.4850,1.0291) (0.4900,1.0196) (0.4950,1.0099) (0.5000,1.0000)};
\addlegendentry{Path}
\addplot[only marks,mark=*,mark size=1.6pt,orange!80!black,forget plot] coordinates {(0.3129,1.6258)};
\addplot[only marks,mark=*,mark size=1.6pt,red!70!black,forget plot] coordinates {(0.3000,1.6000)};
\addplot[only marks,mark=*,mark size=1.6pt,green!50!black,forget plot] coordinates {(0.3694,1.5224)};
\addplot[only marks,mark=*,mark size=1.6pt,blue!70!black,forget plot] coordinates {(0.1667,1.3333)};
\end{axis}
\end{tikzpicture}
\caption{The normalized growth rate $\theta_{\profile}/c$ as a function of the normalized intersection size $x/c$ for $t=3$ colorings, for a uniform sunflower, a cycle, a uniform path and a path. For a path, $c$ is the size of the inner coloring. The points mark the real maxima of Theorem~\ref{thm:optimal}.}
\label{fig:optimal}
\end{figure}
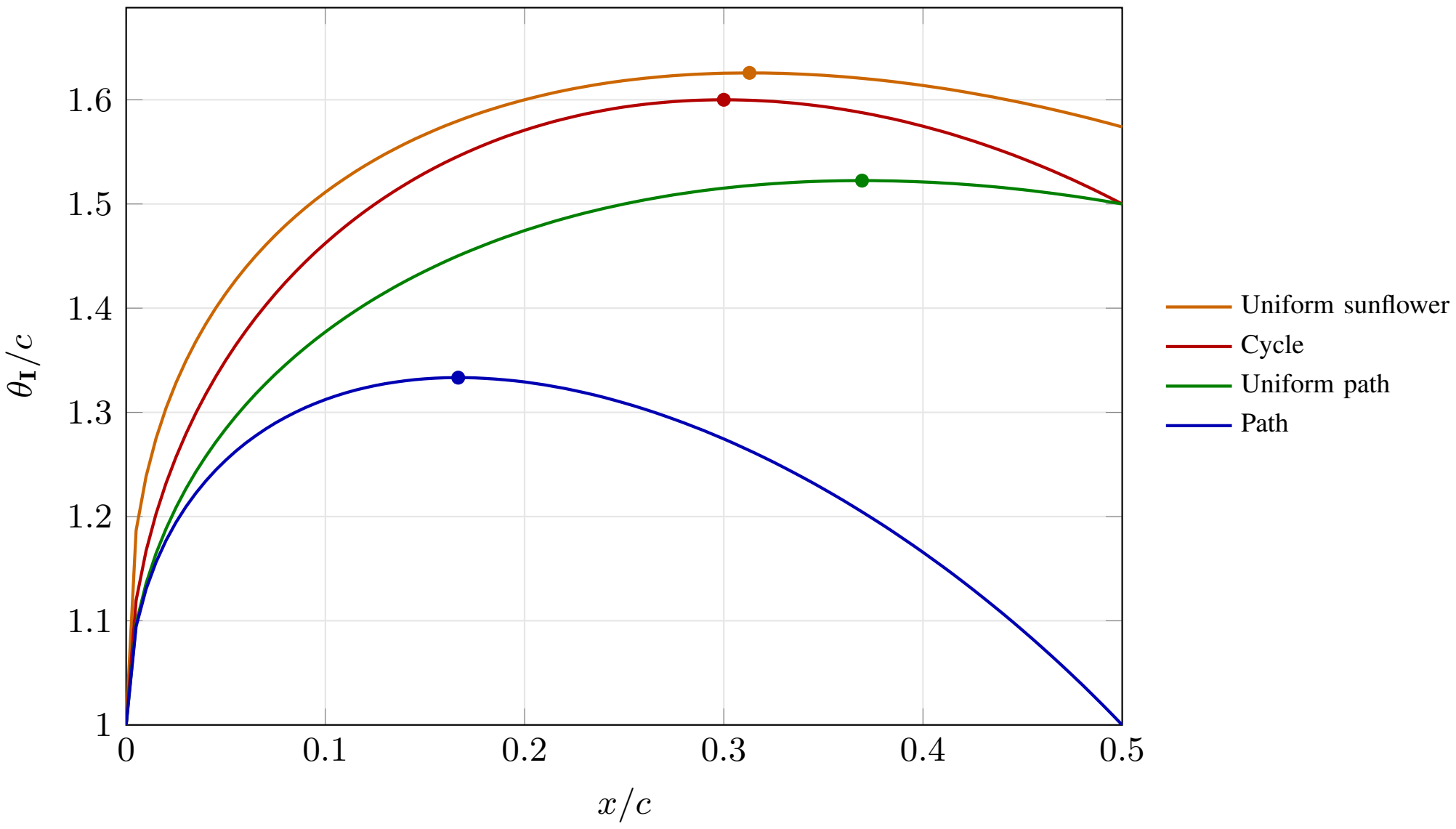

For a pair of colorings of the same size $c$, the real optimum is $c/3$, while the pair with $x=0$ covers the most pairs. Hence, among the profiles of $t$ colorings of size $c$, the profile that covers the most pairs does not always have the largest growth rate. For a uniform sunflower, the real optimum divided by $c$ decreases with $t$, since the core is shared by all the colorings. As $t$ grows, the real optima of paths and cycles tend to $c/2$, and their maximal growth rates tend to $2c$. A cycle with $t$ colorings has the same real optimum and the same maximum as a path with $2t-1$ colorings. For $t=3$, the real optimum of a path is $c/6$, much smaller than the real optimum $0.369c$ of a uniform path, since in a path the end colorings have only $c-x$ symbols, so a larger intersection also makes them smaller. The growth rates are plotted in Figure~\ref{fig:optimal}, and the results are summarized in Table~\ref{tab:optimal}.

In the design of a profile, the intersection size is an integer. We denote by $\Theta_{\mathrm{sun}}(t,c)$ the largest growth rate of a uniform sunflower with $t$ colorings of size $c$, that is, the largest value of $\theta_{\mathrm{sun}}(t,c;x)$ over the integers $0\le x\le c-1$, and by $X_{\mathrm{sun}}(t,c)$ the set of the core sizes that attain it. This set may contain more than one core size. In the same way we define $\Theta_{\mathrm{pair}}(c_1,c_2)$ and $X_{\mathrm{pair}}(c_1,c_2)$, $\Theta_{\mathrm{path}}(t,c)$ and $X_{\mathrm{path}}(t,c)$, $\Theta_{\mathrm{cyc}}(t,c)$ and $X_{\mathrm{cyc}}(t,c)$, and $\Theta_{\mathrm{unip}}(c)$ and $X_{\mathrm{unip}}(c)$, over the integer intersection sizes for which the profile is defined. Since the functions are strictly unimodal, the integer maximizers are next to the real maximizer, as we show in Corollary~\ref{cor:optimal_integer} for uniform sunflowers.

\begin{corollary}\label{cor:optimal_integer}
Let $t\ge2$ and $c\ge2$ be integers. Then
\begin{align*}
X_{\mathrm{sun}}(t,c)\subseteq\set{\floor{x^{\mathbb{R}}_{\mathrm{sun}}(t,c)},\ceil{x^{\mathbb{R}}_{\mathrm{sun}}(t,c)}},
\end{align*}
and $\Theta_{\mathrm{sun}}(t,c)$ is the larger of the values of $\theta_{\mathrm{sun}}(t,c;x)$ at these two points.
\end{corollary}

\begin{proof}
Let $y=x^{\mathbb{R}}_{\mathrm{sun}}(t,c)=\frac{c}{tu-t+1}$ with $u=t^{1/(t-1)}$, by Theorem~\ref{thm:optimal}. Since $u=e^{\ln t/(t-1)}\ge1+\frac{\ln t}{t-1}$, we have $t(u-1)\ge\frac{t\ln t}{t-1}>1$ for $t\ge2$, so $tu-t+1>2$ and $y<\frac c2\le c-1$. Hence both $\floor y$ and $\ceil y$ are integers in $[0,c-1]$. By Theorem~\ref{thm:optimal}, $\theta_{\mathrm{sun}}(t,c;x)$ is strictly increasing on $[0,y]$, so every integer $x<\floor y$ has a smaller growth rate than $\floor y$. It is strictly decreasing on $[y,c]$, so every integer $x\in(\ceil y,c-1]$ has a smaller growth rate than $\ceil y$. Hence every integer maximizer is $\floor y$ or $\ceil y$, and the integer maximum is the larger of the two values.
\end{proof}

In the same way, for each of the other families, the integer maximizers are among the numbers $\floor{x^{\mathbb{R}}}$ and $\ceil{x^{\mathbb{R}}}$ for which the profile is defined, and the integer maximum is the largest growth rate at these numbers. For paths, cycles and uniform paths with odd $c$, the number $\ceil{x^{\mathbb{R}}}$ may be larger than $c/2$. For instance, for $t\ge4$, the real maximizer $\frac{3(1+v)}{2(3-v)}$ of a cycle with colorings of size $c=3$ lies in $(1,\frac32)$, and $X_{\mathrm{cyc}}(t,3)=\set1$.

\begin{table*}[!htb]
\centering
\caption{The real maximizer and the real maximum of the growth rate over the intersection size, by Theorem~\ref{thm:optimal}. For pairs the sizes are $c_1\le c_2$, for paths $c$ is the size of the colorings with two neighbors, and otherwise all the colorings have the size $c$.}
\label{tab:optimal}
\renewcommand{\arraystretch}{1.8}
\begin{tabular}{l|l|l}
Family & Maximizing intersection size & Maximal growth rate\\\hline
Pair, $R=\sqrt{c_1^2-c_1c_2+c_2^2}$ & $\frac{c_1+c_2-R}{3}$ & $\frac{c_1+c_2+2R}{3}$\\
Pair, $c_1=c_2=c$ & $\frac c3$ & $\frac{4c}{3}$\\
Uniform sunflower, $u=t^{1/(t-1)}$ & $\frac{c}{tu-t+1}$ & $\frac{c\,tu}{tu-t+1}$\\
Path, $u=\cos\frac{2\pi}{t+1}$ & $\frac{(1+u)c}{2(3-u)}$ & $\frac{4c}{3-u}$\\
Cycle, $v=\cos\frac\pi t$ & $\frac{(1+v)c}{2(3-v)}$ & $\frac{4c}{3-v}$\\
Uniform path, $t=3$ & $\frac{4-\sqrt2}{7}c\approx0.369c$ & $\frac{5+4\sqrt2}{7}c\approx1.522c$
\end{tabular}
\end{table*}

Figure~\ref{fig:optimal} compares the four families with the same number $t=3$ of colorings. Among the uniform families, whose colorings all have the size $c$, the uniform sunflower has the largest growth rate, followed by the cycle and the uniform path, and in all of them the best intersection size is smaller than $c/2$. This raises Problem~\ref{problem:design}: among all the profiles of $t$ colorings of size $c$, not only those of a given family, which profile has the largest capacity? We study it in Section~\ref{sec:design}.

\section{Design of Coloring Profiles}\label{sec:design}

By Theorem~\ref{thm:covering_pairs}, a profile over $\alphabet_q$ has the largest possible growth rate $q$ if and only if it covers every pair of distinct symbols, and by Section~\ref{sec:reconstructability} this requires at least $C(q,c,2)$ colorings of size $c$. In this section we study the profiles that do not reach this growth rate, and ask how large their growth rate can be. In Subsection~\ref{subsec:one_pair} we keep the alphabet fixed and determine the largest growth rate of a profile over $\alphabet_q$ that does not cover every pair. From Subsection~\ref{subsec:design_problem} on, the alphabet is not fixed, and we ask which profile of $t$ colorings of size $c$ has the largest growth rate. In Subsection~\ref{subsec:local} we develop a criterion that bounds the growth rate of a profile by looking at every coloring separately. With it we prove upper bounds on the growth rate of every profile in Subsection~\ref{subsec:design_bounds}, and in Subsection~\ref{subsec:design_optimal} we determine the optimal profiles for $t=3$ and for $c=2$, and show that no profile in two further classes beats the best uniform sunflower. We summarize the results and state a conjecture in Subsection~\ref{subsec:design_conjecture}.

\subsection{Maximum Growth Rate of Non-Full Profiles}\label{subsec:one_pair}

By Theorem~\ref{thm:covering_pairs}, $\theta_{\profile}=q$ if and only if $\profile$ covers every pair of distinct symbols. We call such a profile \emph{full}. The goal of this subsection is to determine the largest growth rate of a profile over $\alphabet_q$ that is not full. On the way, we compute the growth rate of profiles that miss a few pairs. A set of symbols is an independent set of $\profile$ if and only if every two of its symbols form a pair that is not covered, so the independent sets are determined by the graph of the pairs that are not covered. We write $\cover{\alphabet_q}$ for the set of all pairs of distinct symbols, which are the pairs covered by the profile $(\alphabet_q)$, so that $\cover{\alphabet_q}\setminus\cover{\profile}$ is the set of the pairs that are not covered by $\profile$.

\begin{theorem}\label{thm:m_pairs}
Let $m\ge1$, and let $\profile$ be a coloring profile over $\alphabet_q$ such that exactly $m$ pairs of distinct symbols are not covered by $\profile$, and no three of these pairs form a triangle. Then
\begin{align*}
P_\profile(z)=1-qz+mz^2\quad\text{and}\quad\theta_{\profile}=\dfrac{q+\sqrt{q^2-4m}}{2}.
\end{align*}
\end{theorem}

\begin{proof}
The empty set and the $q$ single symbols are independent sets, and a set of two symbols is an independent set if and only if it is one of the $m$ pairs that are not covered. A set of three or more symbols contains three symbols $a,b,d$, and by assumption one of the pairs $\set{a,b}$, $\set{a,d}$ and $\set{b,d}$ is covered, so it is not an independent set. Hence $\cliquenum{0}(\profile)=1$, $\cliquenum{1}(\profile)=q$, $\cliquenum{2}(\profile)=m$ and $\cliquenum{k}(\profile)=0$ for $k\ge3$, which gives $P_\profile(z)$. Its smallest positive root is $\frac{q-\sqrt{q^2-4m}}{2m}$, and by Theorem~\ref{thm:capacity}, $\theta_{\profile}$ is its inverse.
\end{proof}

The formula is always well defined. The pairs that are not covered form a graph on $q$ vertices without triangles, and by Mantel's theorem~\cite{mantel1907} such a graph has at most $q^2/4$ edges, so $q^2-4m\ge0$. The same argument, applied to the clique polynomial of a graph, was used in~\cite{hajiabolhassan1998clique} to prove Mantel's theorem. Equality holds when the pairs that are not covered are all the pairs between two halves of the alphabet of size $q/2$. Then each half is covered by the colorings and no coloring contains symbols of both halves, so $\profile$ is a disjoint union of two profiles over $q/2$ symbols, and indeed $\theta_{\profile}=q/2$, as in Corollary~\ref{cor:disjoint}. The assumption that there is no triangle is needed, since the three symbols of such a triangle form an independent set and add the term $-z^3$ to $P_\profile(z)$. The formula of Theorem~\ref{thm:m_pairs} also appears in~\cite[Statement~7.1]{gubarev2018pc}.

\begin{corollary}\label{cor:one_pair}
Let $q\ge3$, and let $\profile$ be a coloring profile over $\alphabet_q$ with $\cover{\profile}\ne\cover{\alphabet_q}$, in which every coloring has size at least $2$. Then
\begin{align*}
\theta_{\profile}\le\frac{q+\sqrt{q^2-4}}{2},
\end{align*}
with equality if and only if $\card{\cover{\alphabet_q}\setminus\cover{\profile}}=1$.
\end{corollary}

In words, among the profiles that do not cover every pair, the largest growth rate is attained exactly by the profiles that miss a single pair.

\begin{proof}
If $\card{\cover{\alphabet_q}\setminus\cover{\profile}}=1$, then Theorem~\ref{thm:m_pairs} with $m=1$ gives equality. Otherwise, there are two pairs $\set{a,b}\ne\set{a',b'}$ of distinct symbols that are not in $\cover{\profile}$. Let $\profile'$ be the profile whose colorings are all the pairs of distinct symbols except $\set{a,b}$ and $\set{a',b'}$. Every symbol lies in $q-1$ pairs, so for $q\ge4$ it lies in a coloring of $\profile'$, and $\cup\profile'=\alphabet_q$. For $q=3$ this case does not occur, since then at most one pair is covered, every coloring of $\profile$ is this pair, and the third symbol is not in $\cup\profile$. Then $\cover{\profile}\subseteq\cover{\profile'}$ and $\card{\cover{\alphabet_q}\setminus\cover{\profile'}}=2$, and two pairs cannot form a triangle, so by Proposition~\ref{cl:cover_monotone} and Theorem~\ref{thm:m_pairs} with $m=2$,
\begin{align*}
\theta_{\profile}\le\theta_{\profile'}=\frac{q+\sqrt{q^2-8}}{2}<\frac{q+\sqrt{q^2-4}}{2}.
\end{align*}
\end{proof}

For two colorings of size $q-1$, the value of Corollary~\ref{cor:one_pair} also appears in~\cite[Theorem~2]{bariffi2025sequence}. When every symbol lies in exactly $k$ colorings, the independent sets of $\profile$ are the matchings of the $k$-uniform hypergraph whose vertices are the colorings and whose edges are the symbols, and in this case the bound of Corollary~\ref{cor:one_pair} also appears in~\cite[Theorem~2]{wan2026csikvari}.

By Section~\ref{sec:reconstructability}, a profile of fewer than $C(q,c,2)$ colorings of size $c$ is never full, so Corollary~\ref{cor:one_pair} gives the following bound.

\begin{corollary}\label{cor:below_covering}
Let $q\ge3$ and $2\le c\le q$, and let $\profile$ be a coloring profile over $\alphabet_q$ of $t<C(q,c,2)$ colorings of size $c$. Then
\begin{align*}
\theta_{\profile}\le\frac{q+\sqrt{q^2-4}}{2},
\end{align*}
with equality if and only if exactly one pair of distinct symbols is not covered by $\profile$.
\end{corollary}

\begin{proof}
If $\profile$ covered every pair of distinct symbols of $\alphabet_q$, its distinct colorings would be the blocks of a $(q,c,2)$-covering design with at most $t<C(q,c,2)$ blocks, which contradicts the definition of the covering number. Hence $\cover{\profile}\ne\cover{\alphabet_q}$, and Corollary~\ref{cor:one_pair} gives the claim.
\end{proof}

\subsection{The Design Problem}\label{subsec:design_problem}

The bound of Corollary~\ref{cor:below_covering} depends only on the size $q$ of the alphabet, and it is attained only by profiles that miss a single pair. When the number $t$ of colorings and their size $c$ are given, we would like to know how large the growth rate can be. This is Problem~\ref{problem:design}, with the largest  growth rate $\Theta(t,c)$ and the set $\mathcal O(t,c)$ of the optimal profiles of Definition~\ref{def:design}.

Every uniform sunflower with $t$ colorings of size $c$ and an integer core size $0\le x\le c-1$ is, after renaming its symbols, a profile in $\setprofiles{c}^{(t)}$, so
\begin{align*}
\Theta(t,c)\ge\Theta_{\mathrm{sun}}(t,c).
\end{align*}
For $t=2$, every profile in $\setprofiles{c}^{(2)}$ is a pair, since its two colorings are distinct. Hence $\Theta(2,c)=\Theta_{\mathrm{sun}}(2,c)=\Theta_{\mathrm{pair}}(c,c)$, and $\mathcal O(2,c)$ consists of the pairs with an intersection size in $X_{\mathrm{pair}}(c,c)\subseteq\set{\floor{c/3},\ceil{c/3}}$, by Theorem~\ref{thm:optimal}. In the rest of this section, $\profile=(\coloring_1,\ldots,\coloring_t)\in\setprofiles{c}^{(t)}$ with $t\ge2$ and $c\ge2$, and $\cup\profile=\alphabet_q$. We use the signatures and the weights of Section~\ref{sec:computing}. For $j\in[t]$, recall that $p_j=w_{\set j}$ is the number of private symbols of $\coloring_j$, and we write
\begin{align*}
r_j=c-p_j=\sum_{J\subseteq[t]\suchthat j\in J,\ \card J\ge2}w_J
\end{align*}
for the number of shared symbols of $\coloring_j$.

We compare all the profiles with uniform sunflowers. By Proposition~\ref{prop:family_polys}, the independence polynomial of a uniform sunflower with $t$ colorings of size $c$ and core size $x$ is $(1-(c-x)z)^t-xz$. In Lemma~\ref{lm:sun_positive} we translate the maximality of $\Theta_{\mathrm{sun}}(t,c)$ and of the real maximum $\Theta^{\mathbb{R}}_{\mathrm{sun}}(t,c)$ of Theorem~\ref{thm:optimal} into inequalities for this polynomial, which we use as a yardstick in all the proofs of this section.

\begin{lemma}\label{lm:sun_positive}
Let $t\ge2$ and $c\ge2$ be integers, and let $x\in[0,c]$.
\begin{enumerate}
\item If $x$ is an integer and $0<z<1/\Theta_{\mathrm{sun}}(t,c)$, then $xz<(1-(c-x)z)^t$.
\item If $0<z<1/\Theta^{\mathbb{R}}_{\mathrm{sun}}(t,c)$, then $xz<(1-(c-x)z)^t$.
\end{enumerate}
Moreover, $c<\Theta_{\mathrm{sun}}(t,c)\le\Theta^{\mathbb{R}}_{\mathrm{sun}}(t,c)$.
\end{lemma}

\begin{proof}
For $x=c$ the claim reads $cz<1$, which holds since $z<1/c$ by the last claim. Let $x<c$ and $f(\theta)=(\theta-c+x)^t-x\theta^{t-1}$. By Theorem~\ref{thm:family_capacities} and the definition of the domain, $\theta_{\mathrm{sun}}(t,c;x)$ is the largest real root of $f$, and $f$ has a positive leading coefficient, so $f(\theta)>0$ for every $\theta>\theta_{\mathrm{sun}}(t,c;x)$. In the first case $\theta_{\mathrm{sun}}(t,c;x)\le\Theta_{\mathrm{sun}}(t,c)$ by the definition of $\Theta_{\mathrm{sun}}(t,c)$, and in the second case $\theta_{\mathrm{sun}}(t,c;x)\le\Theta^{\mathbb{R}}_{\mathrm{sun}}(t,c)$ by the definition of the real maximum. In both cases $\theta=1/z>\theta_{\mathrm{sun}}(t,c;x)$, so $f(1/z)>0$, and multiplying by $z^t>0$ gives $(1-(c-x)z)^t-xz>0$.

For the last claim, $\Theta_{\mathrm{sun}}(t,c)\le\Theta^{\mathbb{R}}_{\mathrm{sun}}(t,c)$ since the real maximum is taken over a larger set. The uniform sunflower with core size $1$ has the polynomial $g(z)=(1-(c-1)z)^t-z$, and $g(0)=1>0$ and $g(1/c)=c^{-t}-c^{-1}<0$. Hence $g$ has a root in $(0,1/c)$, and $\Theta_{\mathrm{sun}}(t,c)\ge\theta_{\mathrm{sun}}(t,c;1)>c$.
\end{proof}

\subsection{A Local Criterion}\label{subsec:local}

To bound $\theta_{\profile}$ from above by a number $\Theta_0$, it suffices to show that $P_\profile(z)>0$ for every $0\le z<1/\Theta_0$, since then the smallest positive root of $P_\profile(z)$ is at least $1/\Theta_0$. We use Corollary~\ref{cor:block_formula}. For $0\le z<1/c$ we have $p_jz<1$ for every $j$, and we can take the product $\prod_{j=1}^t(1-p_jz)>0$ out of the sum. For every set $J\subseteq[t]$ of size at least $2$, let
\begin{align}\label{eq:price}
y_J(z)=w_Jz\prod_{j\in J}\frac{1}{1-p_jz},
\end{align}
which we call the \emph{price} of $J$. Then Corollary~\ref{cor:block_formula} reads
\begin{align}\label{eq:price_formula}
P_\profile(z)=\prod_{j=1}^t(1-p_jz)\cdot\sum_{\mathcal J}\ \prod_{J\in\mathcal J}\big(-y_J(z)\big),
\end{align}
where the sum runs over all the families $\mathcal J$ of pairwise disjoint subsets of $[t]$ of size at least $2$. In Lemma~\ref{lm:union_bound} we show that such a sum is positive whenever the prices sum to less than $1$.

\begin{lemma}\label{lm:union_bound}
Let $\mathcal T$ be a finite set of non-empty sets, and let $y_J\ge0$ for $J\in\mathcal T$ with $\sum_{J\in\mathcal T}y_J<1$. Let
\begin{align*}
Z(\mathcal T)=\sum_{\mathcal J}\ \prod_{J\in\mathcal J}(-y_J),
\end{align*}
where the sum runs over all the families $\mathcal J\subseteq\mathcal T$ of pairwise disjoint sets, including the empty family. Then $1-\sum_{J\in\mathcal T}y_J\le Z(\mathcal T)\le1$. In particular, $Z(\mathcal T)>0$.
\end{lemma}

\begin{proof}
We prove by induction on $n$ the statement $Q(n)$: for every set $\mathcal T$ of $n$ non-empty sets and all weights $y_J\ge0$ with $\sum_{J\in\mathcal T}y_J<1$, we have $1-\sum_{J\in\mathcal T}y_J\le Z(\mathcal T)\le1$. For the base of the induction, $n=0$, the only family is the empty family, and $Z(\emptyset)=1$. For the induction step, assume $Q(n')$ for every $n'\le n$, and let $\mathcal T$ be a set of $n+1$ non-empty sets with weights as in the statement. Choose $J_0\in\mathcal T$, and let $\mathcal T_0\subseteq\mathcal T\setminus\set{J_0}$ be the set of the sets of $\mathcal T$ that are disjoint from $J_0$. A family that does not contain $J_0$ is a family in $\mathcal T\setminus\set{J_0}$, and a family that contains $J_0$ is $\set{J_0}$ together with a family in $\mathcal T_0$. Hence
\begin{align*}
Z(\mathcal T)=Z(\mathcal T\setminus\set{J_0})-y_{J_0}Z(\mathcal T_0).
\end{align*}
By the induction hypothesis, $0<1-\sum_{J\in\mathcal T_0}y_J\le Z(\mathcal T_0)\le1$ and $Z(\mathcal T\setminus\set{J_0})\le1$, so $Z(\mathcal T)\le Z(\mathcal T\setminus\set{J_0})\le1$. Moreover, by the induction hypothesis $Z(\mathcal T\setminus\set{J_0})\ge1-\sum_{J\ne J_0}y_J$ and $Z(\mathcal T_0)\le1$, so $Z(\mathcal T)\ge1-\sum_{J\in\mathcal T}y_J$. This proves $Q(n+1)$.
\end{proof}

By~\eqref{eq:price_formula} and Lemma~\ref{lm:union_bound}, $P_\profile(z)>0$ whenever $0\le z<1/c$ and the prices of the shared signatures sum to less than $1$. The price of a signature depends on all its colorings. In Theorem~\ref{thm:local} we bound the sum of the prices by a sum over the colorings, so that the condition can be checked for every coloring separately. For a coloring $\coloring_j$ with $r_j\ge1$, we only need to know its number $p_j$ of private symbols and a lower bound on the sizes of the shared signatures that contain $j$. The comparison with the uniform sunflower enters through Lemma~\ref{lm:sun_positive}.

\begin{theorem}\label{thm:local}
Let $\Theta_0\ge\Theta_{\mathrm{sun}}(t,c)$. For every $j\in[t]$ with $r_j\ge1$, let $b_j$ be an integer with $2\le b_j\le t$ such that every shared signature $J$ with $j\in J$ has size $\card J\ge b_j$, and assume that
\begin{align}\label{eq:local_condition}
\Big(1-\frac{p_j}{\Theta_0}\Big)^{b_j}\ge\frac{t}{b_j}\cdot\frac{r_j}{\Theta_0}.
\end{align}
Then $\theta_{\profile}\le\Theta_0$.
\end{theorem}

\begin{proof}
Let $0<z<1/\Theta_0$. By Lemma~\ref{lm:sun_positive}, $\Theta_0>c$, so $z<1/c$, and for every $j$ we can define $A_j=1/(1-p_jz)\ge1$. Let $J$ be a shared signature. By the inequality of arithmetic and geometric means,
\begin{align*}
\prod_{j\in J}A_j\le\frac{1}{\card J}\sum_{j\in J}A_j^{\card J}.
\end{align*}
Multiplying by $w_Jz$ and summing over all the shared signatures $J$, we obtain
\begin{align*}
\sum_{J}y_J(z)\le\sum_{j=1}^tz\sum_{J\suchthat j\in J,\ \card J\ge2}w_J\,\frac{A_j^{\card J}}{\card J}.
\end{align*}
For $A\ge1$, the function $f(b)=A^b/b$ is convex for $b>0$, since $f''(b)=A^b\big((b\ln A-1)^2+1\big)/b^3>0$. Hence on the interval $[b_j,t]$ it attains its maximum at an end point, and $A_j^{\card J}/\card J\le\max\set{A_j^{b_j}/b_j,A_j^t/t}$ for every shared signature $J$ with $j\in J$. The weights of these signatures sum to $r_j$, so
\begin{align}\label{eq:local_sum}
\sum_{J}y_J(z)\le\frac1t\sum_{j\suchthat r_j\ge1}\max\set{\frac{t}{b_j}\cdot\frac{r_jz}{(1-p_jz)^{b_j}},\ \frac{r_jz}{(1-p_jz)^{t}}}.
\end{align}
Let $j$ be an index with $r_j\ge1$. The first term in the maximum is strictly increasing in $z$, and at $z=1/\Theta_0$ it is at most $1$ by~\eqref{eq:local_condition}. Hence it is smaller than $1$. The second term is $r_jz/(1-(c-r_j)z)^t$, and it is smaller than $1$ by Lemma~\ref{lm:sun_positive}, since $r_j$ is an integer in $[1,c]$ and $z<1/\Theta_0\le1/\Theta_{\mathrm{sun}}(t,c)$. Since there are at most $t$ indices $j$, the right-hand side of~\eqref{eq:local_sum} is smaller than $1$. By Lemma~\ref{lm:union_bound} applied to the shared signatures with the weights $y_J(z)$, and by~\eqref{eq:price_formula}, $P_\profile(z)>0$. This holds for every $0<z<1/\Theta_0$, and $P_\profile(0)=1$, so the smallest positive root of $P_\profile(z)$ is at least $1/\Theta_0$, and $\theta_{\profile}\le\Theta_0$.
\end{proof}

Condition~\eqref{eq:local_condition} becomes harder to satisfy when $r_j$ grows and when $b_j$ is small. Since $b_j=2$ is always allowed, a coloring with few shared symbols satisfies it with $b_j=2$, and a coloring whose shared symbols lie in many colorings satisfies it with a large $b_j$. The coloring is compared with the uniform sunflower through the second term in~\eqref{eq:local_sum}, and this is why $\Theta_0$ cannot be smaller than $\Theta_{\mathrm{sun}}(t,c)$. With $\Theta_0=\Theta_{\mathrm{sun}}(t,c)$, Theorem~\ref{thm:local} shows that the best uniform sunflower is optimal among the profiles that satisfy~\eqref{eq:local_condition}, and with a larger $\Theta_0$ it gives upper bounds on the growth rate.

\subsection{Upper Bounds}\label{subsec:design_bounds}

The trivial bound is $\theta_{\profile}\le\card{\cup\profile}\le tc$, since the growth rate is at most the size of the alphabet. In Corollary~\ref{cor:half} we improve it by a factor of $2$ for every profile with $t\ge4$ colorings.

\begin{corollary}\label{cor:half}
Let $t\ge4$ and $c\ge2$ be integers. Then $\Theta(t,c)\le tc/2$.
\end{corollary}

\begin{proof}
We show that $\theta_{\profile}\le tc/2$ for every profile $\profile$. We apply Theorem~\ref{thm:local} with $\Theta_0=tc/2$ and $b_j=2$ for every $j$. First we show that $\Theta_0\ge\Theta^{\mathbb{R}}_{\mathrm{sun}}(t,c)$, which by Lemma~\ref{lm:sun_positive} implies $\Theta_0\ge\Theta_{\mathrm{sun}}(t,c)$. Let $u=t^{1/(t-1)}$. By Theorem~\ref{thm:optimal}, $\Theta^{\mathbb{R}}_{\mathrm{sun}}(t,c)=\frac{c\,tu}{tu-t+1}$, and $\frac{tu}{tu-t+1}\le\frac t2$ if and only if $(t-2)u\ge t-1$, that is, $u\ge1+\frac1{t-2}$. For $t=4$, we have $u=4^{1/3}>1.58>1.5$. For $t\ge5$, we have $u=e^{\ln t/(t-1)}\ge1+\frac{\ln t}{t-1}$, and $\frac{\ln t}{t-1}\ge\frac1{t-2}$ since the function $(t-2)\ln t-(t-1)$ is positive at $t=5$ and has the positive derivative $\ln t-\frac2t$ for $t\ge5$.

Now let $j$ be an index with $r_j\ge1$, and let $x=r_j/c\in(0,1]$ and $s=2/t\le\frac12$. Then $p_j/\Theta_0=s(1-x)$ and $\frac t2\cdot\frac{r_j}{\Theta_0}=x$, so~\eqref{eq:local_condition} with $b_j=2$ reads $g(x)\ge0$, where $g(x)=(1-s+sx)^2-x$. The function $g$ is convex, $g(1)=0$, and $g'(1)=2s-1\le0$. Hence $g'(x)\le g'(1)\le0$ for every $x\in[0,1]$, so $g$ is non-increasing on $[0,1]$ and $g(x)\ge g(1)=0$. By Theorem~\ref{thm:local}, $\theta_{\profile}\le tc/2$, and therefore $\Theta(t,c)\le tc/2$.
\end{proof}

The upper bound of~\cite[Theorem~11]{yu2026capacity} is $\theta_{\profile}\le tk$, where $k$ is the size of the largest clique of the covered graph. Since $k\ge c$, Corollary~\ref{cor:half} improves it by a factor of at least $2$.

The bound of Corollary~\ref{cor:half} grows linearly with $t$, as does the growth rate of the uniform sunflower up to a logarithmic factor. If every signature has size at most $2$, that is, every symbol lies in at most two colorings, as in paths and cycles, the growth rate is bounded independently of $t$, as we show in Theorem~\ref{thm:two_colorings}. In this case the shared symbols form a multigraph on the colorings, and the bound is the classical bound of Heilmann and Lieb~\cite{heilmann1972theory} for the roots of matching polynomials. We give a direct proof with the signatures. The profiles that show that the bound is tight are built on the Bethe trees, for which Heilmann and Lieb~\cite{heilmann1972theory} computed the matching polynomial.

\begin{theorem}\label{thm:two_colorings}
Let $c\ge3$, and assume that every signature of $\profile$ has size at most $2$. Then $\theta_{\profile}<4(c-1)$. Moreover, there exist profiles $\profile_d\in\setprofiles{c}^{(t_d)}(\alphabet_{q_d})$ for $d\ge1$, in which every signature has size at most $2$, with $\lim_{d\to\infty}\theta_{\profile_d}=4(c-1)$.
\end{theorem}

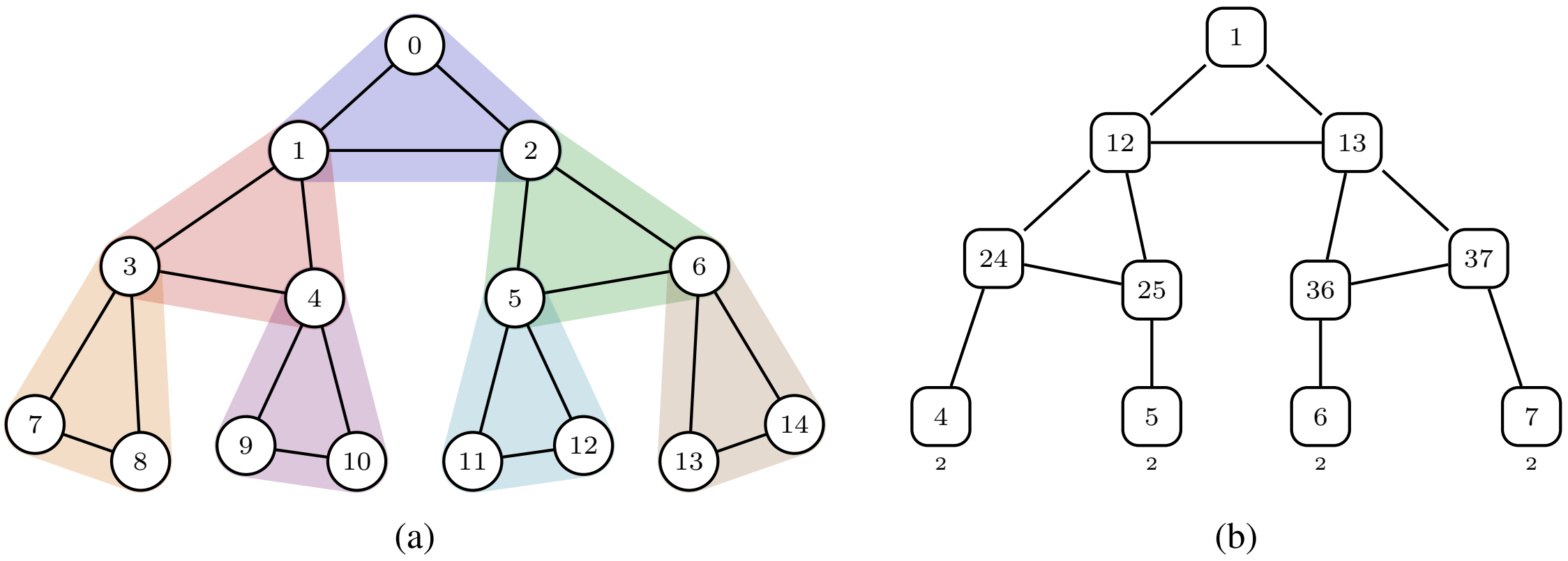
\begin{figure}[htbp]
\centering
\begin{tabular}{@{}c@{\hspace{8mm}}c@{}}
\begin{tabular}[b]{@{}c@{}}
\begin{tikzpicture}[font=\scriptsize, every node/.style={circle,draw,thick,minimum size=5.5mm,inner sep=0pt,fill=white}]
  \coordinate (p0) at (0,2.1); \coordinate (p1) at (-1.1,1.1); \coordinate (p2) at (1.1,1.1);
  \coordinate (p3) at (-2.7,0); \coordinate (p4) at (-0.95,-0.3);
  \coordinate (p5) at (0.95,-0.3); \coordinate (p6) at (2.7,0);
  \coordinate (p7) at (-3.6,-1.5); \coordinate (p8) at (-2.6,-1.85);
  \coordinate (p9) at (-1.6,-1.7); \coordinate (p10) at (-0.55,-1.85);
  \coordinate (p11) at (0.55,-1.85); \coordinate (p12) at (1.6,-1.7);
  \coordinate (p13) at (2.6,-1.85); \coordinate (p14) at (3.6,-1.5);
  \foreach \a/\b/\c/\col in {p0/p1/p2/blue!70!black, p1/p3/p4/red!70!black, p2/p5/p6/green!50!black, p3/p7/p8/orange!80!black, p4/p9/p10/violet!80!black, p5/p11/p12/cyan!60!black, p6/p13/p14/brown!70!black}{
    \begin{scope}[transparency group,opacity=0.22]
      \draw[line width=6mm,line join=round,\col,fill=\col] (\a)--(\b)--(\c)--cycle;
    \end{scope}
    \draw[thick] (\a)--(\b)--(\c)--(\a);
  }
  \foreach \k in {0,...,14}{ \node at (p\k) {$\k$}; }
\end{tikzpicture}\\[1mm](a)\end{tabular}
&
\begin{tabular}[b]{@{}c@{}}
\begin{tikzpicture}[font=\scriptsize, every node/.style={rounded corners=1.5mm,draw,thick,minimum size=5.5mm,inner sep=1pt,fill=white}]
  \node (s1) at (0,2.1) {$1$};
  \node (s12) at (-1.1,1.1) {$12$}; \node (s13) at (1.1,1.1) {$13$};
  \node (s24) at (-2.3,0) {$24$}; \node (s25) at (-0.8,-0.3) {$25$};
  \node (s36) at (0.8,-0.3) {$36$}; \node (s37) at (2.3,0) {$37$};
  \node (s4) at (-2.8,-1.5) {$4$}; \node (s5) at (-0.8,-1.5) {$5$};
  \node (s6) at (0.8,-1.5) {$6$}; \node (s7) at (2.8,-1.5) {$7$};
  \draw[thick] (s1)--(s12)--(s13)--(s1);
  \draw[thick] (s12)--(s24)--(s25)--(s12) (s13)--(s36)--(s37)--(s13);
  \draw[thick] (s24)--(s4) (s25)--(s5) (s36)--(s6) (s37)--(s7);
  \foreach \v in {s4,s5,s6,s7}{ \node[draw=none,fill=none,font=\tiny] at ($(\v)+(0,-0.45)$) {$2$}; }
\end{tikzpicture}\\[1mm](b)\end{tabular}
\end{tabular}
\caption{(a) The covered graph of the profile $\profile_2$ of the proof of Theorem~\ref{thm:two_colorings} for $c=3$, that is, of the $t=7$ colorings $\coloring_1=\set{0,1,2}$, $\coloring_2=\set{1,3,4}$, $\coloring_3=\set{2,5,6}$, $\coloring_4=\set{3,7,8}$, $\coloring_5=\set{4,9,10}$, $\coloring_6=\set{5,11,12}$ and $\coloring_7=\set{6,13,14}$ over $\alphabet_{15}$. Every coloring is a triangle, shaded in its own color. The colorings correspond to the vertices of the binary tree of depth $2$ with the root $1$, the children $2,3$ of the root, and the leaves $4,5,6,7$, and the shared symbols $1,\ldots,6$ correspond to its edges. (b) Its signature graph. A vertex is labelled by the elements of its signature, for instance $24$ stands for $\set{2,4}$. The signatures of the leaves have the weight $2$, and the other weights are $1$.}
\label{fig:tree_profile}
\end{figure}

\begin{proof}
For a set $U\subseteq[t]$, let $P_U(z)$ be the sum in Lemma~\ref{lm:signature_formula} restricted to the families of pairwise disjoint signatures that are contained in $U$, so that $P_{[t]}(z)=P_\profile(z)$ and $P_\emptyset(z)=1$. For distinct $v,u\in[t]$ we write $m_{vu}=w_{\set{v,u}}$, and every signature has size $1$ or $2$. Let $v\in U$. A family that contains no signature with $v$ is a family in $U\setminus\set v$, a family that contains $\set v$ is $\set{\set v}$ together with a family in $U\setminus\set v$, and a family that contains $\set{v,u}$ is $\set{\set{v,u}}$ together with a family in $U\setminus\set{v,u}$. Hence
\begin{align}\label{eq:two_recursion}
P_U(z)=(1-p_vz)P_{U\setminus\set v}(z)-z\sum_{u\in U\setminus\set v}m_{vu}P_{U\setminus\set{v,u}}(z).
\end{align}
We write $d_U(v)=\sum_{u\in U\setminus\set v}m_{vu}$ for the number of shared symbols of $\coloring_v$ whose other coloring has its index in $U$. Then $p_v+d_U(v)\le c$, and if $\coloring_v$ has a shared symbol whose other coloring has its index outside $U$, we say that $v$ has an \emph{edge leaving} $U$, and then $p_v+d_U(v)\le c-1$.

Fix $0<z\le\frac{1}{4(c-1)}$. We prove by induction on $n$ the statement $Q(n)$: for every $U\subseteq[t]$ with $\card U=n$, $P_U(z)>0$, and $P_U(z)\ge\frac12P_{U\setminus\set v}(z)$ for every $v\in U$ that has an edge leaving $U$. For the base of the induction, $n=0$, we have $P_\emptyset(z)=1>0$, and there is no $v$. For the induction step, assume $Q(n')$ for every $n'\le n$, and let $\card U=n+1$ and $v\in U$. For every $u\in U\setminus\set v$ with $m_{vu}\ge1$, the index $u$ has an edge leaving $U\setminus\set v$, namely the shared symbol with the signature $\set{v,u}$. By $Q(n)$ for $U\setminus\set v$, we have $P_{U\setminus\set{v,u}}(z)\le2P_{U\setminus\set v}(z)$ and $P_{U\setminus\set v}(z)>0$. Hence, by~\eqref{eq:two_recursion},
\begin{align*}
\frac{P_U(z)}{P_{U\setminus\set v}(z)}\ge1-p_vz-2d_U(v)z.
\end{align*}
If $v$ has an edge leaving $U$, then $d_U(v)\le c-1-p_v$, and the right-hand side is at least $1-2(c-1)z+p_vz\ge1-2(c-1)z\ge\frac12$. Otherwise $d_U(v)\le c-p_v$, and the right-hand side is at least $1-2cz\ge1-\frac{2c}{4(c-1)}=\frac{c-2}{2(c-1)}>0$, since $c\ge3$. In both cases $P_U(z)>0$, and this proves $Q(n+1)$.

By $Q(t)$, $P_\profile(z)>0$ for every $0<z\le\frac1{4(c-1)}$, so the smallest positive root of $P_\profile(z)$ is larger than $\frac1{4(c-1)}$, and $\theta_{\profile}<4(c-1)$.

For the second part, we follow the Bethe trees of~\cite{heilmann1972theory}. Let $k=c-1\ge2$, let $d\ge1$, and let $T_d$ be the rooted tree of depth $d$ in which every vertex of depth smaller than $d$ has $k$ children. Let $E$ be its set of edges. For every vertex $v$ of $T_d$, let $\coloring_v$ consist of the edges of $T_d$ that contain $v$, together with $c-\deg(v)$ new symbols that lie only in $\coloring_v$. Thus the root has one private symbol, every other inner vertex has none, and every leaf has $c-1$ private symbols. We denote this profile by $\profile_d$, see Figure~\ref{fig:tree_profile}. Every coloring of $\profile_d$ has size $c$, every edge lies in the two colorings of its endpoints, and every private symbol lies in one coloring, so every signature of $\profile_d$ has size at most $2$.

Let $\profile''_d$ be the profile over $E$ whose colorings are the sets $\coloring_v\cap E$ for the inner vertices $v$ of $T_d$. These sets have size $k\ge2$ or $c$, and $\cover{\profile''_d}\subseteq\cover{\profile_d}$. Let $q$ be the number of symbols of $\profile_d$. Every input over $E$ is also an input for $\profile_d$, and for such an input the output of $\coloring_v\cap E$ equals the output of $\coloring_v$. Hence the $\profile''_d$-output of an input over $E$ consists of some of the components of its $\profile_d$-output, so $\card{\setoutput_{\card E}^{(n)}(\profile''_d)}\le\card{\setoutput_q^{(n)}(\profile_d)}$ for every $n\ge0$, and $\theta_{\profile''_d}\le\theta_{\profile_d}$. Two edges are covered by $\profile''_d$ if and only if they share a vertex, since a vertex of two edges is an inner vertex. Hence the independent sets of $\profile''_d$ are the matchings of $T_d$. For $h\ge0$, let $G_h(z)=\sum_M(-z)^{\card M}$, where $M$ runs over the matchings of $T_h$, and let $G_{-1}(z)=1$. Then $P_{\profile''_d}(z)=G_d(z)$ and $G_0(z)=1$. A matching of $T_h$ with $h\ge1$ either leaves the root unmatched, or matches it to one of its $k$ children $u$. In the first case it consists of matchings of the $k$ subtrees of depth $h-1$ below the root, and in the second case of matchings of the other $k-1$ subtrees of depth $h-1$ below the root and of the $k$ subtrees of depth $h-2$ below $u$. Hence
\begin{align*}
G_h=G_{h-1}^k-kz\,G_{h-1}^{k-1}G_{h-2}^k\quad\text{for }h\ge1.
\end{align*}
Let $D_n$ be the polynomials of~\eqref{eq:path_recursion} with $p=0$ and $x=k$, so that $D_0=D_1=1$ and $D_n=D_{n-1}-kz\,D_{n-2}$. We prove by induction on $h$ the statement $R(h)$: $G_hD_h=D_{h+1}G_{h-1}^k$. For the base of the induction, $h=1$, both sides equal $1-kz$. For the induction step, assume $R(h-1)$ for some $h\ge2$, that is, $G_{h-1}D_{h-1}=D_hG_{h-2}^k$. Then
\begin{align*}
D_{h-1}\big(G_{h-1}-kz\,G_{h-2}^k\big)=G_{h-2}^k\big(D_h-kz\,D_{h-1}\big)=G_{h-2}^kD_{h+1},
\end{align*}
and multiplying by $D_h$ and using $R(h-1)$ again, $D_{h-1}D_h\big(G_{h-1}-kz\,G_{h-2}^k\big)=D_{h-1}G_{h-1}D_{h+1}$. Since $D_{h-1}$ is a non-zero polynomial, $D_h\big(G_{h-1}-kz\,G_{h-2}^k\big)=G_{h-1}D_{h+1}$. Multiplying by $G_{h-1}^{k-1}$ and using the recursion for $G_h$ gives $D_hG_h=D_{h+1}G_{h-1}^k$, which is $R(h)$.

By Lemma~\ref{lm:chebyshev_root} with $p=0$ and $x=k$, the smallest positive root of $D_n$ is $z_n=\big(4k\cos^2\frac{\pi}{n+1}\big)^{-1}$ for $n\ge2$, and $z_n$ decreases with $n$. Hence $D_d(z_{d+1})>0$. Indeed, $D_1=1$, and for $d\ge2$, $D_d(0)=1$ and $D_d$ has no root in $(0,z_d)$, which contains $z_{d+1}$. By $R(d)$, $G_d(z_{d+1})D_d(z_{d+1})=0$. Therefore $G_d(z_{d+1})=0$, the smallest positive root of $G_d$ is at most $z_{d+1}$, and
\begin{align*}
4(c-1)\cos^2\frac{\pi}{d+2}\le\theta_{\profile''_d}\le\theta_{\profile_d}<4(c-1).
\end{align*}
The left-hand side tends to $4(c-1)$ as $d\to\infty$.
\end{proof}

Paths and cycles also satisfy the assumption of Theorem~\ref{thm:two_colorings}, but by Theorem~\ref{thm:optimal} their maximal growth rates tend only to $2c$ as $t$ grows. The profiles $\profile_d$ of the proof show that branching, and not length, brings the growth rate close to $4(c-1)$. Unlike the bound of Corollary~\ref{cor:half}, this bound does not depend on $t$.

For a general profile, the bound $tc/2$ of Corollary~\ref{cor:half} is far from the uniform sunflower when $t$ is large, since $\Theta^{\mathbb{R}}_{\mathrm{sun}}(t,c)$ grows only like $\frac{ct}{1+\ln t}$. The loss comes from the shared signatures of size $2$. Two signatures of size $2$ that share a coloring cannot both appear in a family of pairwise disjoint sets, but Lemma~\ref{lm:union_bound} ignores this. In Theorem~\ref{thm:kappa} we treat the small signatures by a local version of Lemma~\ref{lm:union_bound} and the large signatures as before, and we obtain a bound that is within a constant factor of the real maximum $\Theta^{\mathbb{R}}_{\mathrm{sun}}(t,c)$ for every $t$, and within a factor of it that tends to $1$ as $t$ grows. The proof of Theorem~\ref{thm:kappa} is given in Appendix~\ref{app:design}.

\begin{theorem}\label{thm:kappa}
Let $t\ge3$ and $c\ge2$ be integers. Then $\Theta(t,c)\le1.695\,\Theta^{\mathbb{R}}_{\mathrm{sun}}(t,c)$. Moreover, if $t\ge25$, then
\begin{align*}
\Theta(t,c)\le\Big(1-\frac{1+\ln t}{t}\Big)^{-(1+\ln t)}\Theta^{\mathbb{R}}_{\mathrm{sun}}(t,c).
\end{align*}
\end{theorem}

The factor in the second part is $1+O\big(\frac{\ln^2t}{t}\big)$. Theorem~\ref{thm:kappa} compares every profile with the real maximum $\Theta^{\mathbb{R}}_{\mathrm{sun}}(t,c)$, which is in general not attained, since the core size of a profile is an integer. Since $\Theta_{\mathrm{sun}}(t,c)\le\Theta(t,c)$, the theorem shows that the best uniform sunflower is optimal up to the factor $1.695\,\Theta^{\mathbb{R}}_{\mathrm{sun}}(t,c)/\Theta_{\mathrm{sun}}(t,c)$. This factor is close to $1.695$, and to $1$ when $t$ is large, only if the real maximizer $x^{\mathbb{R}}_{\mathrm{sun}}(t,c)=\frac{c}{tu-t+1}$ of Theorem~\ref{thm:optimal}, which is about $\frac{c}{1+\ln t}$, is large, that is, if $c$ is large compared with $\ln t$. For a fixed $c$, the real maximizer tends to $0$ as $t$ grows, the best integer core size is $1$, and the ratio $\Theta^{\mathbb{R}}_{\mathrm{sun}}(t,c)/\Theta_{\mathrm{sun}}(t,c)$ does not tend to $1$. For example, for $c=2$ it is about $1.215$ for $t=100$ and about $1.537$ for $t=10^6$. Hence the best uniform sunflower is asymptotically optimal by Theorem~\ref{thm:kappa} only when $c$ grows with $t$ in this way.

\subsection{Optimal Profiles}\label{subsec:design_optimal}

In this subsection we apply Theorem~\ref{thm:local} with $\Theta_0=\Theta_{\mathrm{sun}}(t,c)$. Then the theorem shows that $\theta_{\profile}\le\Theta_{\mathrm{sun}}(t,c)$, so the best uniform sunflower is optimal among the profiles that satisfy~\eqref{eq:local_condition}. For three colorings every profile satisfies this condition, and for colorings of size $2$ we use a different argument. In these two cases we determine both $\Theta(t,c)$ and the set $\mathcal O(t,c)$ of the optimal profiles, which consists exactly of the best uniform sunflowers. For general $t$, we show that no profile in two classes of profiles beats the best uniform sunflower. This does not determine $\Theta(t,c)$, since the best uniform sunflower may lie outside these classes. We start with three colorings.

\begin{theorem}\label{thm:three}
Let $c\ge3$ be an integer. Then $\Theta(3,c)=\Theta_{\mathrm{sun}}(3,c)$, and $\mathcal O(3,c)$ consists exactly of the uniform sunflowers with three colorings of size $c$ and a core size in $X_{\mathrm{sun}}(3,c)$.
\end{theorem}

\begin{proof}
The best uniform sunflower with three colorings of size $c$ is, after renaming its symbols, a profile in $\setprofiles{c}^{(3)}$, so $\Theta(3,c)\ge\Theta_{\mathrm{sun}}(3,c)$. It remains to show that $\theta_{\profile}\le\Theta_{\mathrm{sun}}(3,c)$ for every profile $\profile$ of three colorings of size $c$, with equality only for the uniform sunflowers with a core size in $X_{\mathrm{sun}}(3,c)$. Let $\Theta_0=\Theta_{\mathrm{sun}}(3,c)$. First we show that $\Theta_0>\frac85c$. Let $h(x)=\big(1-\frac58(1-x)\big)^3-\frac58x$. Then $h(\frac15)=\frac18-\frac18=0$ and $h(\frac38)=\big(\frac{39}{64}\big)^3-\frac{15}{64}<0$, and $h$ is convex, so $h(x)<0$ for every $x\in(\frac15,\frac38]$. Moreover, $h(\frac25)=\frac{125}{512}-\frac14<0$. Let $x_0=1$ for $c=3,4$, let $x_0=2$ for $c=5$, and for $c\ge6$ let $x_0$ be an integer in the interval $(\frac c5,\frac{3c}8]$, which exists since the length of this interval is $\frac{7c}{40}>1$. Then $1\le x_0\le c-1$ and $h(\frac{x_0}c)<0$ in all cases. The uniform sunflower with core size $x_0$ has the polynomial $g(z)=(1-(c-x_0)z)^3-x_0z$, and $g(\frac5{8c})=h(\frac{x_0}c)<0<g(0)$. Hence $g$ has a root in $(0,\frac5{8c})$, and $\Theta_0\ge\theta_{\mathrm{sun}}(3,c;x_0)>\frac85c$.

Every shared signature of a profile of three colorings has size $2$ or $3$, so we can take $b_j=2$ for every $j$. Let $j$ be an index with $r_j\ge1$, and let $x=r_j/c$ and $\zeta=c/\Theta_0<\frac58$. Then~\eqref{eq:local_condition} reads $g_\zeta(x)\ge0$, where $g_\zeta(x)=(1-\zeta+\zeta x)^2-\frac32\zeta x$. Its derivative vanishes where $1-\zeta+\zeta x=\frac34$, that is, where $\zeta x=\zeta-\frac14$, and there $g_\zeta(x)=\frac9{16}-\frac32\big(\zeta-\frac14\big)=\frac{15}{16}-\frac32\zeta>0$. The function $g_\zeta$ is convex, so this is its minimum over all real $x$, and $g_\zeta(x)>0$ for every $x$. By Theorem~\ref{thm:local}, $\theta_{\profile}\le\Theta_{\mathrm{sun}}(3,c)$, and therefore $\Theta(3,c)=\Theta_{\mathrm{sun}}(3,c)$.

Now we determine the optimal profiles. Assume first that some shared signature of $\profile$ has size $2$. We show that $P_\profile(z)>0$ also at $z_0=1/\Theta_0$. Then $P_\profile(z)>0$ for every $0\le z\le z_0$, by the proof of Theorem~\ref{thm:local}, so the smallest positive root of $P_\profile(z)$ is larger than $z_0$, and $\theta_{\profile}<\Theta_0$. Since $\Theta_0>c$ by Lemma~\ref{lm:sun_positive}, we have $z_0<1/c$, and as in the proof of Theorem~\ref{thm:local}, with $A_j=1/(1-p_jz_0)$,
\begin{align*}
\sum_Jy_J(z_0)\le\sum_{j\suchthat r_j\ge1}C_j,\quad\text{where}\quad C_j=z_0\sum_{J\suchthat j\in J,\ \card J\ge2}w_J\frac{A_j^{\card J}}{\card J}.
\end{align*}
Let $j$ be an index with $r_j\ge1$, let $s_j$ be the number of the shared symbols of $\coloring_j$ whose signature has size $2$, and let $\lambda_j=s_j/r_j$. The other $r_j-s_j$ shared symbols of $\coloring_j$ have the signature $[3]$, so
\begin{align*}
C_j=\frac13\Big(\lambda_j\cdot\frac32\,r_jz_0A_j^2+(1-\lambda_j)\cdot r_jz_0A_j^3\Big).
\end{align*}
The first term in the parentheses is smaller than $1$, since $g_\zeta(r_j/c)>0$. The second term is $r_jz_0/(1-(c-r_j)z_0)^3$, and it is at most $1$ by Lemma~\ref{lm:sun_positive}, letting $z$ tend to $z_0$. Hence $C_j\le\frac13$, with strict inequality if $\lambda_j>0$. By our assumption, $\lambda_j>0$ for at least one $j$, so $\sum_Jy_J(z_0)<1$. By Lemma~\ref{lm:union_bound} and~\eqref{eq:price_formula}, $P_\profile(z_0)>0$, and therefore $\theta_{\profile}<\Theta_0$.

Hence every optimal profile has no shared signature of size $2$. If it has no shared symbols at all, its colorings are pairwise disjoint and its growth rate is $c<\Theta_0$. Otherwise, the only shared signature is $[3]$, with some weight $x\ge1$, and every coloring consists of these $x$ common symbols and $c-x$ private symbols. This is a uniform sunflower with core size $x$, and it is optimal if and only if $x\in X_{\mathrm{sun}}(3,c)$.
\end{proof}

For $c=2$ the inequality $\Theta_{\mathrm{sun}}(3,2)\ge\frac{16}5$ fails, and this case is covered by Theorem~\ref{thm:star}. For $t\ge4$, the condition~\eqref{eq:local_condition} does not hold for every profile, and we obtain the optimality of the uniform sunflower in two classes of profiles. In the first class, every coloring has enough private symbols. In the notation of Theorem~\ref{thm:local} with $b_j=2$ and $\Theta_0=\Theta_{\mathrm{sun}}(t,c)$, condition~\eqref{eq:local_condition} reads $(\Theta_0-c+r_j)^2\ge\frac t2r_j\Theta_0$, which is a quadratic inequality in $r_j$ that holds for $r_j=0$. We denote by $\chi_{\mathrm{sun}}(t,c)$ the smallest root in $[0,c]$ of the quadratic polynomial $(\Theta_{\mathrm{sun}}(t,c)-c+r)^2-\frac t2r\,\Theta_{\mathrm{sun}}(t,c)$ in $r$, and let $\chi_{\mathrm{sun}}(t,c)=c$ if there is no such root.

\begin{theorem}\label{thm:sharing}
Let $t\ge3$ and $c\ge2$, and assume that every coloring of $\profile$ has at most $\chi_{\mathrm{sun}}(t,c)$ shared symbols. Then $\theta_{\profile}\le\Theta_{\mathrm{sun}}(t,c)$.
\end{theorem}

\begin{proof}
Let $\Theta_0=\Theta_{\mathrm{sun}}(t,c)$ and $b_j=2$ for every $j$. For every $j$ with $r_j\ge1$, the quadratic polynomial $(\Theta_0-c+r)^2-\frac t2r\Theta_0$ is positive at $r=0$, since $\Theta_0>c$ by Lemma~\ref{lm:sun_positive}, and it has no root in $[0,r_j)$ since $r_j\le\chi_{\mathrm{sun}}(t,c)$. Hence it is non-negative at $r_j$, which is~\eqref{eq:local_condition} with $p_j=c-r_j$, multiplied by $\Theta_0^2$. By Theorem~\ref{thm:local}, $\theta_{\profile}\le\Theta_0$.
\end{proof}

Theorem~\ref{thm:sharing} gives an upper bound and not an equality, since the best uniform sunflower belongs to the class of the theorem only if its core size, which is the number of shared symbols of each of its colorings, is at most $\chi_{\mathrm{sun}}(t,c)$. This does not always hold. For instance, the best uniform sunflower with three colorings of size $2$ has core size $1$, while $\chi_{\mathrm{sun}}(3,2)<0.83$, so the class contains only the profiles of three pairwise disjoint colorings, whose growth rate is $2<\Theta_{\mathrm{sun}}(3,2)$. By the proof of Theorem~\ref{thm:three}, $\chi_{\mathrm{sun}}(3,c)=c$ for every $c\ge3$. Table~\ref{tab:sharing} lists the values for $c=10$.

\begin{table}[htbp]
\centering
\caption{The largest allowed number $\chi_{\mathrm{sun}}(t,c)$ of shared symbols per coloring in Theorem~\ref{thm:sharing}, the optimal core sizes $X_{\mathrm{sun}}(t,c)$ of the uniform sunflower, and the threshold $b_{\mathrm{sun}}(t,c)$ of Theorem~\ref{thm:blocks}, for $c=10$.}
\label{tab:sharing}
\renewcommand{\arraystretch}{1.3}
\begin{tabular}{c|ccccccccc}
$t$ & $3$ & $4$ & $5$ & $6$ & $8$ & $10$ & $20$ & $50$ & $100$\\\hline
$\chi_{\mathrm{sun}}(t,10)$ & $10$ & $5.55$ & $5.17$ & $4.98$ & $4.75$ & $4.59$ & $4.20$ & $3.71$ & $3.37$\\
$X_{\mathrm{sun}}(t,10)$ & $\set3$ & $\set3$ & $\set3$ & $\set3$ & $\set3$ & $\set3$ & $\set2$ & $\set2$ & $\set2$\\
$b_{\mathrm{sun}}(t,10)$ & $2$ & $3$ & $3$ & $3$ & $3$ & $4$ & $4$ & $5$ & $6$
\end{tabular}
\end{table}

In the second class, the colorings may share many symbols, but every shared symbol lies in many colorings. A profile without private symbols in which every symbol lies in exactly $b$ colorings has $tc/b$ symbols, so its growth rate is at most $tc/b$. This count is at most $\Theta_{\mathrm{sun}}(t,c)$ if and only if $b$ is at least
\begin{align*}
b_{\mathrm{sun}}(t,c)=\ceil{\frac{tc}{\Theta_{\mathrm{sun}}(t,c)}}.
\end{align*}
We have $2\le b_{\mathrm{sun}}(t,c)\le t$, since $c<\Theta_{\mathrm{sun}}(t,c)$ by Lemma~\ref{lm:sun_positive}, and $\Theta_{\mathrm{sun}}(t,c)<tc$ because the growth rate of a uniform sunflower is at most its number of symbols, which is $tc-(t-1)x$ for core size $x$, and the core size $0$ gives only $c$. Moreover, the largest growth rate over the integer core sizes is at most the largest growth rate over the real core sizes, so by Theorem~\ref{thm:optimal} we have $\Theta_{\mathrm{sun}}(t,c)\le\Theta^{\mathbb{R}}_{\mathrm{sun}}(t,c)=\frac{c\,tu}{tu-t+1}$, where $u=t^{1/(t-1)}$. Hence
\begin{align*}
b_{\mathrm{sun}}(t,c)\ge\frac{tc}{\Theta^{\mathbb{R}}_{\mathrm{sun}}(t,c)}=t-(t-1)\,t^{-1/(t-1)}.
\end{align*}

In Theorem~\ref{thm:blocks} we show that the same threshold suffices for every profile, also with private symbols, as long as no symbol lies in a number of colorings that is between $2$ and $b_{\mathrm{sun}}(t,c)-1$. The proof of Theorem~\ref{thm:blocks} is given in Appendix~\ref{app:design}.

\begin{theorem}\label{thm:blocks}
Let $t\ge3$ and $c\ge3$ be integers. Then the largest growth rate of a profile of $t$ colorings of size $c$ in which every shared signature has size at least $b_{\mathrm{sun}}(t,c)$ is $\Theta_{\mathrm{sun}}(t,c)$.
\end{theorem}

The best uniform sunflower belongs to the class of Theorem~\ref{thm:blocks}, since its only shared signature is $[t]$, so the largest growth rate in this class is attained by it. In the class of Theorem~\ref{thm:sharing}, in contrast, the best uniform sunflower need not lie in the class, and Theorem~\ref{thm:sharing} gives only an upper bound. For $t=3$ we have $b_{\mathrm{sun}}(3,c)=2$, so the assumption of Theorem~\ref{thm:blocks} holds for every profile of three colorings, and Theorem~\ref{thm:blocks} gives the value of $\Theta(3,c)$ in Theorem~\ref{thm:three} again. Theorems~\ref{thm:sharing} and~\ref{thm:blocks} can also be combined. Let $c\ge3$, and assume that every coloring $\coloring_j$ of $\profile$ has at most $\chi_{\mathrm{sun}}(t,c)$ shared symbols, or all the shared signatures $J$ with $j\in J$ have size at least $b_{\mathrm{sun}}(t,c)$. Then $\theta_{\profile}\le\Theta_{\mathrm{sun}}(t,c)$, since in Theorem~\ref{thm:local} we may take $b_j=2$ for the colorings of the first kind and $b_j=b_{\mathrm{sun}}(t,c)$ for the other colorings, and the proofs of Theorems~\ref{thm:sharing} and~\ref{thm:blocks} show that~\eqref{eq:local_condition} holds for each of them.

Finally, we consider colorings of size $2$. Here the answer follows from a result on partially commutative monoids. Such a monoid is defined by a finite alphabet and a \emph{commutation graph} $G$ on it, whose edges are the pairs of letters that commute. Its elements are the words over the alphabet, where two words are identified if one is obtained from the other by repeatedly exchanging two adjacent letters that commute. The growth rate $\beta(G)$ of the monoid is the exponential growth rate of the number of its elements of length $n$. By the theorem of Cartier and Foata~\cite{CartierFoata1969}, $1/\beta(G)$ is the smallest positive root of the polynomial $\sum_{K}(-z)^{\card K}$, where the sum runs over all the cliques $K$ of $G$, including the empty clique. Gubarev~\cite{gubarev2018pc} studied the largest growth rate of a partially commutative monoid with a given number of letters and a given number of commuting pairs. Let $n\ge2$ and $k=\binom d2+e$ with integers $1\le d\le n-1$ and $0\le e<d$. By~\cite[Theorem~8.1]{gubarev2018pc}, among all the graphs $G$ with $n$ vertices and $k$ edges, the growth rate $\beta(G)$ is the largest for the graph that consists of a clique on $d$ vertices, one more vertex that is adjacent to exactly $e$ vertices of this clique, and $n-d-1$ vertices without edges. From this result we can deduce Theorem~\ref{thm:star}.

\begin{theorem}\label{thm:star}
Let $t\ge2$ be an integer. Then $\Theta(t,2)=\Theta_{\mathrm{sun}}(t,2)$, and $\mathcal O(t,2)$ consists exactly of the uniform sunflowers with $t$ colorings of size $2$ and core size $1$.
\end{theorem}

The optimal profile here consists of $t$ colorings with one common symbol, and its growth rate is the largest root of $(\theta-1)^t-\theta^{t-1}$.

\begin{proof}
The best uniform sunflower with $t$ colorings of size $2$ is, after renaming its symbols, a profile in $\setprofiles{2}^{(t)}$, so $\Theta(t,2)\ge\Theta_{\mathrm{sun}}(t,2)$. It remains to show that $\theta_{\profile}\le\Theta_{\mathrm{sun}}(t,2)$ for every $\profile\in\setprofiles{2}^{(t)}$. First we connect the two settings. Let $\profile'$ be a coloring profile over $\alphabet_n$ in which every coloring has size at least $2$, and let $G$ be the complement of its covered graph, that is, the graph on $\alphabet_n$ whose edges are the pairs that are not covered by $\profile'$. A set of symbols is a clique of $G$ if and only if no two of its symbols are covered, that is, if and only if it is an independent set of $\profile'$. Hence $\sum_K(-z)^{\card K}$ over the cliques of $G$ is the independence polynomial $P_{\profile'}(z)$. If $\cup\profile'=\alphabet_n$, then by Theorem~\ref{thm:capacity} the growth rate of $\profile'$ is $\beta(G)$. If some symbols of $\alphabet_n$ lie in no coloring, each of them is a vertex of the covered graph without edges, and it multiplies $P_{\profile'}(z)$ by $1-z$. This does not change the smallest positive root, which is at most $1$ since $\beta(G)\ge1$, so by Proposition~\ref{rem:not_covering}, the growth rate of $\profile'$ is $\beta(G)$ also in this case. In words, the commuting letters of the monoid are the pairs of symbols that no coloring contains together, and the growth rate of the profile is the growth rate of the monoid.

Now let $\profile\in\setprofiles{2}^{(t)}$. Since $\card{\cup\profile}\le2t$, we may view $\profile$ as a profile over $\alphabet_{2t}$, and by the first part of the proof its growth rate is still $\beta(G)$, where $G$ is the complement of its covered graph on $\alphabet_{2t}$. Its colorings are $t$ distinct pairs, so it covers exactly $t$ pairs, and $G$ has $2t$ vertices and
\begin{align*}
k=\binom{2t}{2}-t=\binom{2t-1}{2}+(t-1)
\end{align*}
edges, so $d=2t-1$ and $e=t-1$ in~\cite[Theorem~8.1]{gubarev2018pc}. The extremal graph consists of a clique on $2t-1$ vertices and one more vertex $a$ that is adjacent to $t-1$ of them, and there are no further vertices. Its complement has exactly the $t$ edges between $a$ and the other $t$ vertices of the clique, so it is the star $K_{1,t}$ together with $t-1$ vertices without edges. This is the covered graph of the uniform sunflower with $t$ colorings of size $2$ and core $\set a$, over an alphabet with $t-1$ additional symbols. Hence, by the first part of the proof, the growth rate of $\profile$ is at most the growth rate of this sunflower, which is $\theta_{\mathrm{sun}}(t,2;1)$, and by Theorem~\ref{thm:family_capacities} it is the largest root of $(\theta-1)^t-\theta^{t-1}$.

Finally, a uniform sunflower with colorings of size $2$ has core size $0$ or $1$. With core size $0$ its growth rate is $2$, and with core size $1$ it is larger than $2$ by Lemma~\ref{lm:sun_positive}, so $\Theta_{\mathrm{sun}}(t,2)=\theta_{\mathrm{sun}}(t,2;1)$. Hence $\theta_{\profile}\le\Theta_{\mathrm{sun}}(t,2)$ for every $\profile\in\setprofiles{2}^{(t)}$, and therefore $\Theta(t,2)=\Theta_{\mathrm{sun}}(t,2)$.

It remains to show that every optimal profile is a uniform sunflower with core size $1$. For $t=2$, a profile of two distinct colorings of size $2$ either has one common symbol, or its colorings are disjoint and its growth rate is $2$. Let $t\ge3$, and let $\profile$ be an optimal profile. Then $\beta(G)=\beta(H)$, where $G$ is the complement of the covered graph of $\profile$ on $\alphabet_{2t}$ as above, and $H$ is the extremal graph above, with $n=2t$ vertices and $k$ edges. By~\cite[Corollary~9.1]{gubarev2018pc}, the extremal graph of~\cite[Theorem~8.1]{gubarev2018pc} is the only graph with $n$ vertices and $k$ edges with the largest growth rate, unless $e=1$. Here $e=t-1\ge2$, so $G$ is isomorphic to $H$. Hence the covered graph of $\profile$ is a star with $t$ edges together with vertices without edges. The covered pairs of $\profile$ are exactly its $t$ colorings, so its colorings are the $t$ edges of this star, and $\profile$ is a uniform sunflower with core size $1$.
\end{proof}

\subsection{Summary}\label{subsec:design_conjecture}

By Theorems~\ref{thm:three} and~\ref{thm:star} and the case $t=2$, the answer to Problem~\ref{problem:design} for $t\le3$ and for $c=2$ is that the optimal profiles are exactly the best uniform sunflowers. In particular, Conjecture~\ref{conj:sunflower} below holds in these cases. By Theorem~\ref{thm:blocks}, the best uniform sunflower is also optimal among the profiles in which every shared symbol lies in many colorings, by Theorem~\ref{thm:sharing} no profile in which every coloring has few shared symbols has a larger growth rate, and by Theorem~\ref{thm:kappa} no profile beats the real maximum of uniform sunflowers by more than a factor of $1.695$. The results are summarized in Table~\ref{tab:design_summary}. We conjecture that the uniform sunflower is always optimal.

\begin{table}[htbp]
\centering
\caption{Summary of the growth rate results of Section~\ref{sec:design}: non-full profiles over $\alphabet_q$, the design problem and its special classes, and upper bounds.}
\label{tab:design_summary}
\renewcommand{\arraystretch}{1.4}
\begin{tabular}{l|l|l}
Profiles & Result & Reference\\\hline
Exactly $m$ pairs not covered, no triangle & $\theta_{\profile}=\dfrac{q+\sqrt{q^2-4m}}{2}$ & Theorem~\ref{thm:m_pairs}\\
Not full, colorings of size at least $2$ & $\theta_{\profile}\le\frac{q+\sqrt{q^2-4}}{2}$ & Corollary~\ref{cor:one_pair}\\\hline
$t=2$ & $\Theta(2,c)=\Theta_{\mathrm{sun}}(2,c)$ & Subsection~\ref{subsec:design_problem}\\
$t=3$, $c\ge3$ & $\Theta(3,c)=\Theta_{\mathrm{sun}}(3,c)$, only sunflowers & Theorem~\ref{thm:three}\\
$c=2$ & $\Theta(t,2)=\Theta_{\mathrm{sun}}(t,2)$, only the star & Theorem~\ref{thm:star}\\
At most $\chi_{\mathrm{sun}}(t,c)$ shared symbols per coloring & $\theta_{\profile}\le\Theta_{\mathrm{sun}}(t,c)$ & Theorem~\ref{thm:sharing}\\
Shared signatures of size at least $b_{\mathrm{sun}}(t,c)$, $c\ge3$ & $\max\theta_{\profile}=\Theta_{\mathrm{sun}}(t,c)$ & Theorem~\ref{thm:blocks}\\\hline
$t\ge4$ & $\Theta(t,c)\le tc/2$ & Corollary~\ref{cor:half}\\
$t\ge3$ & $\Theta(t,c)\le1.695\,\Theta^{\mathbb{R}}_{\mathrm{sun}}(t,c)$ & Theorem~\ref{thm:kappa}\\
Signatures of size at most $2$, $c\ge3$ & $\sup\theta_{\profile}=4(c-1)$, not attained & Theorem~\ref{thm:two_colorings}
\end{tabular}
\end{table}

\begin{conjecture}\label{conj:sunflower}
For all integers $t\ge2$ and $c\ge2$, $\Theta(t,c)=\Theta_{\mathrm{sun}}(t,c)$, and $\mathcal O(t,c)$ consists exactly of the uniform sunflowers with a core size in $X_{\mathrm{sun}}(t,c)$.
\end{conjecture}

We checked Conjecture~\ref{conj:sunflower} by an exhaustive computer search for some parameters. Up to renaming the symbols, a profile of $t$ colorings of size $c$ is determined by the weights $w_J$ of its signatures, and we enumerated all the weights that give $t$ distinct colorings of size $c$. For every profile other than the best uniform sunflowers, we verified that its growth rate is smaller than a rational number $T<\Theta_{\mathrm{sun}}(t,c)$. For this we evaluated, at $z=1/T$, the polynomials of the profiles that consist of the symbols whose signatures lie in $\set{1,\ldots,i}$, for $i=1,\ldots,t$, using the recursion behind Lemma~\ref{lm:signature_formula}, and checked that they are all positive. All the computations use exact integer arithmetic. In all these cases the best uniform sunflowers are the only optimal profiles. Together with Theorems~\ref{thm:three} and~\ref{thm:star}, the conjecture remains open for $t=4$ with $c\ge11$, for $t=5$ with $c\ge5$, and for $t\ge6$ with $c\ge3$.

\section{Conclusions}\label{sec:concl}
We studied sequence reconstruction over coloring channels. A coloring profile reconstructs every input if and only if it covers every pair of symbols, and otherwise its growth rate is the inverse of the smallest positive root of the independence polynomial of its covered graph. We showed that computing the capacity is \#P-hard in general, while grouping the symbols by their signatures gives an algorithm whose running time is exponential only in the number of colorings. We computed the growth rates of sunflowers, paths, cycles and uniform paths, found the intersection sizes that maximize them, and studied the design of a profile of $t$ colorings of size $c$ with the largest growth rate.

Several questions remain open. The main one is Conjecture~\ref{conj:sunflower}, that the best uniform sunflower is optimal for all $t$ and $c$. We proved it for $t\le3$ and for $c=2$, including the uniqueness of the optimal profiles, and we showed that no profile in two classes of profiles beats the best uniform sunflower. We also showed that no profile beats the best uniform sunflower with a real core size by more than a factor that tends to $1$ as $t$ grows. For a fixed $c$, the best integer core size stays below this real maximum by a factor that does not tend to $1$, so the asymptotic optimality of the uniform sunflower with an integer core size is also open. Second, our hardness result holds for an additive error of order $2^{-O(q\log q)}$, and the complexity of computing the capacity up to an additive error that is polynomially small in $q$ is open. For a constant additive error, the deterministic membership test of~\cite{harvey2018computing} for the Shearer region with slack $\alpha$, which runs in time $(n/\alpha)^{O(\sqrt{n/\alpha}\log d)}$ on a graph with $n$ vertices and maximum degree $d$, together with a binary search, approximates the capacity in time that is subexponential in $q$, for every $t$. Third, the capacity is the largest rate of codes whose codewords are uniquely reconstructed from their outputs, and the construction of such codes with efficient encoders and decoders is left for future work.

\appendices
\section{Approximating the Smallest Root}\label{app:root}
We use the following classical result on the real roots of polynomials with integer coefficients, see~\cite[Chapter~10]{basu2006algorithms}.

\begin{lemma}\label{lm:root_isolation}
Let $f$ be a non-zero polynomial with integer coefficients, of degree at most $d$, whose coefficients have at most $\tau$ bits, and let $L\ge1$. Then pairwise disjoint intervals with rational endpoints, each of length at most $2^{-L}$, such that every real root of $f$ lies in exactly one of them and every interval contains exactly one real root of $f$, can be computed with a number of bit operations that is polynomial in $d$, $\tau$ and $L$.
\end{lemma}

\begin{proof}[Proof of Theorem~\ref{thm:root}]
By Theorem~\ref{thm:algorithm}, $P_\profile(z)$ has integer coefficients of $O(t\log q)$ bits and degree at most $t$, so it satisfies the conditions of Lemma~\ref{lm:root_isolation} with $d=t$ and $\tau=O(t\log q)$. Since $\card{\setoutput_q^{(n)}(\profile)}\le q^n$, we have $\capacity{q,\profile}\le\log_2q$, so $\rho\ge\frac1q$ by Theorem~\ref{thm:capacity}. Moreover, by the proof of Theorem~\ref{thm:capacity}, every root of $P_\profile(z)$ has modulus at least $\rho\ge\frac1q$.

Let $\delta=\frac{\varepsilon}{2q}$. We apply Lemma~\ref{lm:root_isolation} with $L=\lceil\log_2(1/\delta)\rceil$, so that the intervals have length at most $\delta<\frac1q$. Since every root has modulus at least $\frac1q$, every interval that contains a positive root lies in $(0,\infty)$, and every interval that contains a negative root lies in $(-\infty,0)$. Hence the leftmost interval that lies in $(0,\infty)$ contains $\rho$, and its left endpoint $x$ satisfies $\card{x-\rho}\le\delta\le\varepsilon$. Since $L=O\big(\log q+\log(1/\varepsilon)\big)$, the number of operations is polynomial in $t$, $\log q$ and $\log(1/\varepsilon)$.
\end{proof}

\begin{proof}[Proof of Corollary~\ref{cor:algorithm_capacity}]
We compute $P_\profile(z)$ by Algorithm~\ref{alg:polynomial}, with $O(2^t\cdot q\cdot t)$ operations by Theorem~\ref{thm:algorithm}. Let $\rho$ be the smallest positive root of $P_\profile(z)$. By Theorem~\ref{thm:root}, we compute $x$ with $\card{x-\rho}\le\frac{\varepsilon}{3q}$, with $\mathrm{poly}\big(t,\log q,\log(1/\varepsilon)\big)$ operations. Since $\card{\setoutput_q^{(n)}(\profile)}\le q^n$, we have $\capacity{q,\profile}\le\log_2q$, so $\rho\ge\frac1q$ by Theorem~\ref{thm:capacity}, and hence $x\ge\frac1q-\frac{\varepsilon}{3q}\ge\frac{2}{3q}$. By the mean value theorem, there exists $\xi$ between $x$ and $\rho$, so $\xi\ge\frac{2}{3q}$, with
\begin{align*}
\Big|\log_2\frac1x-\log_2\frac1\rho\Big|=\frac{\card{x-\rho}}{\xi\ln2}\le\frac{\varepsilon}{3q}\cdot\frac{3q}{2\ln2}=\frac{\varepsilon}{2\ln2}<\frac34\varepsilon.
\end{align*}
Since $\capacity{q,\profile}=\log_2(1/\rho)$ by Theorem~\ref{thm:capacity}, computing $\log_2(1/x)$ up to an additive error $\frac\varepsilon4$, which takes $\mathrm{poly}\big(\log q,\log(1/\varepsilon)\big)$ operations~\cite{brent1976fast}, gives $\capacity{q,\profile}$ up to an additive error $\varepsilon$.
\end{proof}

\section{Proof of Theorem~\ref{thm:hardness}}\label{app:hardness}
In Subsection~\ref{app:roots} we locate the smallest positive roots of the polynomials $P_E(z)-mz$ and show that they are well separated. In Subsection~\ref{app:recover} we show that approximations of these roots suffice to recover the numbers $\cliquenum{k}(E)$ (Theorem~\ref{thm:recover}), and we complete the proof of Theorem~\ref{thm:hardness}.

\subsection{Location and Separation of the Roots}\label{app:roots}
Let $H=(V,E)$ be a simple graph with $n$ vertices. For $m\ge8n$ let $f_m(z)=P_E(z)-mz$.

\begin{lemma}\label{lm:root_location}
For every $m\ge8n$, the polynomial $f_m$ is strictly decreasing on $[0,\frac1{2n}]$ and has exactly one root $\rho_m$ in this interval, and $\rho_m$ is the smallest positive root of $f_m$. Moreover,
\[
\frac1{2(2n+m)}\le\rho_m\le\frac2m,
\]
and for every two integers $8n\le m<m'$,
\[
\rho_m-\rho_{m'}\ge\frac{m'-m}{2(4n+m')^2}.
\]
\end{lemma}

\begin{proof}
Write $P_E(z)=1+S(z)$ with $S(z)=\sum_{k\ge1}(-1)^k\cliquenum{k}(E)z^k$. Every independent set of size $k$ is a subset of $V$ of size $k$, so $\cliquenum{k}(E)\le\binom nk\le n^k$. Let $0\le z\le\frac1{2n}$, so $nz\le\frac12$. Then
\[
\card{S(z)}\le\sum_{k\ge1}(nz)^k=\frac{nz}{1-nz}\le2nz
\quad\text{and}\quad
\card{S'(z)}\le\sum_{k\ge1}kn^kz^{k-1}=\frac{n}{(1-nz)^2}\le4n.
\]
Hence $f_m'(z)=S'(z)-m\le4n-m<0$, so $f_m$ is strictly decreasing on $[0,\frac1{2n}]$, and $\card{f_m'(z)}\le4n+m$ there. For $0\le z\le\frac1{2(2n+m)}$ we have $f_m(z)\ge1-(2n+m)z\ge\frac12>0$. The point $z=\frac2m$ satisfies $z\le\frac1{4n}$ since $m\ge8n$, and $f_m(\frac2m)\le1+\frac{4n}m-2\le-\frac12<0$. Hence $f_m$ has exactly one root $\rho_m$ in $[0,\frac1{2n}]$, and $\frac1{2(2n+m)}\le\rho_m\le\frac2m$. Since $f_m(0)=1$ and $f_m$ is decreasing, $f_m>0$ on $[0,\rho_m)$, so $\rho_m$ is the smallest positive root of $f_m$.

Now let $8n\le m<m'$. Since $f_m(\rho_m)=0$, we have $f_{m'}(\rho_m)=f_m(\rho_m)-(m'-m)\rho_m=-(m'-m)\rho_m<0$. The polynomial $f_{m'}$ is positive on $[0,\rho_{m'})$, so $\rho_{m'}<\rho_m$. Both roots lie in $[0,\frac1{2n}]$, where $\card{f_{m'}'}\le4n+m'$, so by the mean value theorem
\[
(m'-m)\rho_m=\card{f_{m'}(\rho_m)-f_{m'}(\rho_{m'})}\le(4n+m')(\rho_m-\rho_{m'}).
\]
Since $\rho_m\ge\frac1{2(2n+m)}\ge\frac1{2(4n+m')}$, this gives the claim.
\end{proof}

\subsection{Recovering the Coefficients}\label{app:recover}
We use the following elementary bound on polynomial interpolation.

\begin{lemma}\label{lm:interp}
Let $g(z)=\sum_{k=0}^{n}b_kz^k$ be a real polynomial, let $x_0,\ldots,x_n\in[0,1]$ be distinct, and let $y_0,\ldots,y_n$ be real numbers with $\card{g(x_i)-y_i}\le\eta$ for every $i$. Let $\tilde g(z)=\sum_{k=0}^{n}\tilde b_kz^k$ be the polynomial of degree at most $n$ with $\tilde g(x_i)=y_i$ for every $i$. Then for every $k$,
\[
\card{b_k-\tilde b_k}\le(n+1)\,\eta\,\max_{0\le i\le n}\prod_{j\ne i}\frac{2}{\card{x_i-x_j}}.
\]
\end{lemma}

\begin{proof}
Let $p_i(z)=\prod_{j\ne i}\frac{z-x_j}{x_i-x_j}$ be the Lagrange basis polynomials. The polynomial $g-\tilde g$ has degree at most $n$ and takes the value $g(x_i)-y_i$ at every $x_i$, so by the uniqueness of interpolation, $g-\tilde g=\sum_i\big(g(x_i)-y_i\big)p_i$. Expanding the product $\prod_{j\ne i}(z-x_j)$, every coefficient of it has absolute value at most $\prod_{j\ne i}(1+\card{x_j})\le2^n$. Hence every coefficient of $p_i$ has absolute value at most $\prod_{j\ne i}\frac{2}{\card{x_i-x_j}}$, and $\card{b_k-\tilde b_k}\le\sum_i\eta\prod_{j\ne i}\frac{2}{\card{x_i-x_j}}$, which gives the claim.
\end{proof}

\begin{theorem}\label{thm:recover}
Let $H=(V,E)$ be a simple graph with $n$ vertices, at least one edge and no isolated vertices, and let $x_{8n},\ldots,x_{9n}$ be real numbers with $\card{x_m-\rho_m}\le\frac14(64n)^{-2(n+1)}$ for every $m$. Then the system of linear equations
\begin{align*}
\sum_{k=0}^{n}(-1)^kc_k\,x_m^k=mx_m,\qquad m=8n,\ldots,9n,
\end{align*}
has a unique solution $(c_0,\ldots,c_n)$, and $\card{c_k-\cliquenum{k}(E)}\le\frac14$ for every $k$.
\end{theorem}

\begin{proof}[Proof of Theorem~\ref{thm:recover}]
Let $M=8n$ and $L=M+5n$, and let
\begin{align*}
\delta=\frac{1}{4(n+1)L(8L^2)^n}\quad\text{and}\quad\varepsilon=\frac14(8M)^{-2(n+1)}=\frac14(64n)^{-2(n+1)},
\end{align*}
so that $\card{x_m-\rho_m}\le\varepsilon$ for $M\le m\le M+n$. Since $L\le2M$, we have $\frac1\delta\le8(n+1)M(32M^2)^n\le(8M)^{2(n+1)}$, and hence $\varepsilon\le\frac\delta4$.

By Lemma~\ref{lm:hub_gadget}, $P_{E_m}(z)=P_E(z)-mz$, so $\rho_m$ is the root of Lemma~\ref{lm:root_location}. Since $4n+m\le L$ for $M\le m\le M+n$, Lemma~\ref{lm:root_location} gives $\frac1{26n}\le\rho_m\le\frac1{4n}$ and $\card{\rho_m-\rho_{m'}}\ge s\card{m-m'}$ with $s=\frac1{2L^2}$. Since $\varepsilon<\frac1{26n}$, we get $x_m\in[0,\frac1{2n}]$ for every $m$. Since $\varepsilon\le\delta\le\frac s4$, the points $x_m$ satisfy $\card{x_m-x_{m'}}\ge\frac s2$ for $m\ne m'$, so they are distinct, the matrix of the system is an invertible Vandermonde matrix, and the solution is unique. Equivalently, $\tilde g(z)=\sum_k(-1)^kc_kz^k$ is the polynomial of degree at most $n$ with $\tilde g(x_m)=mx_m$ for every $m$.

We apply Lemma~\ref{lm:interp} with $g=P_E$, the points $x_m$ and the values $y_m=mx_m$. Since $P_E(\rho_m)=m\rho_m$, we have
\[
P_E(x_m)-y_m=\big(P_E(x_m)-mx_m\big)-\big(P_E(\rho_m)-m\rho_m\big),
\]
and since $x_m$ and $\rho_m$ lie in $[0,\frac1{2n}]$, the derivative bound $\card{f_m'}\le4n+m$ in the proof of Lemma~\ref{lm:root_location} gives $\card{P_E(x_m)-y_m}\le(4n+m)\varepsilon\le L\varepsilon$. Hence, by Lemma~\ref{lm:interp}, every coefficient $(-1)^kc_k$ of $\tilde g$ differs from the corresponding coefficient $(-1)^k\cliquenum{k}(E)$ of $P_E$ by at most
\[
(n+1)\,L\varepsilon\,\Big(\frac{2}{s/2}\Big)^n=(n+1)\,L\,(8L^2)^n\,\varepsilon=\frac{\varepsilon}{4\delta}\le\frac1{16}\le\frac14.
\]
\end{proof}

\begin{proof}[Proof of Theorem~\ref{thm:hardness}]
Let $H=(V,E)$ be a simple graph. If $H$ has no edges, then $P_E(z)=(1-z)^{\card V}$. Otherwise, we remove its isolated vertices, which only divides $P_E(z)$ by a power of $1-z$. For $m=8n,\ldots,9n$, we compute the capacity $\log_2(1/\rho_m)$ of $E_m$ up to $\frac14(64n)^{-2(n+1)}=2^{-O(n\log n)}$. Since the map $C\mapsto2^{-C}$ has a derivative of absolute value at most $1$ for $C\ge0$, this gives approximations $x_m$ of $\rho_m$ as in Theorem~\ref{thm:recover}. We solve the system of Theorem~\ref{thm:recover} and round the solution to the nearest integers, which gives $\cliquenum{0}(E),\ldots,\cliquenum{n}(E)$. The profiles $E_m$ have size polynomial in $n$ and alphabets of size $n+m=O(n)$, so the precision is $2^{-O(q\log q)}$, and all the other steps take time polynomial in $n$.

If all the colorings must have the size $c$, we may assume that $8n\ge c$, since smaller graphs have constant size, and we replace the colorings of $E_m$, whose size is $m+2>c$, by the profile whose colorings are the distinct sets of size $c$ that are contained in some coloring of $E_m$. Different colorings of $E_m$ may contain the same set of size $c$, for instance a subset of $\set{h_1,\ldots,h_m}$, and every such set appears only once. Since $2\le c<m+2$, a pair of distinct symbols lies in one of these sets if and only if it lies in a coloring of $E_m$, so the alphabet, the covered pairs, the covered graph and the independence polynomial do not change. The new profile has at most $\card{E}\binom{m+2}{c}$ colorings, which is polynomial in $n$ for a fixed $c$.
\end{proof}

\section{Proof of Theorem~\ref{thm:optimal}}\label{app:families}

In each family of Theorem~\ref{thm:optimal}, we find a point $x_0$ in the interval of $x$ such that the growth rate, viewed as a function $\psi(x)$ of $x$, is strictly increasing to the left of $x_0$ and strictly decreasing to its right. Then $x_0$ is the unique real maximizer, and $\psi(x_0)$ is the real maximum. We first prove three lemmas. Lemma~\ref{lm:opt_cs} handles the closed formula for paths and cycles, and Lemmas~\ref{lm:sunflower_root} and~\ref{lm:opt_sunflower} handle sunflowers, for which the growth rate is only given as a root of a polynomial.

\begin{lemma}\label{lm:opt_cs}
Let $c>0$ and $0<\gamma<1$, let $\kappa=2-\gamma^2$, and let $f(x)=\big(\gamma\sqrt x+\sqrt{c-\kappa x}\big)^2$ for $x\in[0,c/2]$. Then $f$ is strictly increasing on $[0,x_0]$ and strictly decreasing on $[x_0,c/2]$, where $x_0=\frac{\gamma^2c}{2\kappa}$, and $f(x_0)=\frac{2c}{\kappa}$.
\end{lemma}

\begin{proof}
Since $\kappa<2$, we have $c-\kappa x>0$ for $x\in[0,c/2]$, so $g(x)=\gamma\sqrt x+\sqrt{c-\kappa x}$ is well defined and positive, and $f=g^2$. By the Cauchy--Schwarz inequality,
\begin{align*}
g(x)=\frac{\gamma}{\sqrt\kappa}\cdot\sqrt{\kappa x}+1\cdot\sqrt{c-\kappa x}\le\sqrt{\frac{\gamma^2}{\kappa}+1}\cdot\sqrt{\kappa x+c-\kappa x}=\sqrt{\frac{2c}{\kappa}},
\end{align*}
since $\gamma^2+\kappa=2$, with equality if and only if $\sqrt{\kappa x}=\frac{\gamma}{\sqrt\kappa}\sqrt{c-\kappa x}$, that is, $\kappa^2x=\gamma^2(c-\kappa x)$, or $x=\frac{\gamma^2c}{\kappa(\kappa+\gamma^2)}=x_0$. Since $\gamma^2<1<\kappa$, we have $x_0<c/2$. Hence $f(x)\le\frac{2c}{\kappa}$, with equality only at $x_0$. The functions $\sqrt x$ and $\sqrt{c-\kappa x}$ are strictly concave, so $g$ is strictly concave, and a strictly concave function is strictly increasing before its maximum and strictly decreasing after it. Since $g>0$, the same holds for $f=g^2$.
\end{proof}

\begin{lemma}\label{lm:sunflower_root}
Let $t\ge2$, let $m_1,\ldots,m_t\ge0$ and $x\ge0$ be real numbers with $c=\max_im_i+x>0$, and let $E(\theta)=\prod_{i=1}^t(\theta-m_i)-x\theta^{t-1}$. Then the largest real root of $E$ is at least $c$.
\end{lemma}

\begin{proof}
Let $j$ be an index with $m_j+x=c$. For every $i$ we have $0\le c-m_i\le c$, and $c-m_j=x$. Hence
\begin{align*}
E(c)=x\prod_{i\ne j}(c-m_i)-xc^{t-1}=x\Big(\prod_{i\ne j}(c-m_i)-c^{t-1}\Big)\le0.
\end{align*}
Since $E$ is monic, $E(\theta)\to\infty$ as $\theta\to\infty$, and by the intermediate value theorem $E$ has a root in $[c,\infty)$.
\end{proof}

\begin{lemma}\label{lm:opt_sunflower}
Let $t\ge2$ and $1\le c_1\le\cdots\le c_t$. For a real $x\in[0,c_1]$, let $\psi(x)$ be the largest positive root of $\prod_{i=1}^t(\theta-c_i+x)-x\theta^{t-1}$, and for $\tau\ge c_t$ let
\begin{align*}
F(x,\tau)=\prod_{i=1}^t\Big(1-\frac{c_i-x}{\tau}\Big)-\frac x\tau.
\end{align*}
Then, for every $\tau\ge c_t$, the function $F(\cdot,\tau)$ is strictly convex on $[0,c_1]$, and $\psi(x)\ge\tau$ if and only if $F(x,\tau)\le0$. Moreover, if $\tau_0\ge c_t$ and $x_0\in(0,c_1]$ satisfy $F(x_0,\tau_0)=0$ and $F(x,\tau_0)\ge0$ for every $x\in[0,c_1]$, then $\psi$ is strictly increasing on $[0,x_0]$ and strictly decreasing on $[x_0,c_1]$, and its maximum is $\psi(x_0)=\tau_0$.
\end{lemma}

\begin{proof}
Let $E_x(\theta)=\prod_{i=1}^t(\theta-c_i+x)-x\theta^{t-1}$, so that $F(x,\tau)=E_x(\tau)/\tau^t$. By Lemma~\ref{lm:sunflower_root} with $m_i=c_i-x$, we have $\psi(x)\ge c_t$.

Fix $\tau\ge c_t$ and let $\alpha_i=\tau-c_i\ge0$. Then $F(x,\tau)=\tau^{-t}\prod_{i=1}^t(\alpha_i+x)-\frac x\tau$. The product is a polynomial in $x$ of degree $t$ with non-negative coefficients and leading coefficient $1$, so its second derivative has non-negative coefficients and the coefficient $t(t-1)>0$ of $x^{t-2}$. Hence the second derivative of $F(\cdot,\tau)$ is positive on $(0,c_1]$, and $F(\cdot,\tau)$ is strictly convex on $[0,c_1]$.

Each factor $1-\frac{c_i-x}{\tau}$ is non-negative and non-decreasing in $\tau\ge c_t$, and $-\frac x\tau$ is non-decreasing in $\tau$. Hence $F(x,\cdot)$ is non-decreasing on $[c_t,\infty)$, and strictly increasing if $x>0$. If $x>0$, then $F(x,\psi(x))=0$ and $\psi(x)\ge c_t$, so $F(x,\tau)\le0$ if and only if $\tau\le\psi(x)$. If $x=0$, then $E_0(\theta)=\prod_i(\theta-c_i)$, so $\psi(0)=c_t$, and $F(0,\tau)=\prod_i(1-c_i/\tau)\ge0$, with equality if and only if $\tau=c_t$. In both cases, $\psi(x)\ge\tau$ if and only if $F(x,\tau)\le0$.

Now let $\tau_0$ and $x_0$ be as in the statement. Since $F(x_0,\tau_0)=0$, we have $\psi(x_0)\ge\tau_0$. If $\psi(x_0)>\tau_0$, then $F(x_0,\psi(x_0))=0=F(x_0,\tau_0)$, which contradicts the strict monotonicity of $F(x_0,\cdot)$. Hence $\psi(x_0)=\tau_0$. By strict convexity, $F(x,\tau_0)>0$ for every $x\ne x_0$, so $\psi(x)<\tau_0$ for every $x\ne x_0$. Finally, let $0\le x<x'<x_0$ and assume that $\psi(x)\ge\psi(x')$. Let $\tau=\psi(x')\ge c_t$. Then $F(x,\tau)\le0$, and $F(x_0,\tau)\le0$ since $\psi(x_0)>\tau$. By strict convexity, $F(x',\tau)<0$, while $F(x',\tau)=0$ since $x'>0$. This contradiction shows that $\psi$ is strictly increasing on $[0,x_0]$, and the proof that it is strictly decreasing on $[x_0,c_1]$ is symmetric.
\end{proof}

\begin{proof}[Proof of Theorem~\ref{thm:optimal}]
\emph{Pairs.} By Theorem~\ref{thm:family_capacities} and the extension to the domain, $\psi(x)=\theta_{\mathrm{pair}}(c_1,c_2;x)$ is the function of Lemma~\ref{lm:opt_sunflower} with $t=2$. Let $\tau_0=\frac13\big(c_1+c_2+2R\big)$ and $x_0=\frac12(c_1+c_2-\tau_0)=\frac13\big(c_1+c_2-R\big)$. Since $4R^2-(2c_2-c_1)^2=3c_1^2\ge0$, we have $\tau_0\ge c_2$. Since $R<c_1+c_2$, we have $x_0>0$. The inequality $x_0\le c_1$ is equivalent to $c_2-2c_1\le R$, which holds trivially if $c_2\le2c_1$, and otherwise by squaring, since $R^2-(c_2-2c_1)^2=3c_1(c_2-c_1)\ge0$. The function $G(x)=\tau_0^2F(x,\tau_0)=(\tau_0-c_1+x)(\tau_0-c_2+x)-x\tau_0$ is a quadratic polynomial in $x$ with leading coefficient $1$, which is minimal at $x=x_0$, and
\begin{align*}
G(x_0)=\frac{\tau_0^2-(c_2-c_1)^2}{4}-\frac{\tau_0(c_1+c_2-\tau_0)}{2}=\frac{3\tau_0^2-2(c_1+c_2)\tau_0-(c_2-c_1)^2}{4}=0,
\end{align*}
since the roots of $3\tau^2-2(c_1+c_2)\tau-(c_2-c_1)^2$ are $\frac13\big(c_1+c_2\pm2R\big)$. Hence $F(x,\tau_0)\ge0$ for every $x$, and Lemma~\ref{lm:opt_sunflower} gives the claim.

\emph{Uniform sunflowers.} Let $\tau_0=\frac{c\,tu}{tu-t+1}$ and $x_0=\frac{c}{tu-t+1}$. Since $u>1$, we have $tu-t+1>1$, so $\tau_0>c$ and $x_0\in(0,c)$. Moreover, $u^{t-1}=t$. The derivative of $F(x,\tau_0)=\big(1-\frac{c-x}{\tau_0}\big)^t-\frac{x}{\tau_0}$ with respect to $x$ is $\frac1{\tau_0}\big(t\big(1-\frac{c-x}{\tau_0}\big)^{t-1}-1\big)$. At $x_0$ we have $1-\frac{c-x_0}{\tau_0}=1-\frac{tu-t}{tu}=\frac1u$, so the derivative vanishes, and since $F(\cdot,\tau_0)$ is convex, its minimum is
\begin{align*}
F(x_0,\tau_0)=\frac1{u^t}-\frac{x_0}{\tau_0}=\frac1{tu}-\frac1{tu}=0.
\end{align*}
Hence $F(x,\tau_0)\ge0$ for every $x\in[0,c]$, and Lemma~\ref{lm:opt_sunflower} gives the claim.

It remains to show that $x_0/c=\frac{1}{1+g(t)}$ is strictly decreasing in $t$ and tends to $0$, where $g(t)=tu-t=t^{t/(t-1)}-t$. We show that $g$ is strictly increasing on $(1,\infty)$ and tends to infinity. Let $h(t)=\frac{t\ln t}{t-1}$, so that $t^{t/(t-1)}=e^{h(t)}$ and $h'(t)=\frac{t-1-\ln t}{(t-1)^2}$. Then
\begin{align*}
g'(t)=e^{h(t)}\,\frac{t-1-\ln t}{(t-1)^2}-1.
\end{align*}
Since $e^{v}>1+v$ for $v>0$, we have $e^{h(t)}=t\,e^{\ln t/(t-1)}>t\,\frac{t-1+\ln t}{t-1}$. Moreover, $t-1-\ln t>0$ for $t>1$. Hence
\begin{align*}
g'(t)>\frac{t\big((t-1)^2-\ln^2t\big)}{(t-1)^3}-1=\frac{(t-1)^2-t\ln^2t}{(t-1)^3}.
\end{align*}
With $w=\sqrt t>1$, the numerator is non-negative if and only if $\frac{t-1}{\sqrt t}\ge\ln t$, that is, $k(w)=w-\frac1w-2\ln w\ge0$. This holds since $k(1)=0$ and $k'(w)=\big(1-\frac1w\big)^2\ge0$. Hence $g'(t)>0$ for every $t>1$. Finally, $g(t)=t\big(e^{\ln t/(t-1)}-1\big)\ge\frac{t\ln t}{t-1}$, which tends to infinity, so $x_0/c$ tends to $0$.

\emph{Paths and cycles.} Let $\gamma=\cos\frac{\pi}{t+1}$ for a path and $\gamma=\cos\frac{\pi}{2t}$ for a cycle, and let $u=\cos\frac{2\pi}{t+1}$ for a path and $u=v=\cos\frac{\pi}{t}$ for a cycle. In both cases, $u = 2\gamma^2 -1$ by the double angle formula, so that $\gamma^2=\frac{1+u}{2}$ and $\kappa=2-\gamma^2=\frac{3-u}{2}$. By Theorem~\ref{thm:family_capacities} and the extension to the domain, $\psi(x)=\big(\gamma\sqrt x+\sqrt{\gamma^2x+c-2x}\big)^2$, and $\gamma^2x+c-2x=c-\kappa x$. Thus, $\psi(x)=\big(\gamma\sqrt x+\sqrt{c-\kappa x}\big)^2$, which is the function $f$ of Lemma~\ref{lm:opt_cs}. Since $t\ge3$, we have $0<\gamma<1$, and Lemma~\ref{lm:opt_cs} shows that $\psi$ is strictly increasing on $[0,x_0]$ and strictly decreasing on $[x_0,c/2]$, with $x_0=\frac{\gamma^2c}{2\kappa}=\frac{(1+u)c}{2(3-u)}$ and $\psi(x_0)=\frac{2c}{\kappa}=\frac{4c}{3-u}$.

\emph{Uniform paths with $t=3$.} By Theorem~\ref{thm:family_capacities} and the extension to the domain, $\psi(x)=\theta_{\mathrm{unip}}(3,c;x)=\frac12\big(2c-x+\sqrt{h(x)}\big)$ with $h(x)=x(8c-7x)$. On $[0,c/2]$, the quadratic $h$ is concave and non-negative, so $\sqrt h$ is concave, and since the square root is strictly concave and $h$ is not constant, $\psi$ is strictly concave. For $x\in(0,c/2]$, the derivative $\psi'(x)=\frac12\big(-1+\frac{8c-14x}{2\sqrt{h(x)}}\big)$ vanishes if and only if $4c-7x=\sqrt{h(x)}$, that is, $4c-7x\ge0$ and $(4c-7x)^2=x(8c-7x)$, which is equivalent to $7x^2-8cx+2c^2=0$. The roots of this quadratic are $\frac{4\pm\sqrt2}{7}c$, and only $x_0=\frac{4-\sqrt2}{7}c$ satisfies $x_0\le\frac47c$. Since $x_0<c/2$ and $\psi$ is strictly concave, $\psi$ is strictly increasing on $[0,x_0]$ and strictly decreasing on $[x_0,c/2]$. Finally, $8c-7x_0=(4+\sqrt2)c$, so $h(x_0)=\frac{(4-\sqrt2)(4+\sqrt2)}{7}c^2=2c^2$, and $\psi(x_0)=\frac12\big(2c-\frac{4-\sqrt2}{7}c+\sqrt2c\big)=\frac{5+4\sqrt2}{7}c$.
\end{proof}

\section{Proofs of Section~\ref{sec:design}}\label{app:design}

In this appendix we prove Theorems~\ref{thm:blocks} and~\ref{thm:kappa}. We use the notation of Section~\ref{sec:design}. For $t\ge2$, let $u=t^{1/(t-1)}$ and
\begin{align*}
\zeta^*_t=\frac{c}{\Theta^{\mathbb{R}}_{\mathrm{sun}}(t,c)}=\frac{tu-t+1}{tu},
\end{align*}
which does not depend on $c$ by Theorem~\ref{thm:optimal}. For integers $2\le b\le t$ and real numbers $x\in[0,1]$ and $0<\zeta<1$, let
\begin{align*}
F_b(x,\zeta)=\frac tb\cdot\frac{\zeta x}{(1-(1-x)\zeta)^b},
\end{align*}
and
\begin{align*}
M_b(\zeta)=\frac{t\zeta}{b}\ \text{ if }\ \zeta\le\frac1b,\qquad M_b(\zeta)=\frac{t\,(b-1)^{b-1}}{b^{b+1}(1-\zeta)^{b-1}}\ \text{ if }\ \zeta>\frac1b.
\end{align*}
In Lemma~\ref{lm:zeta} we bound the number $t\zeta^*_t$, which measures how far the real maximum $\Theta^{\mathbb{R}}_{\mathrm{sun}}(t,c)=\frac{tc}{t\zeta^*_t}$ is from the trivial bound $tc$.

\begin{lemma}\label{lm:zeta}
Let $t\ge2$. Then
\begin{align*}
1+\ln t-\frac{\ln^2t}{2(t-1)}\le t\zeta^*_t\le1+\ln t.
\end{align*}
\end{lemma}

\begin{proof}
Let $y=\frac{\ln t}{t-1}$, so that $u=t^{1/(t-1)}=e^y$ and $t\zeta^*_t=t-\frac{t-1}{u}=t-(t-1)e^{-y}$. Since $1-y\le e^{-y}\le1-y+\frac{y^2}2$ for $y\ge0$, we obtain $1+(t-1)y-\frac{(t-1)y^2}{2}\le t\zeta^*_t\le1+(t-1)y$, which is the claim.
\end{proof}

In Lemma~\ref{lm:F_max} we show that $M_b(\zeta)$ is the maximum of $F_b(x,\zeta)$ over $x$.

\begin{lemma}\label{lm:F_max}
Let $2\le b\le t$ be integers and $0<\zeta<1$. Then the maximum of $F_b(x,\zeta)$ over $x\in[0,1]$ is $M_b(\zeta)$. Moreover, $M_b$ is continuous and strictly increasing on $(0,1)$.
\end{lemma}

\begin{proof}
Let $D(x)=1-(1-x)\zeta>0$. For $x>0$, the logarithmic derivative of $F_b(x,\zeta)$ with respect to $x$ is $\frac1x-\frac{b\zeta}{D(x)}$, which is positive if and only if $D(x)>b\zeta x$, that is, if and only if $x<x_b=\frac{1-\zeta}{(b-1)\zeta}$. If $\zeta\le\frac1b$, then $x_b\ge1$, the function is increasing on $[0,1]$, and its maximum is $F_b(1,\zeta)=\frac{t\zeta}b$. If $\zeta>\frac1b$, then $x_b<1$, the maximum is attained at $x_b$, and substituting $D(x_b)=b\zeta x_b=\frac{b(1-\zeta)}{b-1}$ gives
\begin{align*}
F_b(x_b,\zeta)=\frac tb\cdot\frac{\zeta x_b}{D(x_b)^b}=\frac{t}{b^2}\Big(\frac{b-1}{b(1-\zeta)}\Big)^{b-1}=\frac{t\,(b-1)^{b-1}}{b^{b+1}(1-\zeta)^{b-1}}.
\end{align*}
Both expressions equal $\frac t{b^2}$ at $\zeta=\frac1b$, and both are strictly increasing in $\zeta$, so $M_b$ is continuous and strictly increasing.
\end{proof}

In Lemma~\ref{lm:bsun} we show that $M_b(\zeta)\le1$ for the threshold $b=b_{\mathrm{sun}}(t,c)$ of Theorem~\ref{thm:blocks}. The difficulty is that $\zeta=c/\Theta_{\mathrm{sun}}(t,c)$ depends on $c$ through the integer optimization. We bound it by a number that does not depend on $c$, using a core size whose fraction of $c$ lies in a fixed interval. For $x\in[0,1]$ and $\zeta\in[0,1]$, let $h_x(\zeta)=(1-(1-x)\zeta)^t-x\zeta$.

\begin{lemma}\label{lm:bsun}
Let $t\ge3$ and $c\ge3$, and let $\zeta=c/\Theta_{\mathrm{sun}}(t,c)$ and $b=b_{\mathrm{sun}}(t,c)$. Then $M_b(\zeta)\le1$.
\end{lemma}

\begin{proof}
For $t=3$, we have $\zeta\le\frac58$ by the proof of Theorem~\ref{thm:three}, and $b=\ceil{3\zeta}=2$. Then $M_2(\zeta)\le\frac34$ if $\zeta\le\frac12$, and $M_2(\zeta)=\frac{3}{8(1-\zeta)}\le1$ otherwise. Let $t\ge4$.

First, if $b\zeta\le1$, then $M_b(\zeta)=\frac{t\zeta}{b}\le1$, since $b\ge t\zeta$. So it suffices to show that $b\zeta\le1$, or $M_b(\zeta)\le1$ directly.

Next we bound $\zeta$ by a number that does not depend on $c$. There exists an integer $1\le x_0\le c-1$ with $x_0/c\in[\frac15,\frac13]$, namely $x_0=1,1,1,2,2$ for $c=3,4,5,6,7$, and for $c\ge8$ the interval $[\frac c5,\frac c3]$ has length larger than $1$. Let $\hat\zeta\in(0,1)$ with $h_{1/5}(\hat\zeta)\le0$ and $h_{1/3}(\hat\zeta)\le0$. The function $x\mapsto h_x(\hat\zeta)$ is convex, so $h_{x_0/c}(\hat\zeta)\le0$. The uniform sunflower with core size $x_0$ has the polynomial $g(z)=h_{x_0/c}(cz)$, and $g(0)=1>0\ge g(\hat\zeta/c)$, so it has a root in $(0,\hat\zeta/c]$. Hence $\Theta_{\mathrm{sun}}(t,c)\ge c/\hat\zeta$, that is, $\zeta\le\hat\zeta$, and $b\le\ceil{t\hat\zeta}$.

Let $t\ge31$, let $s=\sqrt t$ and $m=\ceil s$, so that $t\le m^2$ and $\frac tm>\frac{s^2}{s+1}>s-1$. Let $\hat\zeta=\frac1m$. By $1-v\le e^{-v}$ and $\frac1m>\frac1{s+1}$,
\begin{align*}
h_{1/5}(\tfrac1m)\le e^{-\frac45\cdot\frac tm}-\frac{1}{5m}<e^{-\frac45(s-1)}-\frac{1}{5(s+1)}\quad\text{and}\quad h_{1/3}(\tfrac1m)<e^{-\frac23(s-1)}-\frac{1}{3(s+1)}.
\end{align*}
At $s=\sqrt{31}$ we have $e^{\frac45(s-1)}>38.6>32.9>5(s+1)$ and $e^{\frac23(s-1)}>21.0>19.8>3(s+1)$. For larger $s$, the logarithmic derivatives of the left-hand sides are $\frac45$ and $\frac23$, and those of the right-hand sides are $\frac1{s+1}<\frac16$. Hence both upper bounds are negative for every $s\ge\sqrt{31}$, and $\zeta\le\frac1m$. Then $b\le\ceil{t/m}\le m$, since $t\le m^2$, and $b\zeta\le m\cdot\frac1m=1$.

Let $4\le t\le30$. Table~\ref{tab:bsun} lists for every $t$ a number $\hat\zeta$ with $h_{1/5}(\hat\zeta)\le0$ and $h_{1/3}(\hat\zeta)\le0$, and $B=\ceil{t\hat\zeta}\ge b$. If $B\hat\zeta\le1$, then $b\zeta\le B\hat\zeta\le1$. This covers $t=9$ and $14\le t\le30$. Otherwise, $t\in\set{4,\ldots,8}\cup\set{10,\ldots,13}$, and every integer $2\le b'<B$ satisfies $b'^2\le t$. If $b<B$, then $b\zeta\le\frac{b^2}t\le1$, since $\zeta\le\frac bt$. If $b=B$, then $M_b(\zeta)\le M_B(\hat\zeta)\le1$ by the last column of Table~\ref{tab:bsun} and Lemma~\ref{lm:F_max}.
\end{proof}

\begin{table}[htbp]
\centering
\caption{The numbers used in the proof of Lemma~\ref{lm:bsun} for $4\le t\le30$. The values of $h$ are rounded, and all of them are negative.}
\label{tab:bsun}
\renewcommand{\arraystretch}{1.15}
\small
\begin{tabular}{rccccc}
$t$ & $\hat\zeta$ & $h_{1/5}(\hat\zeta)$ & $h_{1/3}(\hat\zeta)$ & $B$, $B\hat\zeta$ & $M_B(\hat\zeta)$ if $B\hat\zeta>1$\\\hline
4 & 0.54 & $-0.0039$ & $-0.0122$ & 3, 1.62 & 0.934\\
5 & 0.48 & $-0.0073$ & $-0.0146$ & 3, 1.44 & 0.913\\
6 & 0.43 & $-0.0063$ & $-0.0116$ & 3, 1.29 & 0.912\\
7 & 0.39 & $-0.0050$ & $-0.0085$ & 3, 1.17 & 0.929\\
8 & 0.36 & $-0.0060$ & $-0.0087$ & 3, 1.08 & 0.965\\
9 & 0.33 & $-0.0026$ & $-0.0031$ & 3, 0.99 & \\
10 & 0.31 & $-0.0042$ & $-0.0046$ & 4, 1.24 & 0.803\\
11 & 0.29 & $-0.0032$ & $-0.0026$ & 4, 1.16 & 0.810\\
12 & 0.28 & $-0.0083$ & $-0.0095$ & 4, 1.12 & 0.848\\
13 & 0.26 & $-0.0038$ & $-0.0025$ & 4, 1.04 & 0.846\\
14 & 0.25 & $-0.0060$ & $-0.0054$ & 4, 1.00 & \\
15 & 0.24 & $-0.0072$ & $-0.0069$ & 4, 0.96 & \\
16 & 0.23 & $-0.0074$ & $-0.0069$ & 4, 0.92 & \\
17 & 0.22 & $-0.0068$ & $-0.0059$ & 4, 0.88 & \\
18 & 0.21 & $-0.0055$ & $-0.0038$ & 4, 0.84 & \\
19 & 0.20 & $-0.0036$ & $-0.0007$ & 4, 0.80 & \\
20 & 0.20 & $-0.0094$ & $-0.0095$ & 4, 0.80 & \\
21 & 0.19 & $-0.0066$ & $-0.0052$ & 4, 0.76 & \\
22 & 0.19 & $-0.0114$ & $-0.0125$ & 5, 0.95 & \\
23 & 0.18 & $-0.0080$ & $-0.0071$ & 5, 0.90 & \\
24 & 0.17 & $-0.0041$ & $-0.0009$ & 5, 0.85 & \\
25 & 0.17 & $-0.0081$ & $-0.0072$ & 5, 0.85 & \\
26 & 0.16 & $-0.0036$ & $-0.0001$ & 5, 0.80 & \\
27 & 0.16 & $-0.0072$ & $-0.0058$ & 5, 0.80 & \\
28 & 0.16 & $-0.0104$ & $-0.0108$ & 5, 0.80 & \\
29 & 0.15 & $-0.0055$ & $-0.0029$ & 5, 0.75 & \\
30 & 0.15 & $-0.0084$ & $-0.0076$ & 5, 0.75 &
\end{tabular}
\end{table}

\begin{proof}[Proof of Theorem~\ref{thm:blocks}]
By Lemma~\ref{lm:sun_positive}, $\Theta_{\mathrm{sun}}(t,c)>c$, and the uniform sunflower with core size $0$ has the growth rate $c$, so the best uniform sunflower has a core size $x\ge1$. Its only shared signature is $[t]$, of size $t\ge b_{\mathrm{sun}}(t,c)$, so it is a profile of the class in the theorem, with the growth rate $\Theta_{\mathrm{sun}}(t,c)$. It remains to show that $\theta_{\profile}\le\Theta_{\mathrm{sun}}(t,c)$ for every profile $\profile$ of $t$ colorings of size $c$ in which every shared signature has size at least $b_{\mathrm{sun}}(t,c)$.
Let $\Theta_0=\Theta_{\mathrm{sun}}(t,c)$, $\zeta=c/\Theta_0$ and $b=b_{\mathrm{sun}}(t,c)$, and take $b_j=b$ for every $j$. For an index $j$ with $r_j\ge1$, let $x=r_j/c$. Then $p_j/\Theta_0=(1-x)\zeta$ and $r_j/\Theta_0=x\zeta$, so~\eqref{eq:local_condition} reads $F_b(x,\zeta)\le1$. By Lemmas~\ref{lm:F_max} and~\ref{lm:bsun}, $F_b(x,\zeta)\le M_b(\zeta)\le1$. By Theorem~\ref{thm:local}, $\theta_{\profile}\le\Theta_0$.
\end{proof}

For $1\le k\le t-1$, let
\begin{align*}
\kappa_k(t)=\max\set{\varepsilon_k,M_{k+1}(\zeta^*_t)},\quad\text{where}\quad\varepsilon_1=1\ \text{ and }\ \varepsilon_k=(1-\zeta^*_t)^{-k}\ \text{ for }k\ge2,
\end{align*}
and where $M_t(\zeta^*_t)$ is replaced by $1$ for $k=t-1$. Finally, let $\kappa(t)=\min_{1\le k\le t-1}\kappa_k(t)$. In Lemma~\ref{lm:kappa} we show that $\theta_{\profile}\le\kappa(t)\Theta^{\mathbb{R}}_{\mathrm{sun}}(t,c)$, and Theorem~\ref{thm:kappa} follows by bounding $\kappa(t)$. For Lemma~\ref{lm:kappa} we need a version of Lemma~\ref{lm:union_bound} in which some of the sets are treated by a local argument. For a finite set $\mathcal T$ of non-empty sets with weights $y_J\ge0$, we use the sum $Z(\mathcal U)$ of Lemma~\ref{lm:union_bound} for every $\mathcal U\subseteq\mathcal T$, and for $J\in\mathcal T$ we write $N(J)$ for the set of the sets $K\in\mathcal T\setminus\set J$ with $K\cap J\neq\emptyset$. As in the proof of Lemma~\ref{lm:union_bound}, for every $\mathcal U\subseteq\mathcal T$ and $J\in\mathcal U$,
\begin{align}\label{eq:Z_recursion}
Z(\mathcal U)=Z(\mathcal U\setminus\set J)-y_J\,Z\big(\mathcal U\setminus(\set J\cup N(J))\big).
\end{align}

\begin{lemma}\label{lm:split}
Let $\mathcal T=\mathcal S\sqcup\mathcal L$ be a finite set of non-empty sets with weights $y_J\ge0$. Let $0\le x_J<1$ for $J\in\mathcal S$ such that
\begin{align*}
y_J\le x_J\prod_{K\in N(J)\cap\mathcal S}(1-x_K)\quad\text{for every }J\in\mathcal S,
\end{align*}
and for $B\in\mathcal L$ let $\pi_B=\prod_{K\in N(B)\cap\mathcal S}(1-x_K)$. If $\sum_{B\in\mathcal L}y_B/\pi_B<1$, then $Z(\mathcal T)>0$.
\end{lemma}

\begin{proof}
First we prove by induction on $n$ the statement $Q(n)$: for every $\mathcal U\subseteq\mathcal S$ with $\card{\mathcal U}=n$, we have $Z(\mathcal U)>0$, and $Z(\mathcal U)\ge(1-x_J)Z(\mathcal U\setminus\set J)$ for every $J\in\mathcal U$. For the base of the induction, $n=0$, we have $Z(\emptyset)=1$. For the induction step, assume $Q(n')$ for every $n'\le n$, let $\card{\mathcal U}=n+1$ and $J\in\mathcal U$, and let $K_1,\ldots,K_m$ be the sets of $\mathcal U\cap N(J)$. Let $\mathcal U_0=\mathcal U\setminus\set J$ and $\mathcal U_i=\mathcal U_0\setminus\set{K_1,\ldots,K_i}$ for $1\le i\le m$. By $Q(n)$ and the induction hypothesis, $Z(\mathcal U_i)>0$ and $Z(\mathcal U_{i-1})\ge(1-x_{K_i})Z(\mathcal U_i)$ for every $i$, so $Z(\mathcal U_m)\le Z(\mathcal U_0)/\prod_{i=1}^m(1-x_{K_i})$. By~\eqref{eq:Z_recursion} and the assumption on $y_J$,
\begin{align*}
Z(\mathcal U)=Z(\mathcal U_0)-y_JZ(\mathcal U_m)\ge Z(\mathcal U_0)\Big(1-\frac{y_J}{\prod_{i=1}^m(1-x_{K_i})}\Big)\ge(1-x_J)Z(\mathcal U_0)>0,
\end{align*}
where we used that the product over $N(J)\cap\mathcal S$ is at most the product over its subset $\set{K_1,\ldots,K_m}$. This proves $Q(n+1)$. Applying the inequality of $Q$ repeatedly, we obtain $Z(\mathcal U\setminus\mathcal V)\le Z(\mathcal U)/\prod_{K\in\mathcal V}(1-x_K)$ for all $\mathcal V\subseteq\mathcal U\subseteq\mathcal S$.

Next we prove by induction on $n$ the statement $R(n)$: for every $\mathcal U\subseteq\mathcal S$ and every $\mathcal B\subseteq\mathcal L$ with $\card{\mathcal B}=n$,
\begin{align*}
Z(\mathcal U\cup\mathcal B)\ge Z(\mathcal U)\Big(1-\sum_{B\in\mathcal B}\frac{y_B}{\pi_B}\Big).
\end{align*}
The right-hand side is positive, since $Z(\mathcal U)>0$ and the sum is at most $\sum_{B\in\mathcal L}y_B/\pi_B<1$. For the base of the induction, $n=0$, there is nothing to prove. For the induction step, assume $R(n')$ for every $n'\le n$, and let $\mathcal B=\mathcal B'\cup\set B$ with $\card{\mathcal B'}=n$. By~\eqref{eq:Z_recursion},
\begin{align*}
Z(\mathcal U\cup\mathcal B)=Z(\mathcal U\cup\mathcal B')-y_B\,Z(\mathcal U''\cup\mathcal B''),
\end{align*}
where $\mathcal U''=\mathcal U\setminus N(B)$ and $\mathcal B''=\mathcal B'\setminus N(B)$. We add the sets of $\mathcal B''$ to $\mathcal U''$ one by one. When a set $B'$ is added to a set $\mathcal W$, the value $Z$ changes by $-y_{B'}Z(\mathcal W\setminus(\set{B'}\cup N(B')))$ by~\eqref{eq:Z_recursion}, and $\mathcal W\setminus(\set{B'}\cup N(B'))$ consists of a subset of $\mathcal S$ and at most $n-1$ sets of $\mathcal L$, so its value is positive by $R$. Hence $Z$ does not increase, and $Z(\mathcal U''\cup\mathcal B'')\le Z(\mathcal U'')\le Z(\mathcal U)/\pi_B$, where the last step uses $\mathcal U''=\mathcal U\setminus(\mathcal U\cap N(B))$ and $\prod_{K\in\mathcal U\cap N(B)}(1-x_K)\ge\pi_B$. Together with $R(n)$ for $\mathcal U\cup\mathcal B'$,
\begin{align*}
Z(\mathcal U\cup\mathcal B)\ge Z(\mathcal U)\Big(1-\sum_{B'\in\mathcal B'}\frac{y_{B'}}{\pi_{B'}}\Big)-y_B\frac{Z(\mathcal U)}{\pi_B},
\end{align*}
which proves $R(n+1)$. Finally, $R(\card{\mathcal L})$ with $\mathcal U=\mathcal S$ and $\mathcal B=\mathcal L$ gives $Z(\mathcal T)>0$.
\end{proof}

For $\mathcal S=\emptyset$, Lemma~\ref{lm:split} gives the positivity part of Lemma~\ref{lm:union_bound}, and for $\mathcal L=\emptyset$ it is the asymmetric local lemma in the form of Shearer~\cite{shearer1985problem}.

\begin{lemma}\label{lm:kappa}
Let $t\ge3$, and let $\profile\in\setprofiles{c}^{(t)}$. Then $\theta_{\profile}\le\kappa(t)\,\Theta^{\mathbb{R}}_{\mathrm{sun}}(t,c)$.
\end{lemma}

\begin{proof}
Write $\zeta^*=\zeta^*_t$. Fix $1\le k\le t-1$, let $\kappa=\kappa_k(t)\ge1$, and let $0<z<\frac{\zeta^*}{\kappa c}$, so that $\zeta'=\kappa cz<\zeta^*$ and $z<1/\Theta^{\mathbb{R}}_{\mathrm{sun}}(t,c)$. Let $\mathcal S$ be the set of the shared signatures of size at most $k$, and $\mathcal L$ the set of the shared signatures of size at least $k+1$, with the prices $y_J=y_J(z)$ of~\eqref{eq:price}. By~\eqref{eq:price_formula}, it suffices to show that $Z(\mathcal S\cup\mathcal L)>0$.

For every $j$, let $s_j$ and $\ell_j$ be the sums of the weights of the signatures of $\mathcal S$ and of $\mathcal L$ that contain $j$, so that $p_j+s_j+\ell_j=c$. Let $\eta_j=\kappa zs_j$, and $\tilde A_j=\frac{1}{(1-p_jz)(1-\eta_j)}$. Since $(1-a)(1-b)\ge1-a-b$ for $a,b\ge0$ and $\kappa\ge1$,
\begin{align}\label{eq:tilde_A}
\tilde A_j\le\frac1{1-z(p_j+\kappa s_j)}\le\frac1{1-\kappa z(c-\ell_j)}\le\frac1{1-\zeta'}.
\end{align}
For $J\in\mathcal S$, let $x_J=y_J/\prod_{j\in J}(1-\eta_j)=zw_J\prod_{j\in J}\tilde A_j$. Let $J\in\mathcal S\cup\mathcal L$. Every $K\in N(J)$ contains an element of $J$, and all the factors below are in $(0,1]$, so
\begin{align}\label{eq:neighbour_product}
\prod_{K\in N(J)\cap\mathcal S}(1-x_K)\ge\prod_{j\in J}\ \prod_{K\in\mathcal S\setminus\set J\suchthat j\in K}(1-x_K)\ge\prod_{j\in J}\Big(1-\sum_{K\in\mathcal S\suchthat j\in K}x_K\Big).
\end{align}
If $k=1$, then $\mathcal S=\emptyset$. If $k\ge2$, then by~\eqref{eq:tilde_A},
\begin{align*}
\sum_{K\in\mathcal S\suchthat j\in K}x_K\le z\sum_{K\in\mathcal S\suchthat j\in K}w_K(1-\zeta')^{-\card K}\le zs_j(1-\zeta')^{-k}\le zs_j\varepsilon_k\le\eta_j,
\end{align*}
since $\zeta'<\zeta^*$. In particular, for every $K\in\mathcal S$ and $j\in K$, we have $x_K\le\eta_j=\kappa zs_j\le\kappa cz=\zeta'<1$ since $s_j\le c$, and by~\eqref{eq:neighbour_product}, $\prod_{K\in N(J)\cap\mathcal S}(1-x_K)\ge\prod_{j\in J}(1-\eta_j)$ for every $J\in\mathcal S\cup\mathcal L$. For $J\in\mathcal S$ this is the condition of Lemma~\ref{lm:split}, and for $B\in\mathcal L$ it gives $\pi_B\ge\prod_{j\in B}(1-\eta_j)$, so $y_B/\pi_B\le zw_B\prod_{j\in B}\tilde A_j$.

As in the proof of Theorem~\ref{thm:local}, by the inequality of arithmetic and geometric means and the convexity of $b\mapsto\tilde A_j^b/b$ on $[k+1,t]$,
\begin{align*}
\sum_{B\in\mathcal L}\frac{y_B}{\pi_B}\le\sum_{j\suchthat\ell_j\ge1}z\ell_j\max\set{\frac{\tilde A_j^{k+1}}{k+1},\frac{\tilde A_j^t}{t}}.
\end{align*}
Let $x_j=\ell_j/c$. By~\eqref{eq:tilde_A}, $\tilde A_j\le\frac1{1-(1-x_j)\zeta'}$, and $z\ell_j=\zeta'x_j/\kappa$, so the term of $j$ is at most
\begin{align*}
\frac1{t\kappa}\max\set{F_{k+1}(x_j,\zeta'),F_t(x_j,\zeta')}.
\end{align*}
By Lemma~\ref{lm:sun_positive} with the real core size $x_jc$ and $\zeta'/c<1/\Theta^{\mathbb{R}}_{\mathrm{sun}}(t,c)$, we have $F_t(x_j,\zeta')<1\le\kappa$. If $k+1<t$, then by Lemma~\ref{lm:F_max}, $F_{k+1}(x_j,\zeta')\le M_{k+1}(\zeta')<M_{k+1}(\zeta^*)\le\kappa$. Hence every term is smaller than $\frac1t$, and $\sum_{B\in\mathcal L}y_B/\pi_B<1$. By Lemma~\ref{lm:split}, $Z(\mathcal S\cup\mathcal L)>0$, so $P_\profile(z)>0$ for every $0\le z<\frac{1}{\kappa\Theta^{\mathbb{R}}_{\mathrm{sun}}(t,c)}$, and $\theta_{\profile}\le\kappa_k(t)\Theta^{\mathbb{R}}_{\mathrm{sun}}(t,c)$. Taking the best $k$ gives $\theta_{\profile}\le\kappa(t)\Theta^{\mathbb{R}}_{\mathrm{sun}}(t,c)$.
\end{proof}

\begin{proof}[Proof of Theorem~\ref{thm:kappa}]
By Lemma~\ref{lm:kappa}, $\Theta(t,c)\le\kappa(t)\,\Theta^{\mathbb{R}}_{\mathrm{sun}}(t,c)$, so it suffices to show that $\kappa(t)\le1.695$ for every $t\ge3$, and that $\kappa(t)$ is at most the factor of the second part for $t\ge25$. Write $\zeta^*=\zeta^*_t$. Let $t\ge25$ and $b_0=\ceil{t\zeta^*}$. By Lemma~\ref{lm:zeta}, $b_0\le\ceil{1+\ln t}$. For $25\le t\le49$ this gives $b_0\le5$ and $b_0^2\le25\le t$. For $t\ge50$ we have $b_0\le2+\ln t$ and $(2+\ln t)^2\le t$, since this holds at $t=50$, and the derivative $1-\frac{2(2+\ln t)}{t}$ of $t-(2+\ln t)^2$ is positive for $t\ge50$. Hence $b_0^2\le t$ for every $t\ge25$. Since $\zeta^*\le\frac{b_0}t$, we get $b_0\zeta^*\le\frac{b_0^2}t\le1$, so $M_{b_0}(\zeta^*)=\frac{t\zeta^*}{b_0}\le1$. Let $k=b_0-1$, so that $1\le k\le t-1$ and $k<t\zeta^*\le1+\ln t$. Then
\begin{align*}
\kappa(t)\le\kappa_k(t)\le(1-\zeta^*)^{-k}\le\Big(1-\frac{1+\ln t}{t}\Big)^{-(1+\ln t)},
\end{align*}
by Lemma~\ref{lm:zeta}. Let $g(t)$ be the right-hand side, and $v=\frac{1+\ln t}t$. Then $\ln g(t)=\frac{(1+\ln t)^2}{t}\cdot\frac{-\ln(1-v)}{v}$. For $t\ge3$, the first factor is decreasing, since its derivative is $\frac{(1+\ln t)(1-\ln t)}{t^2}<0$, and the second factor is increasing in $v$ and $v$ is decreasing in $t$. Hence $g$ is decreasing, and $\kappa(t)\le g(50)<1.662$ for $t\ge50$. For $3\le t\le49$, the values of $\kappa(t)$ are listed in Table~\ref{tab:kappa}, and the largest of them is $\kappa(14)<1.6943$.
\end{proof}

\begin{table}[htbp]
\centering
\caption{The values of $\kappa(t)=\min_k\kappa_k(t)$ for $3\le t\le49$, rounded up, with a minimizing $k$.}
\label{tab:kappa}
\renewcommand{\arraystretch}{1.1}
\small
\begin{tabular}{ccc|ccc|ccc}
$t$ & $k$ & $\kappa(t)$ & $t$ & $k$ & $\kappa(t)$ & $t$ & $k$ & $\kappa(t)$\\\hline
$3$ & $1$ & $1.0000$ & $19$ & $2$ & $1.5455$ & $35$ & $2$ & $1.4586$\\
$4$ & $1$ & $1.0583$ & $20$ & $2$ & $1.5189$ & $36$ & $2$ & $1.4688$\\
$5$ & $1$ & $1.1626$ & $21$ & $2$ & $1.4949$ & $37$ & $3$ & $1.4669$\\
$6$ & $1$ & $1.2530$ & $22$ & $2$ & $1.4732$ & $38$ & $3$ & $1.4550$\\
$7$ & $1$ & $1.3310$ & $23$ & $2$ & $1.4535$ & $39$ & $3$ & $1.4437$\\
$8$ & $1$ & $1.3996$ & $24$ & $2$ & $1.4355$ & $40$ & $3$ & $1.4330$\\
$9$ & $1$ & $1.4607$ & $25$ & $2$ & $1.4190$ & $41$ & $3$ & $1.4228$\\
$10$ & $1$ & $1.5159$ & $26$ & $2$ & $1.4037$ & $42$ & $3$ & $1.4131$\\
$11$ & $1$ & $1.5661$ & $27$ & $2$ & $1.3896$ & $43$ & $3$ & $1.4039$\\
$12$ & $1$ & $1.6122$ & $28$ & $2$ & $1.3783$ & $44$ & $3$ & $1.3952$\\
$13$ & $1$ & $1.6547$ & $29$ & $2$ & $1.3909$ & $45$ & $3$ & $1.3868$\\
$14$ & $1$ & $1.6943$ & $30$ & $2$ & $1.4032$ & $46$ & $3$ & $1.3788$\\
$15$ & $2$ & $1.6903$ & $31$ & $2$ & $1.4150$ & $47$ & $3$ & $1.3712$\\
$16$ & $2$ & $1.6467$ & $32$ & $2$ & $1.4264$ & $48$ & $3$ & $1.3638$\\
$17$ & $2$ & $1.6087$ & $33$ & $2$ & $1.4375$ & $49$ & $3$ & $1.3568$\\
$18$ & $2$ & $1.5752$ & $34$ & $2$ & $1.4482$ & & &\\
\end{tabular}
\end{table}

\section*{Acknowledgment}
This work was funded by the European Union (DiDAX, 101115134). Views and opinions expressed are however those of the authors only and do not necessarily reflect those of the European Union or the European Research Council Executive Agency. Neither the European Union nor the granting authority can be held responsible for them.
This work was supported by the Minerva Stiftung.


\bibliographystyle{IEEEtran}
\bibliography{biblio}

\end{document}